\documentclass[11pt,a4paper]{article}
\usepackage[T1]{fontenc}
\usepackage{lmodern,amsmath,amssymb,amsthm,mathtools}
\usepackage[margin=28mm]{geometry}
\usepackage{microtype,booktabs}
\usepackage{xcolor}
\usepackage{tikz}
\usetikzlibrary{decorations.pathmorphing}
\usepackage[hidelinks]{hyperref}
\newcommand{\doi}[1]{\href{https://doi.org/#1}{doi:#1}}
\newtheorem{theorem}{Theorem}[section]
\newtheorem{proposition}[theorem]{Proposition}
\newtheorem{lemma}[theorem]{Lemma}

\theoremstyle{definition}
\newtheorem{definition}[theorem]{Definition}
\theoremstyle{remark}
\newtheorem{remark}[theorem]{Remark}
\newtheorem{example}[theorem]{Example}
\theoremstyle{plain}
\newtheorem{maintheorem}{Theorem}

\newtheorem{maincorollary}[maintheorem]{Corollary}
\newcommand{\Ric}{\operatorname{Ric}}
\newcommand{\Vol}{\operatorname{Vol}}

\newcommand{\tr}{\operatorname{tr}}

\newcommand{\Kr}{\operatorname{Kr}}

\newcommand{\cM}{\mathcal M}

\newcommand{\sB}{\mathsf B}
\newcommand{\sC}{\mathsf C}

\newcommand{\ov}{\overline}
\newcommand{\sgn}{\operatorname{sgn}}
\newcommand{\Arg}{\operatorname{Arg}}
\renewcommand{\Re}{\operatorname{Re}}
\renewcommand{\Im}{\operatorname{Im}}
\newcommand{\figcurveA}{(0.701,0.000) (0.699,0.014) (0.691,0.029) (0.679,0.043) (0.663,0.058) (0.644,0.073) (0.620,0.088) (0.594,0.104) (0.564,0.120) (0.532,0.137) (0.498,0.154) (0.462,0.170) (0.424,0.186) (0.385,0.202) (0.344,0.218) (0.304,0.232) (0.262,0.246) (0.221,0.259) (0.180,0.271) (0.139,0.281) (0.099,0.291) (0.059,0.299) (0.021,0.307) (-0.016,0.313) (-0.053,0.318) (-0.088,0.322) (-0.121,0.324) (-0.154,0.326) (-0.185,0.327) (-0.214,0.327) (-0.243,0.326) (-0.270,0.325) (-0.295,0.323) (-0.319,0.320) (-0.342,0.316) (-0.364,0.313) (-0.385,0.308) (-0.404,0.304) (-0.423,0.299) (-0.440,0.293) (-0.456,0.288) (-0.472,0.282) (-0.486,0.276) (-0.500,0.270) (-0.512,0.264) (-0.524,0.258) (-0.536,0.252) (-0.546,0.246) (-0.556,0.240) (-0.565,0.234) (-0.574,0.228) (-0.582,0.221) (-0.590,0.215) (-0.597,0.209) (-0.604,0.204) (-0.610,0.198) (-0.616,0.192) (-0.622,0.186) (-0.627,0.181) (-0.632,0.175) (-0.636,0.170) (-0.641,0.165) (-0.645,0.160) (-0.649,0.155) (-0.652,0.150) (-0.655,0.145) (-0.658,0.141) (-0.661,0.136) (-0.664,0.132) (-0.667,0.127) (-0.669,0.123) (-0.671,0.119) (-0.673,0.115) (-0.675,0.111) (-0.677,0.107) (-0.679,0.104) (-0.680,0.100) (-0.682,0.096) (-0.683,0.093) (-0.684,0.090) (-0.686,0.086) (-0.687,0.083) (-0.688,0.080) (-0.689,0.077) (-0.690,0.074) (-0.691,0.071) (-0.692,0.069) (-0.692,0.066) (-0.693,0.063) (-0.694,0.061) (-0.694,0.058) (-0.695,0.056) (-0.695,0.053) (-0.696,0.051) (-0.696,0.048) (-0.697,0.046) (-0.697,0.044) (-0.698,0.042) (-0.698,0.040) (-0.698,0.038) (-0.699,0.036) (-0.699,0.034) (-0.699,0.032) (-0.699,0.030) (-0.700,0.028) (-0.700,0.026) (-0.700,0.024) (-0.700,0.022) (-0.700,0.020) (-0.701,0.019) (-0.701,0.017) (-0.701,0.015) (-0.701,0.013) (-0.701,0.012) (-0.701,0.010) (-0.701,0.008) (-0.701,0.007) (-0.701,0.005) (-0.701,0.003) (-0.701,0.002) (-0.701,-0.000) (-0.701,-0.002) (-0.701,-0.003) (-0.701,-0.005) (-0.701,-0.007) (-0.701,-0.008) (-0.701,-0.010) (-0.701,-0.012) (-0.701,-0.013) (-0.701,-0.015) (-0.701,-0.017) (-0.701,-0.019) (-0.700,-0.020) (-0.700,-0.022) (-0.700,-0.024) (-0.700,-0.026) (-0.700,-0.028) (-0.699,-0.030) (-0.699,-0.032) (-0.699,-0.034) (-0.699,-0.036) (-0.698,-0.038) (-0.698,-0.040) (-0.698,-0.042) (-0.697,-0.044) (-0.697,-0.046) (-0.696,-0.048) (-0.696,-0.051) (-0.695,-0.053) (-0.695,-0.056) (-0.694,-0.058) (-0.694,-0.061) (-0.693,-0.063) (-0.692,-0.066) (-0.692,-0.069) (-0.691,-0.071) (-0.690,-0.074) (-0.689,-0.077) (-0.688,-0.080) (-0.687,-0.083) (-0.686,-0.086) (-0.684,-0.090) (-0.683,-0.093) (-0.682,-0.096) (-0.680,-0.100) (-0.679,-0.104) (-0.677,-0.107) (-0.675,-0.111) (-0.673,-0.115) (-0.671,-0.119) (-0.669,-0.123) (-0.667,-0.127) (-0.664,-0.132) (-0.661,-0.136) (-0.658,-0.141) (-0.655,-0.145) (-0.652,-0.150) (-0.649,-0.155) (-0.645,-0.160) (-0.641,-0.165) (-0.636,-0.170) (-0.632,-0.175) (-0.627,-0.181) (-0.622,-0.186) (-0.616,-0.192) (-0.610,-0.198) (-0.604,-0.204) (-0.597,-0.209) (-0.590,-0.215) (-0.582,-0.221) (-0.574,-0.228) (-0.565,-0.234) (-0.556,-0.240) (-0.546,-0.246) (-0.536,-0.252) (-0.524,-0.258) (-0.512,-0.264) (-0.500,-0.270) (-0.486,-0.276) (-0.472,-0.282) (-0.456,-0.288) (-0.440,-0.293) (-0.423,-0.299) (-0.404,-0.304) (-0.385,-0.308) (-0.364,-0.313) (-0.342,-0.316) (-0.319,-0.320) (-0.295,-0.323) (-0.270,-0.325) (-0.243,-0.326) (-0.214,-0.327) (-0.185,-0.327) (-0.154,-0.326) (-0.121,-0.324) (-0.088,-0.322) (-0.053,-0.318) (-0.016,-0.313) (0.021,-0.307) (0.059,-0.299) (0.099,-0.291) (0.139,-0.281) (0.180,-0.271) (0.221,-0.259) (0.262,-0.246) (0.304,-0.232) (0.344,-0.218) (0.385,-0.202) (0.424,-0.186) (0.462,-0.170) (0.498,-0.154) (0.532,-0.137) (0.564,-0.120) (0.594,-0.104) (0.620,-0.088) (0.644,-0.073) (0.663,-0.058) (0.679,-0.043) (0.691,-0.029) (0.699,-0.014) (0.701,0.000)}
\newcommand{\figspeedA}{(-3.142,0.500) (-3.040,0.503) (-2.941,0.510) (-2.845,0.522) (-2.753,0.537) (-2.664,0.556) (-2.577,0.578) (-2.493,0.601) (-2.412,0.627) (-2.334,0.654) (-2.258,0.683) (-2.185,0.712) (-2.114,0.742) (-2.045,0.772) (-1.979,0.802) (-1.914,0.832) (-1.852,0.861) (-1.792,0.890) (-1.733,0.919) (-1.677,0.947) (-1.623,0.974) (-1.570,1.001) (-1.519,1.026) (-1.469,1.051) (-1.421,1.074) (-1.375,1.097) (-1.330,1.119) (-1.287,1.140) (-1.245,1.160) (-1.204,1.179) (-1.165,1.197) (-1.127,1.215) (-1.090,1.231) (-1.055,1.247) (-1.020,1.262) (-0.987,1.276) (-0.955,1.289) (-0.923,1.302) (-0.893,1.313) (-0.864,1.325) (-0.836,1.335) (-0.808,1.345) (-0.782,1.355) (-0.756,1.364) (-0.731,1.372) (-0.707,1.380) (-0.684,1.388) (-0.661,1.395) (-0.640,1.401) (-0.618,1.407) (-0.598,1.413) (-0.578,1.419) (-0.559,1.424) (-0.540,1.429) (-0.522,1.433) (-0.505,1.438) (-0.488,1.442) (-0.472,1.445) (-0.456,1.449) (-0.441,1.452) (-0.426,1.455) (-0.412,1.458) (-0.398,1.461) (-0.384,1.464) (-0.371,1.466) (-0.358,1.468) (-0.346,1.470) (-0.334,1.472) (-0.323,1.474) (-0.312,1.476) (-0.301,1.478) (-0.290,1.479) (-0.280,1.481) (-0.270,1.482) (-0.260,1.483) (-0.251,1.484) (-0.242,1.485) (-0.233,1.486) (-0.225,1.487) (-0.217,1.488) (-0.208,1.489) (-0.201,1.490) (-0.193,1.491) (-0.186,1.491) (-0.178,1.492) (-0.171,1.493) (-0.165,1.493) (-0.158,1.494) (-0.152,1.494) (-0.145,1.495) (-0.139,1.495) (-0.133,1.496) (-0.127,1.496) (-0.122,1.496) (-0.116,1.497) (-0.111,1.497) (-0.105,1.497) (-0.100,1.498) (-0.095,1.498) (-0.090,1.498) (-0.085,1.498) (-0.080,1.498) (-0.076,1.499) (-0.071,1.499) (-0.066,1.499) (-0.062,1.499) (-0.057,1.499) (-0.053,1.499) (-0.049,1.499) (-0.045,1.500) (-0.040,1.500) (-0.036,1.500) (-0.032,1.500) (-0.028,1.500) (-0.024,1.500) (-0.020,1.500) (-0.016,1.500) (-0.012,1.500) (-0.008,1.500) (-0.004,1.500) (0.000,1.500) (0.004,1.500) (0.008,1.500) (0.012,1.500) (0.016,1.500) (0.020,1.500) (0.024,1.500) (0.028,1.500) (0.032,1.500) (0.036,1.500) (0.040,1.500) (0.045,1.500) (0.049,1.499) (0.053,1.499) (0.057,1.499) (0.062,1.499) (0.066,1.499) (0.071,1.499) (0.076,1.499) (0.080,1.498) (0.085,1.498) (0.090,1.498) (0.095,1.498) (0.100,1.498) (0.105,1.497) (0.111,1.497) (0.116,1.497) (0.122,1.496) (0.127,1.496) (0.133,1.496) (0.139,1.495) (0.145,1.495) (0.152,1.494) (0.158,1.494) (0.165,1.493) (0.171,1.493) (0.178,1.492) (0.186,1.491) (0.193,1.491) (0.201,1.490) (0.208,1.489) (0.217,1.488) (0.225,1.487) (0.233,1.486) (0.242,1.485) (0.251,1.484) (0.260,1.483) (0.270,1.482) (0.280,1.481) (0.290,1.479) (0.301,1.478) (0.312,1.476) (0.323,1.474) (0.334,1.472) (0.346,1.470) (0.358,1.468) (0.371,1.466) (0.384,1.464) (0.398,1.461) (0.412,1.458) (0.426,1.455) (0.441,1.452) (0.456,1.449) (0.472,1.445) (0.488,1.442) (0.505,1.438) (0.522,1.433) (0.540,1.429) (0.559,1.424) (0.578,1.419) (0.598,1.413) (0.618,1.407) (0.640,1.401) (0.661,1.395) (0.684,1.388) (0.707,1.380) (0.731,1.372) (0.756,1.364) (0.782,1.355) (0.808,1.345) (0.836,1.335) (0.864,1.325) (0.893,1.313) (0.923,1.302) (0.955,1.289) (0.987,1.276) (1.020,1.262) (1.055,1.247) (1.090,1.231) (1.127,1.215) (1.165,1.197) (1.204,1.179) (1.245,1.160) (1.287,1.140) (1.330,1.119) (1.375,1.097) (1.421,1.074) (1.469,1.051) (1.519,1.026) (1.570,1.001) (1.623,0.974) (1.677,0.947) (1.733,0.919) (1.792,0.890) (1.852,0.861) (1.914,0.832) (1.979,0.802) (2.045,0.772) (2.114,0.742) (2.185,0.712) (2.258,0.683) (2.334,0.654) (2.412,0.627) (2.493,0.601) (2.577,0.578) (2.664,0.556) (2.753,0.537) (2.845,0.522) (2.941,0.510) (3.040,0.503) (3.142,0.500)}
\newcommand{\figcurveB}{(0.701,0.000) (0.697,0.010) (0.684,0.020) (0.664,0.031) (0.638,0.042) (0.607,0.056) (0.570,0.071) (0.530,0.088) (0.487,0.106) (0.441,0.126) (0.395,0.147) (0.347,0.169) (0.300,0.192) (0.253,0.215) (0.206,0.238) (0.161,0.261) (0.117,0.283) (0.075,0.303) (0.034,0.323) (-0.005,0.341) (-0.042,0.357) (-0.078,0.372) (-0.113,0.385) (-0.146,0.396) (-0.178,0.405) (-0.208,0.412) (-0.237,0.417) (-0.265,0.421) (-0.292,0.423) (-0.318,0.423) (-0.342,0.422) (-0.365,0.420) (-0.387,0.416) (-0.408,0.411) (-0.428,0.406) (-0.447,0.399) (-0.465,0.392) (-0.481,0.384) (-0.497,0.376) (-0.512,0.367) (-0.526,0.357) (-0.539,0.348) (-0.551,0.338) (-0.563,0.328) (-0.573,0.318) (-0.583,0.308) (-0.592,0.298) (-0.601,0.288) (-0.609,0.278) (-0.616,0.268) (-0.623,0.258) (-0.629,0.249) (-0.635,0.240) (-0.641,0.231) (-0.646,0.222) (-0.650,0.213) (-0.654,0.205) (-0.658,0.197) (-0.662,0.189) (-0.665,0.181) (-0.668,0.174) (-0.671,0.167) (-0.673,0.160) (-0.676,0.153) (-0.678,0.147) (-0.680,0.141) (-0.682,0.135) (-0.683,0.129) (-0.685,0.123) (-0.686,0.118) (-0.688,0.113) (-0.689,0.108) (-0.690,0.103) (-0.691,0.099) (-0.692,0.095) (-0.693,0.090) (-0.693,0.086) (-0.694,0.083) (-0.695,0.079) (-0.695,0.075) (-0.696,0.072) (-0.696,0.069) (-0.697,0.065) (-0.697,0.062) (-0.698,0.059) (-0.698,0.057) (-0.698,0.054) (-0.698,0.051) (-0.699,0.049) (-0.699,0.047) (-0.699,0.044) (-0.699,0.042) (-0.700,0.040) (-0.700,0.038) (-0.700,0.036) (-0.700,0.034) (-0.700,0.032) (-0.700,0.030) (-0.700,0.029) (-0.700,0.027) (-0.701,0.025) (-0.701,0.024) (-0.701,0.022) (-0.701,0.021) (-0.701,0.019) (-0.701,0.018) (-0.701,0.017) (-0.701,0.015) (-0.701,0.014) (-0.701,0.013) (-0.701,0.012) (-0.701,0.010) (-0.701,0.009) (-0.701,0.008) (-0.701,0.007) (-0.701,0.006) (-0.701,0.004) (-0.701,0.003) (-0.701,0.002) (-0.701,0.001) (-0.701,0.000) (-0.701,-0.001) (-0.701,-0.002) (-0.701,-0.003) (-0.701,-0.004) (-0.701,-0.006) (-0.701,-0.007) (-0.701,-0.008) (-0.701,-0.009) (-0.701,-0.010) (-0.701,-0.012) (-0.701,-0.013) (-0.701,-0.014) (-0.701,-0.015) (-0.701,-0.017) (-0.701,-0.018) (-0.701,-0.019) (-0.701,-0.021) (-0.701,-0.022) (-0.701,-0.024) (-0.701,-0.025) (-0.700,-0.027) (-0.700,-0.029) (-0.700,-0.030) (-0.700,-0.032) (-0.700,-0.034) (-0.700,-0.036) (-0.700,-0.038) (-0.700,-0.040) (-0.699,-0.042) (-0.699,-0.044) (-0.699,-0.047) (-0.699,-0.049) (-0.698,-0.051) (-0.698,-0.054) (-0.698,-0.057) (-0.698,-0.059) (-0.697,-0.062) (-0.697,-0.065) (-0.696,-0.069) (-0.696,-0.072) (-0.695,-0.075) (-0.695,-0.079) (-0.694,-0.083) (-0.693,-0.086) (-0.693,-0.090) (-0.692,-0.095) (-0.691,-0.099) (-0.690,-0.103) (-0.689,-0.108) (-0.688,-0.113) (-0.686,-0.118) (-0.685,-0.123) (-0.683,-0.129) (-0.682,-0.135) (-0.680,-0.141) (-0.678,-0.147) (-0.676,-0.153) (-0.673,-0.160) (-0.671,-0.167) (-0.668,-0.174) (-0.665,-0.181) (-0.662,-0.189) (-0.658,-0.197) (-0.654,-0.205) (-0.650,-0.213) (-0.646,-0.222) (-0.641,-0.231) (-0.635,-0.240) (-0.629,-0.249) (-0.623,-0.258) (-0.616,-0.268) (-0.609,-0.278) (-0.601,-0.288) (-0.592,-0.298) (-0.583,-0.308) (-0.573,-0.318) (-0.563,-0.328) (-0.551,-0.338) (-0.539,-0.348) (-0.526,-0.357) (-0.512,-0.367) (-0.497,-0.376) (-0.481,-0.384) (-0.465,-0.392) (-0.447,-0.399) (-0.428,-0.406) (-0.408,-0.411) (-0.387,-0.416) (-0.365,-0.420) (-0.342,-0.422) (-0.318,-0.423) (-0.292,-0.423) (-0.265,-0.421) (-0.237,-0.417) (-0.208,-0.412) (-0.178,-0.405) (-0.146,-0.396) (-0.113,-0.385) (-0.078,-0.372) (-0.042,-0.357) (-0.005,-0.341) (0.034,-0.323) (0.075,-0.303) (0.117,-0.283) (0.161,-0.261) (0.206,-0.238) (0.253,-0.215) (0.300,-0.192) (0.347,-0.169) (0.395,-0.147) (0.441,-0.126) (0.487,-0.106) (0.530,-0.088) (0.570,-0.071) (0.607,-0.056) (0.638,-0.042) (0.664,-0.031) (0.684,-0.020) (0.697,-0.010) (0.701,0.000)}
\newcommand{\figspeedB}{(-3.142,0.504) (-3.005,0.508) (-2.874,0.520) (-2.749,0.537) (-2.629,0.560) (-2.514,0.587) (-2.405,0.617) (-2.300,0.650) (-2.200,0.684) (-2.104,0.719) (-2.012,0.755) (-1.925,0.791) (-1.841,0.826) (-1.761,0.861) (-1.684,0.895) (-1.611,0.928) (-1.540,0.961) (-1.473,0.992) (-1.409,1.022) (-1.348,1.051) (-1.289,1.078) (-1.233,1.104) (-1.179,1.129) (-1.128,1.153) (-1.079,1.176) (-1.032,1.198) (-0.987,1.218) (-0.944,1.237) (-0.903,1.255) (-0.863,1.272) (-0.826,1.289) (-0.790,1.304) (-0.755,1.318) (-0.722,1.331) (-0.691,1.343) (-0.661,1.355) (-0.632,1.366) (-0.604,1.376) (-0.578,1.385) (-0.553,1.394) (-0.529,1.402) (-0.506,1.409) (-0.483,1.416) (-0.462,1.423) (-0.442,1.429) (-0.423,1.434) (-0.404,1.439) (-0.387,1.444) (-0.370,1.448) (-0.354,1.452) (-0.338,1.456) (-0.323,1.459) (-0.309,1.462) (-0.296,1.465) (-0.283,1.468) (-0.270,1.470) (-0.259,1.472) (-0.247,1.474) (-0.236,1.476) (-0.226,1.478) (-0.216,1.479) (-0.207,1.481) (-0.197,1.482) (-0.189,1.483) (-0.180,1.484) (-0.172,1.485) (-0.165,1.486) (-0.158,1.487) (-0.151,1.488) (-0.144,1.489) (-0.137,1.489) (-0.131,1.490) (-0.125,1.490) (-0.120,1.491) (-0.114,1.491) (-0.109,1.492) (-0.104,1.492) (-0.100,1.493) (-0.095,1.493) (-0.091,1.493) (-0.087,1.493) (-0.083,1.494) (-0.079,1.494) (-0.075,1.494) (-0.072,1.494) (-0.068,1.494) (-0.065,1.495) (-0.062,1.495) (-0.059,1.495) (-0.056,1.495) (-0.053,1.495) (-0.050,1.495) (-0.048,1.495) (-0.045,1.495) (-0.043,1.496) (-0.041,1.496) (-0.039,1.496) (-0.036,1.496) (-0.034,1.496) (-0.032,1.496) (-0.030,1.496) (-0.029,1.496) (-0.027,1.496) (-0.025,1.496) (-0.023,1.496) (-0.022,1.496) (-0.020,1.496) (-0.018,1.496) (-0.017,1.496) (-0.015,1.496) (-0.014,1.496) (-0.012,1.496) (-0.011,1.496) (-0.010,1.496) (-0.008,1.496) (-0.007,1.496) (-0.005,1.496) (-0.004,1.496) (-0.003,1.496) (-0.001,1.496) (0.000,1.496) (0.001,1.496) (0.003,1.496) (0.004,1.496) (0.005,1.496) (0.007,1.496) (0.008,1.496) (0.010,1.496) (0.011,1.496) (0.012,1.496) (0.014,1.496) (0.015,1.496) (0.017,1.496) (0.018,1.496) (0.020,1.496) (0.022,1.496) (0.023,1.496) (0.025,1.496) (0.027,1.496) (0.029,1.496) (0.030,1.496) (0.032,1.496) (0.034,1.496) (0.036,1.496) (0.039,1.496) (0.041,1.496) (0.043,1.496) (0.045,1.495) (0.048,1.495) (0.050,1.495) (0.053,1.495) (0.056,1.495) (0.059,1.495) (0.062,1.495) (0.065,1.495) (0.068,1.494) (0.072,1.494) (0.075,1.494) (0.079,1.494) (0.083,1.494) (0.087,1.493) (0.091,1.493) (0.095,1.493) (0.100,1.493) (0.104,1.492) (0.109,1.492) (0.114,1.491) (0.120,1.491) (0.125,1.490) (0.131,1.490) (0.137,1.489) (0.144,1.489) (0.151,1.488) (0.158,1.487) (0.165,1.486) (0.172,1.485) (0.180,1.484) (0.189,1.483) (0.197,1.482) (0.207,1.481) (0.216,1.479) (0.226,1.478) (0.236,1.476) (0.247,1.474) (0.259,1.472) (0.270,1.470) (0.283,1.468) (0.296,1.465) (0.309,1.462) (0.323,1.459) (0.338,1.456) (0.354,1.452) (0.370,1.448) (0.387,1.444) (0.404,1.439) (0.423,1.434) (0.442,1.429) (0.462,1.423) (0.483,1.416) (0.506,1.409) (0.529,1.402) (0.553,1.394) (0.578,1.385) (0.604,1.376) (0.632,1.366) (0.661,1.355) (0.691,1.343) (0.722,1.331) (0.755,1.318) (0.790,1.304) (0.826,1.289) (0.863,1.272) (0.903,1.255) (0.944,1.237) (0.987,1.218) (1.032,1.198) (1.079,1.176) (1.128,1.153) (1.179,1.129) (1.233,1.104) (1.289,1.078) (1.348,1.051) (1.409,1.022) (1.473,0.992) (1.540,0.961) (1.611,0.928) (1.684,0.895) (1.761,0.861) (1.841,0.826) (1.925,0.791) (2.012,0.755) (2.104,0.719) (2.200,0.684) (2.300,0.650) (2.405,0.617) (2.514,0.587) (2.629,0.560) (2.749,0.537) (2.874,0.520) (3.005,0.508) (3.142,0.504)}
\newcommand{\figcurveC}{(0.701,0.000) (0.692,0.005) (0.668,0.010) (0.631,0.017) (0.584,0.027) (0.530,0.040) (0.472,0.057) (0.413,0.080) (0.356,0.107) (0.304,0.138) (0.259,0.173) (0.221,0.211) (0.190,0.251) (0.166,0.290) (0.148,0.329) (0.134,0.366) (0.123,0.401) (0.114,0.434) (0.106,0.464) (0.097,0.491) (0.086,0.516) (0.074,0.539) (0.059,0.559) (0.042,0.577) (0.021,0.593) (-0.002,0.606) (-0.027,0.617) (-0.055,0.625) (-0.085,0.630) (-0.116,0.633) (-0.149,0.634) (-0.182,0.631) (-0.216,0.626) (-0.249,0.618) (-0.283,0.609) (-0.315,0.596) (-0.347,0.583) (-0.377,0.567) (-0.405,0.550) (-0.432,0.532) (-0.458,0.513) (-0.481,0.493) (-0.503,0.473) (-0.523,0.453) (-0.541,0.432) (-0.558,0.412) (-0.574,0.392) (-0.587,0.373) (-0.600,0.353) (-0.611,0.335) (-0.621,0.317) (-0.630,0.300) (-0.638,0.283) (-0.645,0.267) (-0.652,0.252) (-0.657,0.238) (-0.663,0.224) (-0.667,0.211) (-0.671,0.199) (-0.675,0.187) (-0.678,0.176) (-0.680,0.165) (-0.683,0.155) (-0.685,0.146) (-0.687,0.137) (-0.689,0.129) (-0.690,0.121) (-0.692,0.114) (-0.693,0.107) (-0.694,0.100) (-0.695,0.094) (-0.695,0.088) (-0.696,0.083) (-0.697,0.078) (-0.697,0.073) (-0.698,0.069) (-0.698,0.064) (-0.699,0.060) (-0.699,0.057) (-0.699,0.053) (-0.699,0.050) (-0.700,0.047) (-0.700,0.044) (-0.700,0.041) (-0.700,0.038) (-0.700,0.036) (-0.700,0.034) (-0.701,0.032) (-0.701,0.030) (-0.701,0.028) (-0.701,0.026) (-0.701,0.024) (-0.701,0.023) (-0.701,0.021) (-0.701,0.020) (-0.701,0.018) (-0.701,0.017) (-0.701,0.016) (-0.701,0.015) (-0.701,0.014) (-0.701,0.013) (-0.701,0.012) (-0.701,0.011) (-0.701,0.010) (-0.701,0.009) (-0.701,0.009) (-0.701,0.008) (-0.701,0.007) (-0.701,0.007) (-0.701,0.006) (-0.701,0.005) (-0.701,0.005) (-0.701,0.004) (-0.701,0.004) (-0.701,0.003) (-0.701,0.003) (-0.701,0.002) (-0.701,0.002) (-0.701,0.001) (-0.701,0.000) (-0.701,0.000) (-0.701,-0.000) (-0.701,-0.001) (-0.701,-0.002) (-0.701,-0.002) (-0.701,-0.003) (-0.701,-0.003) (-0.701,-0.004) (-0.701,-0.004) (-0.701,-0.005) (-0.701,-0.005) (-0.701,-0.006) (-0.701,-0.007) (-0.701,-0.007) (-0.701,-0.008) (-0.701,-0.009) (-0.701,-0.009) (-0.701,-0.010) (-0.701,-0.011) (-0.701,-0.012) (-0.701,-0.013) (-0.701,-0.014) (-0.701,-0.015) (-0.701,-0.016) (-0.701,-0.017) (-0.701,-0.018) (-0.701,-0.020) (-0.701,-0.021) (-0.701,-0.023) (-0.701,-0.024) (-0.701,-0.026) (-0.701,-0.028) (-0.701,-0.030) (-0.701,-0.032) (-0.700,-0.034) (-0.700,-0.036) (-0.700,-0.038) (-0.700,-0.041) (-0.700,-0.044) (-0.700,-0.047) (-0.699,-0.050) (-0.699,-0.053) (-0.699,-0.057) (-0.699,-0.060) (-0.698,-0.064) (-0.698,-0.069) (-0.697,-0.073) (-0.697,-0.078) (-0.696,-0.083) (-0.695,-0.088) (-0.695,-0.094) (-0.694,-0.100) (-0.693,-0.107) (-0.692,-0.114) (-0.690,-0.121) (-0.689,-0.129) (-0.687,-0.137) (-0.685,-0.146) (-0.683,-0.155) (-0.680,-0.165) (-0.678,-0.176) (-0.675,-0.187) (-0.671,-0.199) (-0.667,-0.211) (-0.663,-0.224) (-0.657,-0.238) (-0.652,-0.252) (-0.645,-0.267) (-0.638,-0.283) (-0.630,-0.300) (-0.621,-0.317) (-0.611,-0.335) (-0.600,-0.353) (-0.587,-0.373) (-0.574,-0.392) (-0.558,-0.412) (-0.541,-0.432) (-0.523,-0.453) (-0.503,-0.473) (-0.481,-0.493) (-0.458,-0.513) (-0.432,-0.532) (-0.405,-0.550) (-0.377,-0.567) (-0.347,-0.583) (-0.315,-0.596) (-0.283,-0.609) (-0.249,-0.618) (-0.216,-0.626) (-0.182,-0.631) (-0.149,-0.634) (-0.116,-0.633) (-0.085,-0.630) (-0.055,-0.625) (-0.027,-0.617) (-0.002,-0.606) (0.021,-0.593) (0.042,-0.577) (0.059,-0.559) (0.074,-0.539) (0.086,-0.516) (0.097,-0.491) (0.106,-0.464) (0.114,-0.434) (0.123,-0.401) (0.134,-0.366) (0.148,-0.329) (0.166,-0.290) (0.190,-0.251) (0.221,-0.211) (0.259,-0.173) (0.304,-0.138) (0.356,-0.107) (0.413,-0.080) (0.472,-0.057) (0.530,-0.040) (0.584,-0.027) (0.631,-0.017) (0.668,-0.010) (0.692,-0.005) (0.701,0.000)}

\newcommand{\figspeedL}{(-3.142,0.505) (-3.089,0.506) (-3.037,0.508) (-2.985,0.510) (-2.932,0.514) (-2.880,0.519) (-2.827,0.526) (-2.775,0.533) (-2.723,0.541) (-2.670,0.550) (-2.618,0.560) (-2.566,0.571) (-2.513,0.583) (-2.461,0.596) (-2.409,0.609) (-2.356,0.623) (-2.304,0.638) (-2.251,0.653) (-2.199,0.668) (-2.147,0.684) (-2.094,0.699) (-2.042,0.715) (-1.990,0.730) (-1.937,0.744) (-1.885,0.758) (-1.833,0.770) (-1.780,0.781) (-1.728,0.790) (-1.676,0.797) (-1.623,0.801) (-1.571,0.803) (-1.518,0.801) (-1.466,0.797) (-1.414,0.790) (-1.361,0.781) (-1.309,0.770) (-1.257,0.758) (-1.204,0.744) (-1.152,0.730) (-1.100,0.715) (-1.047,0.699) (-0.995,0.684) (-0.942,0.668) (-0.890,0.653) (-0.838,0.638) (-0.785,0.623) (-0.733,0.609) (-0.681,0.596) (-0.628,0.583) (-0.576,0.571) (-0.524,0.560) (-0.471,0.550) (-0.419,0.541) (-0.367,0.533) (-0.314,0.526) (-0.262,0.519) (-0.209,0.514) (-0.157,0.510) (-0.105,0.508) (-0.052,0.506) (0.000,0.505) (0.052,0.506) (0.105,0.508) (0.157,0.510) (0.209,0.514) (0.262,0.519) (0.314,0.526) (0.367,0.533) (0.419,0.541) (0.471,0.550) (0.524,0.560) (0.576,0.571) (0.628,0.583) (0.681,0.596) (0.733,0.609) (0.785,0.623) (0.838,0.638) (0.890,0.653) (0.942,0.668) (0.995,0.684) (1.047,0.699) (1.100,0.715) (1.152,0.730) (1.204,0.744) (1.257,0.758) (1.309,0.770) (1.361,0.781) (1.414,0.790) (1.466,0.797) (1.518,0.801) (1.571,0.803) (1.623,0.801) (1.676,0.797) (1.728,0.790) (1.780,0.781) (1.833,0.770) (1.885,0.758) (1.937,0.744) (1.990,0.730) (2.042,0.715) (2.094,0.699) (2.147,0.684) (2.199,0.668) (2.251,0.653) (2.304,0.638) (2.356,0.623) (2.409,0.609) (2.461,0.596) (2.513,0.583) (2.566,0.571) (2.618,0.560) (2.670,0.550) (2.723,0.541) (2.775,0.533) (2.827,0.526) (2.880,0.519) (2.932,0.514) (2.985,0.510) (3.037,0.508) (3.089,0.506) (3.142,0.505)}
\newcommand{\figvzero}{1.4948}
\newcommand{\figvlim}{0.5052}
\title{Integrability and Strong Cosmic Censorship in Gowdy Spacetimes}
\author{Sergio Luigi Cacciatori\thanks{Department of Science and High Technology, Universit\`a dell'Insubria, Via Valleggio 11, 22100 Como, Italy; INFN, Sezione di Milano, Via Celoria 16, 20133 Milano, Italy; Como Lake centre for AstroPhysics (CLAP), Como, Italy.} \and Pietro Ursino\thanks{Department of Mathematics and Informatics, Universit\`a degli Studi di Catania, Viale Andrea Doria 6, 95125 Catania, Italy. Member of GNSAGA--INdAM.}}
\date{}
\begin{document}
\maketitle
\begin{abstract}
We prove strong cosmic censorship for vacuum Gowdy spacetimes whose Cauchy hypersurfaces are $S^3$, $S^2\times S^1$ or lens spaces: for an open and dense set of initial data, the maximal globally hyperbolic development is $C^2$-inextendible, and its curvature is unbounded at every endpoint of the singularities away from the axes of symmetry. Together with Ringstr\"om's theorem for the torus, this establishes the conjecture within the Gowdy class for all spatial topologies, as asked by Chru\'sciel, Galloway and Pollack. The main new ingredient is an exact formula. At a spectral parameter fixed by an endpoint of the singularity, the Lax pair of the reduced Einstein equations expresses $\cos(\pi v_\infty)$, where $v_\infty$ is the asymptotic velocity, through the parallel transport of a flat $SU(2)$ connection along a segment of a Cauchy hypersurface. The formula also shows that extendible canonical data have infinite codimension, gives an alternative to the density theorem in Ringstr\"om's proof for the torus, relates the velocities at the two singularities, and yields an integer, computed from the data on a single slice, that counts spikes with sign.
\end{abstract}


\section{Introduction}\label{sec:introduction}

Strong cosmic censorship asserts that, for generic initial data, the maximal globally hyperbolic development (MGHD) of the Einstein equations is inextendible, so that the data determine the whole spacetime. Gowdy spacetimes \cite{Gowdy74} are the vacuum spacetimes with compact Cauchy hypersurfaces on which $T^2$ acts effectively by isometries, with spacelike orbits and vanishing twist constants. The Cauchy hypersurface is then $T^3$, $S^2\times S^1$, $S^3$ or a lens space. The Einstein equations essentially reduce to a wave map with values in the hyperbolic plane, and Gowdy spacetimes are the simplest spatially inhomogeneous vacuum cosmologies with nonlinear dynamics; see the review \cite{RingLRR}. On the torus, strong cosmic censorship within the Gowdy class was proved by Ringstr\"om \cite{RingVelocity,RingAnnals}. Extending his result to the other topologies is posed as an open problem in \cite[Appendix~A, item~(10)]{CGPSampler}. For nonpolarized data in these topologies no result on strong cosmic censorship was known at the time of the review \cite[Section~5]{RingLRR}, and we are not aware of any later one. In this paper we solve this problem.

The difficulty lies at the axes of symmetry, where one of the Killing fields vanishes. Near the singularity, the asymptotic velocity $v_\infty$ measures how fast the solution moves in the hyperbolic plane, and away from the axes the curvature blows up at every endpoint of the singularity where $v_\infty\ne1$ \cite{RingVelocity,RingAnnals}. At an axis, however, regularity of the metric forces $v_\infty$ to be one or three, as was observed by St\aa hl \cite{StahlSpherical}; see also \cite[Section~8.5]{RingLRR}. The value one is exactly the critical one, for which the curvature need not blow up. The generic condition of the toroidal theory, that $v_\infty\ne1$ at every endpoint, can therefore not be expected to hold up to the axes. Moreover, near the singularity the areal coordinates of the toroidal theory exist only in a region that excludes the axes, and the momentum constraint is replaced by the matching of the conical normalizations at the two axes and by compatibility conditions along two exceptional characteristics. Finally, extendible data are plentiful: on $S^3$ they include the Taub solution \cite{MT69} and, more generally, the smooth Gowdy-symmetric generalized Taub--NUT solutions of Beyer and Hennig \cite{BH12}, which depend on two free functions and possess a smooth past Cauchy horizon.

Our approach rests on an exact formula for $\cos(\pi v_\infty)$, which comes from the integrability of the reduced Einstein equations, and on a geometric obstruction to extensions that also applies at the axes (Section~\ref{sec:strategy}). Together they yield strong cosmic censorship in the remaining topologies (Theorem~\ref{thm:main}) and genericity in a stronger sense (Theorem~\ref{thm:families}). The formula also relates the two singularities of the development (Theorem~\ref{thm:speeds}), it can replace the density theorem in Ringstr\"om's proof on the torus, and it provides an integer, computed from the data on one slice, that counts spikes (Theorem~\ref{thm:spikes}).

\subsection{Main results}
The setting is described in detail in Section~\ref{sec:setting}. For a Gowdy topology $\Sigma$ let $\mathcal D(\Sigma)$ be the space of smooth vacuum Gowdy initial data on $\Sigma$, with the $C^\infty$ topology, and let $\mathcal D_{\rm can}(\Sigma)$ be its open and dense subset of canonical data. If $\Sigma\ne T^3$, the development of a canonical datum has two singular ends, at which the area of the orbits tends to zero. Along every causal curve that approaches a singular end, the coordinate $\theta\in[0,\pi]$ that labels the orbits has a limit, the endpoint of the curve; the endpoints $0$ and $\pi$ lie on the axes, and the others are called interior. The curvature is unbounded at an endpoint if the Kretschmann scalar is unbounded along every causal curve that approaches it, and a datum is $C^2$-inextendible if its MGHD admits no proper isometric embedding into a Lorentzian manifold with a metric of class $C^2$.

\begin{maintheorem}[Strong cosmic censorship]\label{thm:main}
Let $\Sigma$ be $S^3$, $S^2\times S^1$ or a lens space. There is an open and dense subset $\mathcal S(\Sigma)$ of $\mathcal D(\Sigma)$ such that every datum in $\mathcal S(\Sigma)$ is $C^2$-inextendible and has unbounded curvature at every interior endpoint of its singular ends.
\end{maintheorem}

This answers the question in \cite[Appendix~A, item~(10)]{CGPSampler}. For $\Sigma=T^3$ the corresponding statement is the theorem of Ringstr\"om \cite{RingAnnals}. The proof uses the extension only through bounds on its connection and its curvature near the boundary. Hence the developments in Theorem~\ref{thm:main} admit no extension with a locally Lipschitz metric and locally bounded curvature either, and in particular none of class $C^{1,1}$ (Remark~\ref{rem:regularity}).

Our second result concerns a stronger notion of genericity. Let $\mathcal K$ be a compact manifold, possibly with boundary. By a smooth family of canonical data with parameters in $\mathcal K$ we mean a map $\xi\mapsto(\gamma_\xi,K_\xi)$ from $\mathcal K$ to $\mathcal D_{\rm can}(\Sigma)$ for which $\gamma_\xi$ and $K_\xi$ are smooth on $\mathcal K\times\Sigma$. The space $C^\infty(\mathcal K,\mathcal D_{\rm can}(\Sigma))$ of these families, with its $C^\infty$ topology, is a Baire space. A subset is called residual if it contains a countable intersection of open and dense sets; it is then dense.

\begin{maintheorem}[Generic families]\label{thm:families}
Let $\Sigma$ be $T^3$, $S^3$, $S^2\times S^1$ or a lens space, and let $\mathcal K$ be a compact manifold of dimension $k\ge0$, possibly with boundary. For a residual set of families in $C^\infty(\mathcal K,\mathcal D_{\rm can}(\Sigma))$, every member of the family is $C^2$-inextendible and has unbounded curvature at all but at most $k$ interior endpoints of each of its singular ends.
\end{maintheorem}

Thus the extendible canonical data have infinite codimension, although they form an infinite-dimensional set: a generic family that depends on finitely many parameters does not meet them. To our knowledge, for $k\ge1$ this statement is new also for the torus. On the torus, the case $k=0$ can replace the density theorem of \cite{RingAnnals}, which is the main difficulty in Ringstr\"om's proof, in the proof of strong cosmic censorship (Proposition~\ref{prop:Storus}).

\subsection{An exact formula for the asymptotic velocity}
Near an interior endpoint the vacuum equations reduce to a wave map equation for a map $\Phi=(P,Q)$ into the hyperbolic plane with metric $dP^2+e^{2P}dQ^2$. The asymptotic speed $v_\infty\ge0$ at the endpoint is the limit of the speed of $\Phi$ with respect to the logarithm of the orbit area, see \eqref{eq:speed}. By the results of Ringstr\"om \cite{RingVelocity,RingAnnals} this limit exists, and the curvature is unbounded at every interior endpoint with $v_\infty\ne1$. Let $v_\infty^-$ and $v_\infty^+$ be the speeds at the past and at the future end.

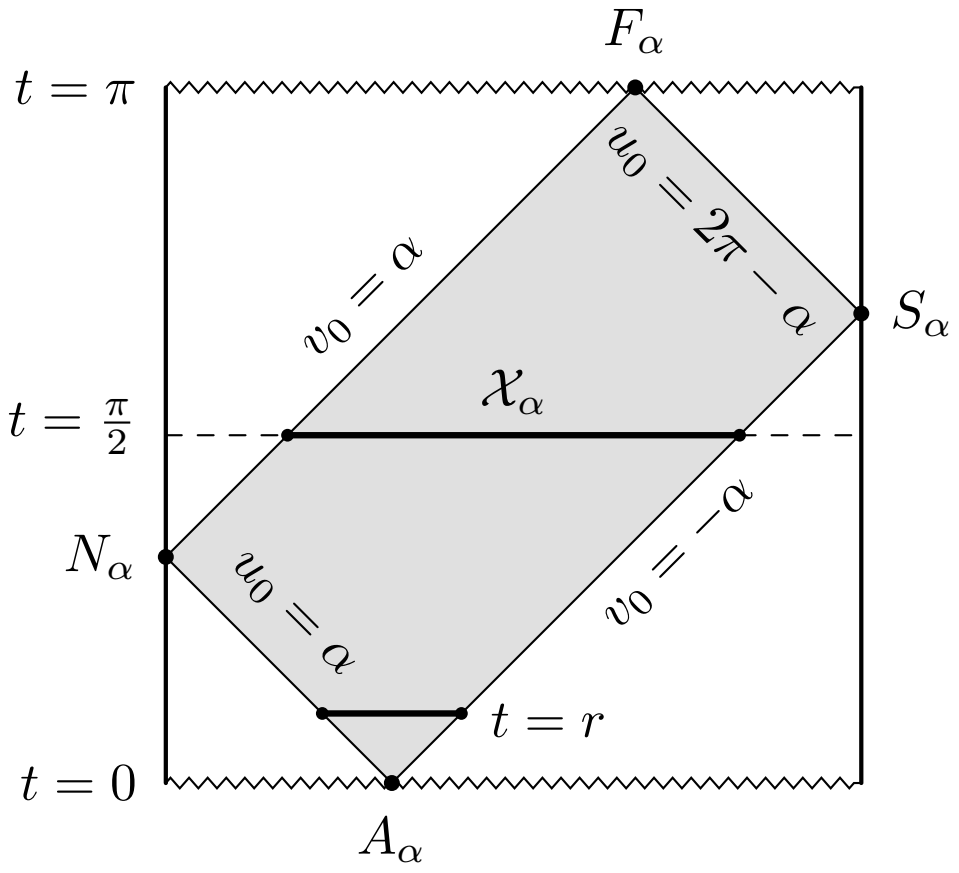
\begin{figure}[t]
\centering
\begin{tikzpicture}[x=1.15cm,y=1.15cm,font=\small,line cap=round]
 \fill[black!12] (0,1.3) -- (1.3,0) -- (4,2.7) -- (2.7,4) -- cycle;
 \draw[thick] (0,0) -- (0,4);
 \draw[thick] (4,0) -- (4,4);
 \draw[decorate,decoration={zigzag,segment length=3.5pt,amplitude=1pt}] (0,0) -- (4,0);
 \draw[decorate,decoration={zigzag,segment length=3.5pt,amplitude=1pt}] (0,4) -- (4,4);
 \draw (0,1.3) -- (1.3,0) -- (4,2.7) -- (2.7,4) -- cycle;
 \draw[dashed] (0,2) -- (4,2);
 \draw[very thick] (0.7,2) -- (3.3,2);
 \fill (0.7,2) circle (1.2pt) (3.3,2) circle (1.2pt);
 \draw[very thick] (0.9,0.4) -- (1.7,0.4);
 \fill (0.9,0.4) circle (1.2pt) (1.7,0.4) circle (1.2pt);
 \fill (0,1.3) circle (1.5pt) (1.3,0) circle (1.5pt) (4,2.7) circle (1.5pt) (2.7,4) circle (1.5pt);
 \node[left] at (-0.05,1.3) {$N_\alpha$};
 \node[below] at (1.3,-0.08) {$A_\alpha$};
 \node[right] at (4.05,2.7) {$S_\alpha$};
 \node[above] at (2.7,4.08) {$F_\alpha$};
 \node[left] at (-0.05,0) {$t=0$};
 \node[left] at (-0.05,4) {$t=\pi$};
 \node[left] at (-0.05,2.05) {$t=\frac\pi2$};
 \node[right] at (1.75,0.36) {$t=r$};
 \node[rotate=45] at (1.15,2.78) {$v_0=\alpha$};
 \node[rotate=45] at (2.95,1.32) {$v_0=-\alpha$};
 \node[rotate=-45] at (0.72,0.96) {$u_0=\alpha$};
 \node[rotate=-45] at (3.14,3.18) {$u_0=2\pi-\alpha$};
 \node at (2,2.25) {$\mathcal X_\alpha$};
\end{tikzpicture}
\caption{The rectangle $\mathcal X_\alpha$, bounded by the light rays that issue from the endpoint $\theta=\alpha$ of the past end, are reflected at the axes, and meet at the endpoint $\theta=\pi-\alpha$ of the future end. The matrices $\mathsf C_\alpha$ in Theorem~\ref{thm:speeds} and $\mathsf B_\alpha$ in \eqref{eq:base} are the parallel transports of the flat connection $\omega_\alpha$ along the upper and the lower thick segment.}
\label{fig:rect}
\end{figure}

The reduced equations are the compatibility conditions of a linear system with a spectral parameter \cite{BZ78,Maison78,BM87}. For an endpoint $\alpha$ of the past end we choose the parameter in such a way that the system degenerates on the light rays that issue from $\alpha$. Together with their reflections at the axes, these rays bound a rectangle $\mathcal X_\alpha$ in the canonical square, with one corner on each axis, the corner $\alpha$ at the past end and the corner $\pi-\alpha$ at the future end (Figure~\ref{fig:rect}). Inside $\mathcal X_\alpha$ the linear system is a flat $SU(2)$ connection. Its parallel transport along each side is a real rotation, the transport around a corner on an axis is a fixed matrix, and around a corner at a temporal end it is a matrix with the eigenvalues $e^{\pm i\pi v_\infty/2}$. Since the connection is flat, the transport along any curve that crosses the rectangle determines the speeds at both temporal corners. With the matrices
\[
 \sigma_1=\begin{pmatrix}0&1\\1&0\end{pmatrix},\qquad \sigma_3=\begin{pmatrix}1&0\\0&-1\end{pmatrix},\qquad J=\begin{pmatrix}0&1\\-1&0\end{pmatrix}.
\]
this gives the following formula.

\begin{maintheorem}[Asymptotic speeds]\label{thm:speeds}
Let $\Sigma$ be $S^3$, $S^2\times S^1$ or a lens space, and consider a datum in $\mathcal D_{\rm can}(\Sigma)$ with canonical coordinates $(t,\theta)$ and reduced fields $(P,Q)$.
\begin{enumerate}
\item[\textup{(i)}] For all $\theta\in(0,\pi)$ one has
$\cos\bigl(\pi v_\infty^-(\theta)\bigr)=\cos\bigl(\pi v_\infty^+(\pi-\theta)\bigr)$.
\item[\textup{(ii)}] Let $\alpha\in(0,\pi)$, $\alpha\ne\frac\pi2$, and $w=\bigl(\frac{\sin\theta-\cos\alpha}{\sin\theta+\cos\alpha}\bigr)^{1/2}$. On the interval $\{\theta:\sin\theta>|\cos\alpha|\}$ of the slice $t=\frac\pi2$ let $\Psi$ be the $SU(2)$-valued solution of the linear equation
\begin{equation}\label{eq:linear}
 \Psi_\theta=\tfrac14\Psi\Bigl\{i(w+w^{-1})\bigl(P_t\sigma_3+e^PQ_t\sigma_1\bigr)+i(w-w^{-1})\bigl(P_\theta\sigma_3+e^PQ_\theta\sigma_1\bigr)-2e^PQ_\theta J\Bigr\}
\end{equation}
that is equal to the identity at the left endpoint, and let $\mathsf C_\alpha$ be its value at the right endpoint. Then the common value in \textup{(i)} for $\theta=\alpha$ is $-\frac12\operatorname{tr}(\mathsf C_\alpha\mathsf C_\alpha^T)$.
\item[\textup{(iii)}] The functions $\cos(\pi v_\infty^-)$ and $\cos(\pi v_\infty^+)$ extend to smooth functions of $\theta\in[0,\pi]$, and they are equal to $-1+O(\sin^4\theta)$.
\end{enumerate}
\end{maintheorem}

Thus the asymptotic speeds are determined, up to sign and even integers, by a linear equation on a Cauchy hypersurface. In Example~\ref{ex:explicit} this equation is solved by hand for an explicit datum on $S^3$ with $v_\infty^\pm(\theta)=|\cos\theta|$. Part~(i) relates the two singularities, because the light rays that leave the past end at $\theta$ are reflected at the axes and meet again at the future end at $\pi-\theta$; we are not aware of a previous occurrence of this relation. In particular $v_\infty^-(\theta)=v_\infty^+(\pi-\theta)$ if both speeds are at most one. If the speed is equal to one on an interval of endpoints of the past end, as is the case for a solution with a smooth past Cauchy horizon, then the speeds at the future end are odd integers on the reflected interval. This is in accordance with a theorem of Hennig and Ansorg \cite{HA10}: if a solution on $S^2\times S^1$ has a regular past Cauchy horizon, then it has a regular future Cauchy horizon as well, unless a certain conserved quantity vanishes.

Part~(iii) describes the behavior at the axes. For generic data the deviation of $\cos(\pi v_\infty)$ from $-1$ is of exact order $\sin^4\theta$ (Section~\ref{sec:axes}), so that the speed is not an odd integer, and in particular not critical, at the endpoints close to the axes. This is how the difficulty at the axes is overcome. The smoothness of $\cos(\pi v_\infty)$ is in contrast to the behavior of $v_\infty$, which is in general not continuous: at a true spike \cite{RW01} the speed jumps from $1-\delta$ to $1+\delta$ with some $\delta\in(0,1)$, and these two values have the same cosine. On the torus, $\cos(\pi v_\infty)$ is given by an analogous formula, and it is a smooth function on $S^1$ (Proposition~\ref{prop:torus}).

\subsection{Cauchy horizons and spikes}
Theorem~\ref{thm:main} applies in particular near the classical solutions with Cauchy horizons. Let $0<|a|<m$, and consider the region $r_-<r<r_+$ between the horizons $r_\pm=m\pm\sqrt{m^2-a^2}$ of the Kerr metric with mass $m$ and specific angular momentum $a$, in Boyer--Lindquist coordinates $(\hat t,r,\theta,\varphi)$. For $b>0$ and $\nu\in\mathbb R$ let $\cM_{b,\nu}$ be the quotient of this region by the isometry $(\hat t,\varphi)\mapsto(\hat t+2\pi b,\varphi+2\pi\nu)$. It is a nonpolarized Gowdy spacetime with Cauchy hypersurfaces $S^2\times S^1$; for this interpretation of the Kerr metric see \cite{OR98,HA10}.
\begin{maincorollary}[The horizons of Kerr and Taub]\label{cor:kerr}
The spacetime $\cM_{b,\nu}$ is the MGHD of a datum $d_{b,\nu}\in\mathcal D(S^2\times S^1)$, and it has a smooth extension across both $r=r_-$ and $r=r_+$. However, an open dense set of data in every neighborhood of $d_{b,\nu}$ in $\mathcal D(S^2\times S^1)$ has the properties stated in Theorem~\ref{thm:main}. The same is true for the Taub solution and its two Cauchy horizons, with $\mathcal D$ in place of $\mathcal D(S^2\times S^1)$.
\end{maincorollary}
Thus, within $T^2$ symmetry, neither of the two horizons survives a generic perturbation. For Gowdy perturbations of the Taub--NUT solutions with a positive cosmological constant, curvature singularities in place of the Cauchy horizons were found numerically by Beyer \cite{Beyer08}. Corollary~\ref{cor:kerr} should be distinguished from the stability problem for the interior of black holes, where the perturbations are expected to decay along the event horizon. For data that model this decay, the Cauchy horizon of Kerr persists with a continuous metric \cite{DL25}, and it becomes a weak null singularity under a further assumption that is expected to hold for generic perturbations \cite{LS26}. In $\cM_{b,\nu}$ the Killing time is periodic, both horizons are compact, and no such decay is available.

Numerical simulations of Berger and Moncrief \cite{BM93} showed that solutions on the torus develop spikes: at isolated endpoints the speed exceeds one, although it is smaller than one at all neighboring endpoints. Solutions with spikes were constructed by Rendall and Weaver \cite{RW01} and, in closed form, by Lim \cite{Lim08}; for a recent analysis of the dynamics near the singularity in the presence of spikes see \cite{Li24}. Ringstr\"om \cite{RingAnnals} proved that generic solutions on the torus have finitely many true spikes, that their speed there lies in $(1,2)$, and that it lies in $(0,1)$ at all other endpoints. The linear equation behind Theorem~\ref{thm:speeds} also counts these spikes.

Let $\mathcal S(T^3)$ be the set of data in $\mathcal D(T^3)$ for which the speed is not an odd integer at any endpoint. This set is open and dense (Proposition~\ref{prop:Storus}). For $r>0$ and $z_0\in S^1$ let $\sB_{z_0}(r)\in SU(2)$ be the transport matrix of the linear equation along the interval $|z-z_0|\le r$ of the slice on which the area of the orbits is a fixed multiple of $r$ (Proposition~\ref{prop:torus}). By the formula for the speed, the complex number
\[
 f_r(z_0)=\tfrac12\operatorname{tr}\sB_{z_0}(r)-\tfrac i2\operatorname{tr}\bigl(J\,\sB_{z_0}(r)\bigr)
\]
has the absolute value $|\cos(\frac12\pi v_\infty(z_0))|$. For data in $\mathcal S(T^3)$ the closed curve $f_r:S^1\to\mathbb C$ therefore does not pass through the origin. We denote its winding number around the origin by $W$.
\begin{maintheorem}[Spikes on the torus]\label{thm:spikes}
Consider data in $\mathcal S(T^3)$.
\begin{enumerate}
\item[\textup{(i)}] The integer $W$ does not depend on $r$, and it is locally constant on $\mathcal S(T^3)$.
\item[\textup{(ii)}] If $W\ne0$, then there is an endpoint with $v_\infty>1$. If in addition $v_\infty<3$ at all endpoints, then there are at least $|W|$ endpoints with $v_\infty>1$.
\item[\textup{(iii)}] For data in the generic set of \cite[Definition~4]{RingAnnals}, $W$ is the number of true spikes, each of them counted with a sign $\pm1$, which is given in \eqref{sp:sum}.
\item[\textup{(iv)}] Every integer occurs as a value of $W$. In particular, $\mathcal S(T^3)$ has infinitely many connected components.
\end{enumerate}
\end{maintheorem}

The integer $W$ is read off from the data on a single slice, at an arbitrary time, and no knowledge of the evolution is needed. In this sense spikes can be predicted from the data. Figure~\ref{sp:fig:loop} in Section~\ref{sec:spikes} shows how a single spike contributes to $W$. Since generic data are dense, every set $\{W=n\}$ contains generic data; the number of their true spikes is at least $|n|$ and has the parity of $n$. By \cite[Proposition~3]{RingAnnals} the number of true spikes of a generic solution does not change under small perturbations. Theorem~\ref{thm:spikes} shows that their signed number does not change even under large deformations, as long as no speed becomes an odd integer; a family with one parameter cannot avoid the data with an odd speed in general (Remark~\ref{rem:optimal}). If there are axes, the same construction counts spikes in intervals of endpoints. In a companion paper \cite{CUends} we show that, along a family of data, the signed numbers of spikes in an interval $(a,b)$ of endpoints of the past end and in the reflected interval $(\pi-b,\pi-a)$ of the future end change by the same amount. There we also use the formula to explain a rule that Garfinkle and Weaver \cite{GW03} found in numerical simulations of spikes with a reflection symmetry.

\subsection{Strategy of the proof}\label{sec:strategy}
The inextendibility part rests on a geometric observation that does not involve the asymptotic velocity (Lemma~\ref{lem:npboundary}). It extends to the axes an argument that we used for the torus in \cite{CUmm}. A boundary chart of a hypothetical extension contains, below the boundary, a collar of depth $s$ whose volume is at least $cs$. If all its vertical lines ended on the same orbit $\theta_*$, the collar would lie in the set $|\theta-\theta_*|\le t$. On this set the null constraints bound the conformal factor, while the orbit area is bounded by a power of $s$, because the Killing fields and their derivatives remain bounded in the extension. The resulting upper bound for the volume is $o(s)$, a contradiction; at an axis the argument distinguishes the cases of a zero and a nonzero limiting Killing Gram matrix. This reduces the inextendibility problem to ruling out an angular interval of bounded curvature, rather than describing every possible asymptotic spike or proving blow-up along every individual axial generator. In terms of the asymptotic speed, the development of a canonical datum can have a $C^2$ extension only if the speed is equal to one on a whole interval of endpoints (Lemma~\ref{lem:criterion}). It remains to exclude this for generic data and in generic families. On the torus the density of data without critical endpoints, that is endpoints of speed one, is the main difficulty in \cite{RingAnnals}. If there are axes, one also has to prevent critical endpoints from accumulating there.

Theorem~\ref{thm:speeds} settles these questions. An endpoint is critical only if the transport matrix, an element of the three-dimensional group $SU(2)$, lies on a certain closed curve. These are two conditions on the data for each endpoint, and we show by perturbations on a single slice that the conditions at different endpoints are independent. The parameters of a family of dimension $k$ and the positions of $k+1$ endpoints are $2k+1$ variables, whereas $2k+2$ conditions hold if all these endpoints are critical. This is the reason for Theorem~\ref{thm:families}, and the argument does not use the density theorem of \cite{RingAnnals}. Near an axis the rectangle $\mathcal X_\alpha$ shrinks to one of the exceptional characteristics. There the transport can be expanded in powers of $\alpha$, and the leading coefficient is different from zero for generic data; this implies that the set in Theorem~\ref{thm:main} is open.

For the spikes we regard $SU(2)$ as the unit sphere in $\mathbb R^4$. The transport matrix along a short segment is the endpoint of a curve in this sphere whose length, after a rotation, is at most $\frac12\pi N$, where $N$ is a bound for the velocity on the segment. Since $N$ decreases to $v_\infty$ at the singularity, the curve $f_r$ in Theorem~\ref{thm:spikes} does not wind around the origin where $v_\infty<1$. Near a spike we apply the Gowdy-to-Ernst transformation twice. This reduces the speed from $v$ to $|2-v|$ and changes $f_r$ by an explicit phase, which makes one turn or none.

For $\Sigma=T^3$ the obstruction was proved in \cite{CUmm}. We include the short proof (Lemma~\ref{lem:torusboundary}), so that the paper is self-contained. Among the Gowdy spacetimes, \cite{CUmm} considers only those on $T^3$, and it contains neither the formula for the asymptotic speed nor its consequences.

\subsection{Context and open questions}
In the formulation that goes back to Penrose \cite{Penrose79}, Moncrief and Eardley \cite{ME81} and Chru\'sciel \cite{Chrusciel91}, strong cosmic censorship states that, for generic initial data, the MGHD constructed by Four\`es-Bruhat \cite{FB52} and by Choquet-Bruhat and Geroch \cite{CBG69} is not isometric to a proper open subset of a larger Lorentzian manifold of a prescribed regularity; see \cite{Isenberg15,VdM25} for surveys. The restriction to generic data is necessary: the Taub solution extends across compact Cauchy horizons \cite{MT69}, and it does so in inequivalent ways \cite{CI93}. Gowdy spacetimes have long served as a test case; see, among many others, \cite{CC04,CL04,IM90,KR98,Moncrief81,RW01,RingWave}. The polarized problem was treated by Chru\'sciel, Isenberg and Moncrief \cite{CIM90}, for all Gowdy topologies, and the general toroidal problem by Ringstr\"om \cite{RingVelocity,RingAnnals}, who proved $C^2$-inextendibility for a set of data that is open in the $C^1\times C^0$ topology and dense in the $C^\infty$ topology; see also \cite{RingSurvey2025}. For individual data on the torus we proved in \cite{CUmm} that the MGHD is $C^2$-inextendible if the asymptotic velocity differs from one on a dense set of endpoints of the singularity. For related symmetry classes, with matter or with a cosmological constant, inextendibility arguments that avoid a detailed description of the singularity are due to Dafermos and Rendall \cite{DR05} and to Smulevici \cite{Smulevici08}.

All statements in this paper are relative to $T^2$ symmetry. Stability of big bang singularities without symmetry, or in vacuum under polarized $U(1)$ symmetry, is a different problem, for which we refer to \cite{FRS23}. The proof of Theorem~\ref{thm:speeds} uses the integrability of the reduced equations, so that the argument does not extend directly to solutions with nonzero twist constants or with general matter. For a recent use of the Lax pair near the singularity, in the construction of observables, see \cite{NJ26}. Theorem~\ref{thm:families} concerns canonical data. If $\Sigma\ne T^3$, a datum fails to be canonical only if one of the null derivatives of $\Phi$, which have two components, vanishes at a zero of the corresponding null derivative of the area (Section~\ref{sec:nonpolgeometry}). One therefore expects such data in families with two or more parameters, and we do not know the structure of their developments. Theorem~\ref{thm:spikes} and its counterpart with axes in \cite{CUends} count spikes with sign, but if there are axes we do not know whether generic solutions have only finitely many of them; numerical simulations on $S^2\times S^1$ \cite{Garfinkle99} show spikes at isolated points, as on the torus. Finally, we do not address extensions of lower regularity than in Remark~\ref{rem:regularity}, which are excluded in other situations in \cite{SbierskiJDG,SbierskiLip}.

\subsection{Organization}
Section~\ref{sec:setting} fixes the setting and the conventions. Section~\ref{sec:nonpol} establishes the canonical geometry, and Section~\ref{sec:boundary} proves the boundary-volume obstruction, including the case of the torus. Section~\ref{sec:npresidual} recalls the asymptotic speed and contains a criterion for extendibility. Section~\ref{sec:s2s1} deals with canonical data and their perturbations. Theorem~\ref{thm:speeds} is proved in Section~\ref{sec:lax}, Theorem~\ref{thm:families} in Section~\ref{sec:families}, Theorem~\ref{thm:main} in Section~\ref{sec:generic}, and Corollary~\ref{cor:kerr} in Section~\ref{sec:kerr}. Section~\ref{sec:spikes} contains the proof of Theorem~\ref{thm:spikes}.

\section{Setting}\label{sec:setting}

\subsection{Gowdy data}
Let $\mathcal D$ be the space of smooth vacuum Gowdy initial data on a fixed $S^3$ with its standard effective $T^2$ action and primitive angular periods $2\pi$, without a polarization restriction. Give $\mathcal D$ the relative $C^\infty$ topology on the pair of physical Cauchy tensors $(\gamma,K)$. We use signature $(-+++)$ and $K=-\frac12\mathcal L_n\gamma$, with $n$ future directed. The vacuum constraints are
\[
 R_\gamma+H^2-|K|^2=0,\qquad \nabla^i(K_{ij}-H\gamma_{ij})=0,\qquad H=\tr_\gamma K.
\]

We consider all spatial topologies $\Sigma$ of Gowdy spacetimes. On $S^2\times S^1$ the first factor of $T^2$ acts by rotations of $S^2$ about a fixed axis, and the second one by rotations of $S^1$. Let $p\ge1$ and $q$ be coprime integers, and let $\Gamma\subset T^2$ be the cyclic group generated by $(e^{2\pi i/p},e^{2\pi iq/p})$, which acts freely on $S^3$. On the lens space $L(p,q)=S^3/\Gamma$ we take the induced action of $T^2$. For these manifolds let $\mathcal D(\Sigma)$ be the space of smooth vacuum data on $\Sigma$ that are invariant under $T^2$, with the relative $C^\infty$ topology, and let $\mathcal D(S^3)=\mathcal D$. The twist constants vanish automatically. On $T^3=S^1\times T^2$ the group acts by translations of the second factor. Here $\mathcal D(T^3)$ consists of the smooth $T^2$-invariant vacuum data with vanishing twist constants for which the area of the orbits is not constant in the development; the data that are excluded by the last condition are flat.

\subsection{Inextendibility}
We call a datum $C^2$-inextendible if its MGHD admits no proper $C^2$ isometric embedding into a connected four-dimensional Lorentzian manifold. Here the target carries a Lorentzian metric of class $C^2$; it is not required to satisfy the Einstein equations, to be globally hyperbolic or time orientable, or to inherit the symmetry. All genericity and stability statements in this paper are relative to the indicated symmetry class. We write $\Kr=R_{abcd}R^{abcd}$ for the Kretschmann scalar; unboundedness refers to its absolute value, not to positive definiteness of this Lorentzian contraction.

\subsection{Canonical data, singular ends and endpoints}
If $\Sigma\ne T^3$, the orbits are labeled by a coordinate $\theta\in[0,\pi]$ whose endpoints correspond to the axes. For an open and dense set $\mathcal D_{\rm can}(\Sigma)$ of data, which are called canonical, Chru\'sciel \cite{Chrusciel90} constructed global coordinates $t\in(0,\pi)$ and $\theta$ on the orbit space of the development (Section~\ref{sec:nonpol}). The development has two temporal ends, the past end $t\downarrow0$ and the future end $t\uparrow\pi$, and the area of the orbits tends to zero at both of them. If $\Sigma=T^3$, we put $\mathcal D_{\rm can}(T^3)=\mathcal D(T^3)$. The orbits are labeled by a coordinate $z\in S^1$, and the area takes all values in $(0,\infty)$ \cite{Moncrief81}. We choose the time orientation for which it increases. The development is then future causally geodesically complete \cite{RingWave}, and the area tends to zero only at the past end. We call a temporal end singular if the area of the orbits tends to zero there, although the metric may extend smoothly through it. Along a causal curve that approaches a singular end the coordinate $\theta$, respectively $z$, has a limit, which we call the endpoint of the curve. An endpoint is called interior if it does not lie on an axis. Thus the interior endpoints of a singular end form the interval $(0,\pi)$ if $\Sigma\ne T^3$, and the circle $S^1$ if $\Sigma=T^3$. We say that the curvature is unbounded at an endpoint if $\Kr$ is unbounded along every causal curve that approaches this endpoint.

Throughout, $C$ and $c$ denote positive constants that may change from line to line, and subscripts indicate the quantities on which they depend.

\section{Canonical coordinates}\label{sec:nonpol}
\subsection{The canonical square and null constraints}\label{sec:nonpolgeometry}
We use the canonical-square existence theorem of Chru\'sciel \cite[Prop.~5.1, Thms.~6.1 and 6.3]{Chrusciel90}. The open dense canonical class $\mathcal D_{\rm can}$ is the generic class in the sense of \cite[Prop.~5.1 and Thm.~6.1]{Chrusciel90}: each of the two null area derivatives has exactly one zero on the initial orbit interval and that zero is simple (with the sign convention of that reference). The fixed action and the two primitive generators are kept throughout; the canonical coordinates are a gauge for the physical data, not an additional restriction on them. The MGHD of a datum in $\mathcal D_{\rm can}$ contains the full Gowdy square with regular axes and compact Cauchy slices, with metric
\begin{equation}\label{npmetric}
 g=A^2(-dt^2+d\theta^2)+G_{ab}\,dx^a dx^b,\quad A=e^B,\quad
 R=\sqrt{\det G}=\ell\sin t\sin\theta,\quad \ell>0.
\end{equation}
Here $0<t<\pi$, $0\leq\theta\leq\pi$. The initial hypersurface may be a spacelike graph in the square. For principal orbits write
\[
 G=R\begin{pmatrix}e^P&e^P Q\\ e^P Q&e^{-P}+e^P Q^2\end{pmatrix},\qquad
 \Phi=(P,Q),\quad h=dP^2+e^{2P}dQ^2.
\]
With $u_0=t+\theta$, $v_0=t-\theta$ (these symbols are used only for the null coordinates), the wave map and the null constraints are
\begin{equation}\label{npnull}
 2R D_{v_0}\Phi_{u_0}+R_{u_0}\Phi_{v_0}+R_{v_0}\Phi_{u_0}=0,
 \qquad B_i=\frac{R_{ii}}{2R_i}-\frac{R_i}{4R}+\frac{R}{4R_i}|\Phi_i|_h^2.
\end{equation}
Here $i$ stands for $u_0$ or $v_0$, $D$ is the covariant derivative along $\Phi$ defined by $h$, and $\langle\cdot,\cdot\rangle$, $|\cdot|_h$ are the inner product and the norm of $h$; the subscript $h$ is omitted from now on.
Indeed $R=\ell(\cos v_0-\cos u_0)/2$, and the horizontal Ricci equation is
\[\Ric^{(4)}_{ij}=\Ric^{(2)}_{ij}-R^{-1}\nabla_i\nabla_jR+\frac{R_iR_j}{2R^2}-\frac12\langle\Phi_i,\Phi_j\rangle.\]
The exceptional characteristics are $v_0=0$ and $u_0=\pi$. Their compatibility conditions are $2R_{ii}+R|\Phi_i|^2=0$ on $R_i=0$. They propagate by
\begin{equation}\label{npcompat}
 \partial_{v_0}(R|\Phi_{u_0}|^2)=-R_{u_0}\langle\Phi_{u_0},\Phi_{v_0}\rangle,
 \quad \partial_{u_0}(R|\Phi_{v_0}|^2)=-R_{v_0}\langle\Phi_{u_0},\Phi_{v_0}\rangle.
\end{equation}
The constraint form is closed, with $\partial_{v_0}B_{u_0}=R_{u_0}R_{v_0}/(4R^2)-\langle\Phi_{u_0},\Phi_{v_0}\rangle/4$. Thus compatibility on the initial graph permits smooth division at the simple zeros.

{The same identities explain the genericity condition. In arbitrary null coordinates $R_{u_0}$ is a function of $u_0$ alone, and at each of its zeros the constraint gives $2R_{u_0u_0}=-R|\Phi_{u_0}|^2\le0$. Regularity gives $R_{u_0}>0$ at the north axis $\theta=0$ and $R_{u_0}<0$ at the south axis $\theta=\pi$. Hence, if all zeros of $R_{u_0}$ on the initial curve are simple, there is exactly one of them, and the same argument applies to $R_{v_0}$. A datum therefore fails to be canonical only if $\Phi_{u_0}$ or $\Phi_{v_0}$ vanishes at a zero of the corresponding derivative of the area. Lemma~\ref{lem:dense} turns this observation into a direct proof that canonical data are open and dense, and Lemma~\ref{lem:whole} shows that the canonical square is the whole MGHD. The canonical square is sketched in Figure~\ref{fig:square}.

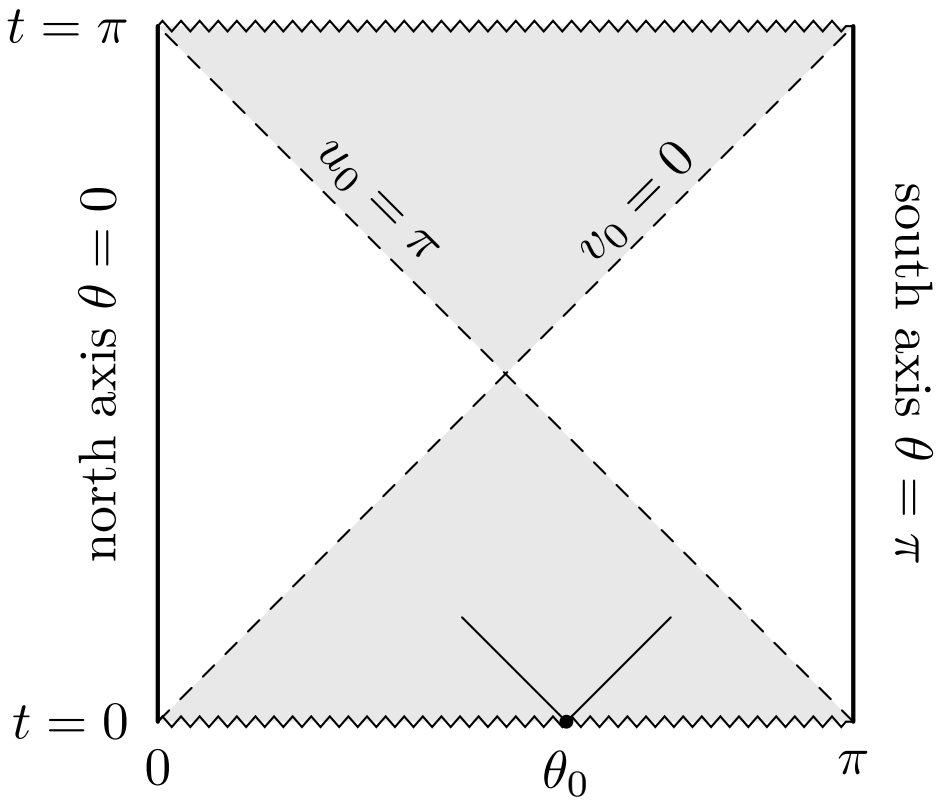
\begin{figure}[t]
\centering
\begin{tikzpicture}[x=1.15cm,y=1.15cm,font=\small,line cap=round]
 \fill[black!9] (0,0) -- (4,0) -- (2,2) -- cycle;
 \fill[black!9] (0,4) -- (4,4) -- (2,2) -- cycle;
 \draw[dashed] (0,0) -- (4,4);
 \draw[dashed] (4,0) -- (0,4);
 \draw[thick] (0,0) -- (0,4);
 \draw[thick] (4,0) -- (4,4);
 \draw[decorate,decoration={zigzag,segment length=3.5pt,amplitude=1pt}] (0,0) -- (4,0);
 \draw[decorate,decoration={zigzag,segment length=3.5pt,amplitude=1pt}] (0,4) -- (4,4);
 \draw (2.35,0) -- (1.75,0.6) (2.35,0) -- (2.95,0.6);
 \fill (2.35,0) circle (1.3pt);
 \node[below] at (2.35,-0.05) {$\theta_0$};
 \node[below] at (0,-0.05) {$0$};
 \node[below] at (4,-0.05) {$\pi$};
 \node[left] at (-0.05,0) {$t=0$};
 \node[left] at (-0.05,4) {$t=\pi$};
 \node[rotate=90] at (-0.35,2) {north axis $\theta=0$};
 \node[rotate=-90] at (4.35,2) {south axis $\theta=\pi$};
 \node[rotate=45] at (2.75,2.98) {$v_0=0$};
 \node[rotate=-45] at (1.25,2.98) {$u_0=\pi$};
\end{tikzpicture}
\caption{The canonical square. The horizontal sides are the two temporal ends, the vertical sides the two axes. On the dashed exceptional characteristics $v_0=0$ and $u_0=\pi$ a null derivative of the area vanishes. Areal coordinates are available in the shaded triangles (Section~\ref{sec:areal}). Every causal curve with angular endpoint $\theta_0$ eventually lies in the cone $|\theta-\theta_0|\le t$.}
\label{fig:square}
\end{figure}
}

{\subsection{The other topologies}\label{sec:topologies}
\emph{The manifold $S^2\times S^1$.} Let $\partial_{x^1}$ generate the rotations of $S^2$ and $\partial_{x^2}$ those of $S^1$. Canonical data are defined as on the sphere: each of the two null derivatives of the orbit area has exactly one zero on the initial orbit interval, and this zero is simple. By \cite[Theorem~6.3]{Chrusciel90}, see also \cite[Section~2.3.3]{RingLRR}, the MGHD of a canonical datum contains a canonical square with metric \eqref{npmetric} and with the same function $R=\ell\sin t\sin\theta$. The canonical squares of $S^2\times S^1$ and of $S^3$ differ only in the behavior at one axis, because now $\partial_{x^1}$ vanishes on both of them. Accordingly $P=\log\sin\theta+\hat p$, where $\hat p$ and $Q$ are smooth and even at both axes, and at both axes the conical condition reads $2B=\hat p+\log(\ell\sin t)$.

\emph{Lens spaces.} Since $\Gamma\subset T^2$, every $T^2$-invariant tensor on $S^3$ is $\Gamma$-invariant. Pull-back under $S^3\to L(p,q)$ is therefore a homeomorphism from $\mathcal D(L(p,q))$ onto $\mathcal D(S^3)$, and we define $\mathcal D_{\rm can}(L(p,q))$ as the preimage of $\mathcal D_{\rm can}(S^3)$. Let $M$ be the canonical square of a datum in $\mathcal D_{\rm can}(S^3)$. The group $\Gamma$ acts freely on $M$ by isometries, and $M/\Gamma$ is a globally hyperbolic development of the corresponding datum on $L(p,q)$. The functions $t$, $\theta$, $A$, $R$, the Killing fields and their Gram matrix descend to $M/\Gamma$, the slices of constant $t$ are the compact Cauchy hypersurfaces $S^3/\Gamma$, and volumes are divided by $p$. We call $M/\Gamma$ a canonical square as well.

\emph{The torus.} For data in $\mathcal D(T^3)$ the gradient of the orbit area $R$ is timelike \cite{Chrusciel90,Moncrief81}. Hence $R$ and a conjugate harmonic function can be used as coordinates on the orbit space. We write $R=c\rho$, where the constant $c>0$ is chosen such that the conjugate function $z$ of $\rho$ has period $2\pi$. The MGHD is given by $0<\rho<\infty$ and $z\in S^1=\mathbb R/2\pi\mathbb Z$ \cite{Moncrief81}. Locally in $z$ the metric is
\begin{equation}\label{eq:torusmetric}
 g=e^{2\widetilde B}(-d\rho^2+dz^2)+G_{ab}\,dx^adx^b,\qquad \sqrt{\det G}=c\rho,
\end{equation}
where $G$ is expressed by $R=c\rho$ and by $\Phi=(P,Q)$ as above, and $P$, $Q$ and $\widetilde B$ are periodic in $z$.
}

\section{The boundary-volume obstruction}\label{sec:boundary}
In this section we show that the boundary of an extension of a Gowdy spacetime cannot lie over a single orbit. For $T^3$-Gowdy spacetimes this was shown in \cite[Section~2]{CUmm}. The argument is short, and we include it in Section~\ref{sec:boundarytorus}, so that the present paper does not depend on \cite{CUmm}. The new point is the behavior at the axes, where the orbits degenerate and the conformal factor is not controlled by the power of $t$ that is available at interior endpoints. We work with extensions of a regularity that includes $C^2$.

\subsection{Extensions and boundary charts}\label{sec:charts}
\begin{definition}\label{def:regular}
Let $(M,g)$ be a smooth time-oriented Lorentzian manifold of dimension four. A \emph{$C^0$ extension} of $M$ is an isometric embedding of $M$ into a connected smooth four-dimensional manifold $\widetilde M$ with a continuous Lorentzian metric $\tilde g$, whose image is not all of $\widetilde M$. We identify $M$ with its image. The extension is called \emph{regular} if $\tilde g$ is locally Lipschitz and the curvature of $g$ is locally bounded, that is, for every chart of $\widetilde M$ and every compact subset $K$ of its domain the components of the Riemann tensor of $g$ are bounded on $M\cap K$.
\end{definition}

No field equation, time orientation or symmetry is required on $\widetilde M$.

\begin{lemma}\label{lem:C11}
Every extension whose metric has locally Lipschitz first derivatives, in particular every $C^2$ extension, is regular.
\end{lemma}
\begin{proof}
Let $K$ be a closed coordinate ball in the domain of a chart, and let $\Lambda$ be a Lipschitz constant on $K$ for the first derivatives of $\tilde g$. On the open set $M\cap\operatorname{int}K$ the metric $\tilde g=g$ is smooth, and each of its second derivatives is a limit of difference quotients of first derivatives along segments in $K$. Hence the second derivatives are bounded by $\Lambda$ there. The Riemann tensor is a polynomial in $\tilde g^{-1}$, $\partial\tilde g$ and $\partial^2\tilde g$, and it is therefore bounded on $M\cap\operatorname{int}K$. A general compact set is covered by finitely many such balls.
\end{proof}

Let $M$ be globally hyperbolic and let a $C^0$ extension be given. The \emph{future boundary} $\partial^+M$ is the set of points $p\in\partial M$ for which there is a timelike curve $\gamma:[-1,0]\to\widetilde M$ with $\gamma([-1,0))\subset M$ and $\gamma(0)=p$ such that $\gamma|_{[-1,0)}$ is future directed in $M$. The \emph{past boundary} $\partial^-M$ is defined in the same way. By \cite[Lemma~2.17]{SbierskiJDG}, see also \cite[Lemma~3.2]{GLS}, at least one of them is not empty. If $p\in\partial^+M$, then by \cite[Proposition~2.2]{Sbierski18}, see also \cite[Section~2]{SbierskiUnique}, for every $\delta>0$ there are a chart $x=(x^0,y)$ of $\widetilde M$ around $p$, with values in $(-\varepsilon_0,\varepsilon_0)\times(-\varepsilon_1,\varepsilon_1)^3$, in which
\begin{equation}\label{eq:mink}
 |\tilde g_{\mu\nu}-m_{\mu\nu}|<\delta,\qquad m=\operatorname{diag}(-1,1,1,1),
\end{equation}
and a Lipschitz function $F:(-\varepsilon_1,\varepsilon_1)^3\to(-\varepsilon_0,\varepsilon_0)$ such that the set $\{x^0<F(y)\}$ is contained in $M$ and the graph $\{x^0=F(y)\}$ is contained in $\partial^+M$. If $p\in\partial^-M$, one reverses the time orientation of $M$.

We fix $\delta=\frac1{10}$. Then the coordinate lines $c_y(x^0)=(x^0,y)$ are timelike. After shrinking the chart we choose a closed ball $D\subset(-\varepsilon_1,\varepsilon_1)^3$ of positive radius and a number $x^0_*<\min_DF$ such that the region
\[
 \mathcal R=\{(x^0,y):\ y\in D,\ x^0_*\le x^0<F(y)\}\subset M
\]
has compact closure in the domain of the chart. We call $(x,F,D)$ a \emph{boundary chart}. On $\mathcal R$ the density $\sqrt{|\det\tilde g|}$ lies between two positive constants, and the Christoffel symbols of $g$ are bounded, because $\tilde g$ is Lipschitz on the closure of $\mathcal R$. If the extension is regular, the components of the curvature of $g$ are bounded on $\mathcal R$ as well. The region $\mathcal R$ is connected, and the lines $c_y$ are timelike. Hence, oriented by increasing $x^0$, they are either all future directed or all past directed in $M$.

Let $s_0=\min_D(F-x^0_*)$. For a closed ball $D'\subset D$ and $0<s\le s_0$ we call
\[
 V_s(D')=\{(x^0,y):\ y\in\operatorname{int}D',\ F(y)-s<x^0<F(y)\}
\]
the \emph{collar} of depth $s$ over $D'$. Its coordinate volume is $s|D'|$, where $|D'|$ is the Euclidean volume of $D'$. Hence
\begin{equation}\label{eq:lowervol}
 \Vol_g(V_s(D'))\ge c\,s\,|D'|
\end{equation}
with a constant $c>0$ that depends only on the boundary chart.

The bound on the Killing fields in the next lemma is a standard consequence of the Killing transport equations; compare \cite{DR05}. We use the Killing identity $\nabla_\mu\nabla_\nu Y_\lambda=-R_{\nu\lambda\mu}{}^\sigma Y_\sigma$, where $(\nabla_\mu\nabla_\nu-\nabla_\nu\nabla_\mu)\omega_\lambda=R_{\mu\nu\lambda}{}^\sigma\omega_\sigma$.

\begin{lemma}[Killing transport]\label{killing}
Let $(x,F,D)$ be a boundary chart of a regular extension of a globally hyperbolic spacetime $M$, and let $Y$ and $Y'$ be Killing fields of $M$. The components of $Y$ and of $\nabla Y$ are bounded on $\mathcal R$, and there is a constant $C$ such that, for $y\in D$ and $s_0>r>r'>0$,
\begin{multline}\label{eq:killlip}
 \bigl|Y^\mu(F(y)-r,y)-Y^\mu(F(y)-r',y)\bigr|\\
 +\bigl|g(Y,Y')(F(y)-r,y)-g(Y,Y')(F(y)-r',y)\bigr|\le C(r-r') .
\end{multline}
Consequently the limits $Y^\mu_\partial(y)$ of $Y^\mu$ and $\gamma_\partial(Y,Y')(y)$ of $g(Y,Y')$ along $c_y$ as $x^0\uparrow F(y)$ exist, they are continuous functions of $y\in D$, and $\gamma_\partial(Y,Y')(y)=\tilde g_{\mu\nu}(F(y),y)\,Y^\mu_\partial(y)\,Y'^\nu_\partial(y)$.
\end{lemma}
\begin{proof}
Along $c_y$ we write $\partial_0$ for the derivative with respect to $x^0$. Since $\nabla_\mu Y_\lambda=\partial_\mu Y_\lambda-\Gamma^\sigma_{\mu\lambda}Y_\sigma$, the Killing identity gives
\[
 \partial_0Y_\lambda=\nabla_0Y_\lambda+\Gamma^\sigma_{0\lambda}Y_\sigma,\qquad
 \partial_0(\nabla_\nu Y_\lambda)=-R_{\nu\lambda0}{}^\sigma Y_\sigma+\Gamma^\sigma_{0\nu}\nabla_\sigma Y_\lambda+\Gamma^\sigma_{0\lambda}\nabla_\nu Y_\sigma .
\]
This is a homogeneous linear system of ordinary differential equations for the components of $Y$ and $\nabla Y$, and its coefficients are bounded on $\mathcal R$. The initial values at $x^0=x^0_*$ are bounded, since the set $\{x^0_*\}\times D$ is a compact subset of $M$. The lines have length at most $2\varepsilon_0$, and Gronwall's inequality bounds $Y_\lambda$ and $\nabla_\nu Y_\lambda$ on $\mathcal R$. The same holds for $Y^\mu=\tilde g^{\mu\lambda}Y_\lambda$. By the first equation, and by $\partial_0\,g(Y,Y')=(\nabla_0Y)_\mu Y'^\mu+Y^\mu(\nabla_0Y')_\mu$, the functions in \eqref{eq:killlip} have bounded derivatives along $c_y$, which proves \eqref{eq:killlip}. The functions $y\mapsto Y^\mu(F(y)-r,y)$ and $y\mapsto g(Y,Y')(F(y)-r,y)$ are continuous, and by \eqref{eq:killlip} they converge uniformly as $r\to0$. This gives the existence and the continuity of the limits. The last formula follows from $g(Y,Y')=\tilde g_{\mu\nu}Y^\mu Y'^\nu$ and the continuity of $\tilde g$.
\end{proof}

\subsection{The angular endpoint map}
Let now $M$ be a canonical square for $\Sigma=S^3$, $S^2\times S^1$ or a lens space (Section~\ref{sec:nonpol}). It is globally hyperbolic, the function $t$ is a time function with timelike gradient, and the slices of constant $t$ are compact Cauchy hypersurfaces. Let a regular extension of $M$ and a boundary chart $(x,F,D)$ be given. We write $t(x^0,y)$ and $\theta(x^0,y)$ for the values of $t$ and $\theta$ on $\mathcal R$.

\begin{lemma}[Angular endpoint map]\label{lem:endpointmap}
Either $t\to0$ along all lines $c_y$, $y\in D$, as $x^0\uparrow F(y)$, or $t\to\pi$ along all of them. In the first case the following holds.
\begin{enumerate}
\item[\textup{(a)}] Along every causal curve in $M$ the function $\theta$ is a Lipschitz function of $t$ with Lipschitz constant one. In particular the limit $\Theta(y)$ of $\theta$ along $c_y$ exists, and $|\theta(x^0,y)-\Theta(y)|\le t(x^0,y)$.
\item[\textup{(b)}] The number $\epsilon(s)=\sup_{V_s(D)}t$ tends to zero as $s\to0$, and the \emph{angular endpoint map} $\Theta$ is continuous on $D$.
\end{enumerate}
\end{lemma}
\begin{proof}
As $x^0\uparrow F(y)$, the curve $c_y$ converges in $\widetilde M$ to the point $(F(y),y)$, which does not belong to $M$. Hence it has no accumulation point in $M$. The function $t$ is strictly monotone along $c_y$, because $c_y$ is timelike and $t$ is a time function. If its limit $t_1$ were in $(0,\pi)$, then $c_y$ would eventually lie in a compact set $t^{-1}([t_2,t_3])$ with $0<t_2<t_3<\pi$, and it would have an accumulation point in $M$. Hence $t$ tends to $0$ or to $\pi$. Since all lines $c_y$ have the same time orientation, $t$ decreases along all of them or increases along all of them, and its limit is $0$ in the first case and $\pi$ in the second.

(a) On the principal orbits the orbit metric $G$ in \eqref{npmetric} is positive definite, and the causality of the curve gives $|d\theta|\le|dt|$ there. The function $\theta$ is continuous on $M$, and it is constant on each axis. Applying the bound to the maximal subarcs on which $0<\theta<\pi$, we see that it holds along the whole curve. Along $c_y$ the function $t$ tends to zero, and the Lipschitz bound gives the existence of $\Theta(y)$ and the estimate.

(b) For $0<r<s_0$ the function $\tau_r(y)=t(F(y)-r,y)$ is continuous on $D$, it decreases as $r$ decreases, and it tends to zero pointwise as $r\to0$. By Dini's theorem it tends to zero uniformly on $D$. Since $\epsilon(s)\le\sup_{r<s}\max_D\tau_r$, it follows that $\epsilon(s)\to0$. By (a), $|\theta(F(y)-r,y)-\Theta(y)|\le\epsilon(r)$ for $y\in D$. Thus $\Theta$ is the uniform limit of continuous functions.
\end{proof}

\begin{lemma}[Orbit area]\label{lem:area}
Suppose that $t\to0$ along the lines $c_y$, and let $\gamma_\partial$ be the limit, in the sense of Lemma~\textup{\ref{killing}}, of the Gram matrix of the Killing fields $\partial_{x^1}$, $\partial_{x^2}$. There is a constant $C$ such that $R^2\le Cs$ on $V_s(D)$. If $\gamma_\partial=0$ on a closed ball $D'\subset D$, then $R^2\le Cs^2$ on $V_s(D')$.
\end{lemma}
\begin{proof}
The Gram matrix of $\partial_{x^1}$, $\partial_{x^2}$ is $G$, and its determinant is $R^2$. By Lemma~\ref{killing} the entries of $G$ are bounded Lipschitz functions of $x^0$ along $c_y$, with constants that do not depend on $y$. Hence so is $R^2$. Since $R=\ell\sin t\sin\theta\le\ell\sin t$, the function $R^2$ tends to zero along $c_y$, and the first bound follows.

Let $\gamma_\partial=0$ on $D'$, let $Y_a=\partial_{x^a}$, and let $Y^\partial_a(y)$ be the limits of their components. By Lemma~\ref{killing} the vectors $Y_1^\partial(y)$ and $Y_2^\partial(y)$ span a totally isotropic subspace for the Lorentzian metric $\tilde g(F(y),y)$. Such a subspace has dimension at most one, and therefore $Y_1^\partial\wedge Y_2^\partial=0$. The components $W^{\mu\nu}=Y_1^\mu Y_2^\nu-Y_1^\nu Y_2^\mu$ are bounded Lipschitz functions of $x^0$ along $c_y$, uniformly in $y$, and they tend to zero. Hence $|W|\le Cs$ on $V_s(D')$, and
\[
 R^2=g(Y_1,Y_1)\,g(Y_2,Y_2)-g(Y_1,Y_2)^2=\tfrac12\,\tilde g_{\mu\alpha}\tilde g_{\nu\beta}W^{\mu\nu}W^{\alpha\beta}\le C|W|^2\le Cs^2 .
\]
\end{proof}

\subsection{The conformal factor}
\begin{lemma}[Conformal factor near the past end]\label{lem:conformal}
\begin{enumerate}
\item[\textup{(a)}] Let $\theta_*\in(0,\pi)$. There are $T>0$ and $C$ such that $A^2\le Ct^{-1/2}$ in the cone $\{0<t<T,\ |\theta-\theta_*|\le t\}$.
\item[\textup{(b)}] There are $T>0$ and $C$ such that $A^2\le C(t/\theta)^{1/2}$ in the cone $\{0<t<T,\ 0<\theta\le t\}$. For every nonzero Killing field $Y=a^1\partial_{x^1}+a^2\partial_{x^2}$ with constant coefficients there is a constant $C_Y$ such that $A^2g(Y,Y)\le C_Yt$ in this cone.
\end{enumerate}
\end{lemma}
\begin{proof}
Since $R=\frac12\ell(\cos v_0-\cos u_0)$, we have $R_{u_0}=\frac12\ell\sin u_0$ and $R_{u_0u_0}=\frac12\ell\cos u_0$. The constraint for $B_{u_0}$ in \eqref{npnull} therefore gives, on the principal orbits,
\begin{equation}\label{eq:Bu}
 \partial_{u_0}\log\frac{A^2\sqrt R}{\sin u_0}=2B_{u_0}+\frac{R_{u_0}}{2R}-\cot u_0=\frac R{2R_{u_0}}|\Phi_{u_0}|^2 ,
\end{equation}
which is nonnegative where $0<u_0<\pi$. Let $Y$ be as in (b), and choose a Killing field $Y'$ with constant coefficients such that the matrix that expresses $(Y,Y')$ in terms of $(\partial_{x^1},\partial_{x^2})$ has determinant one. Since $h=\frac12\operatorname{tr}\bigl((H^{-1}dH)^2\bigr)$ for $H=R^{-1}G$, such a change of basis acts on $\Phi$ by an isometry of the hyperbolic plane. In the basis $(Y,Y')$ the Gram matrix therefore has the same form as $G$, with a map $\Phi'=(P',Q')$ such that $|\Phi'_{u_0}|=|\Phi_{u_0}|$, and $g(Y,Y)=Re^{P'}$. With $Z_Y=\log g(Y,Y)=P'+\log R$, completing the square in the constraint gives
\begin{equation}\label{eq:BZ}
 \partial_{u_0}\log\frac{A^2g(Y,Y)}{\sin u_0}=2B_{u_0}+(Z_Y)_{u_0}-\cot u_0=\frac R{2R_{u_0}}\Bigl((Z_Y)_{u_0}^2+e^{2P'}Q'^2_{u_0}\Bigr),
\end{equation}
which is nonnegative where $0<u_0<\pi$ as well.

(a) Let $T=\frac18\min(\theta_*,\pi-\theta_*)$ and $u_1=\frac12(\theta_*+\pi)$. A point $p$ of the cone has $v_0=t-\theta\in[-\theta_*,-\theta_*+2T]$ and $u_0<\theta_*+2T<u_1$. Consider the segment from $p$ to the point $q$ with the null coordinates $(u_1,v_0)$. Its points satisfy $t(p)\le t\le\frac12(u_1+v_0)<\frac\pi2$ and $\theta(p)\le\theta\le\frac12(u_1-v_0)\le\frac14(\pi+3\theta_*)<\pi$, and they have $0<u_0<\pi$. The points $q$ lie on a compact segment in the interior of the square, on which $A^2\sqrt R/\sin u_0$ is bounded. By \eqref{eq:Bu}, $A^2\le C\sin u_0/\sqrt R\le C/\sqrt R$ at $p$. In the cone $\sin\theta$ is bounded from below by a positive constant and $\sin t\ge 2t/\pi$, so that $R\ge ct$. This proves (a).

(b) Let $T=\frac\pi8$. A point $p$ of the cone has $0<u_0\le 2t$ and $0\le v_0<T$. We integrate \eqref{eq:Bu} and \eqref{eq:BZ} along the segment from $p$ to the point with the null coordinates $(\frac\pi2,v_0)$. Its points satisfy $0<t<\frac\pi2$ and $0<\theta\le\frac\pi4$, and its endpoints lie on a compact segment in the interior of the square. As in (a) we obtain $A^2\le C\sin u_0/\sqrt R$ and $A^2g(Y,Y)\le C_Y\sin u_0$ at $p$. Now $\sin u_0\le u_0\le2t$ and $R=\ell\sin t\sin\theta\ge4\ell t\theta/\pi^2$.
\end{proof}

\subsection{The obstruction}
\begin{lemma}[Boundary-volume obstruction]\label{lem:npboundary}
Let $\Sigma$ be $S^3$, $S^2\times S^1$ or a lens space, let $M$ be a canonical square, and let $(x,F,D)$ be a boundary chart of a regular extension of $M$. Then all lines $c_y$ approach the same singular end, and the angular endpoint map $\Theta$ is continuous and not constant on any open subset of $D$. In particular, $\Theta(\operatorname{int}D)$ contains a nondegenerate interval of interior endpoints.
\end{lemma}
\begin{proof}
On $S^2\times S^1$ the canonical square has the same form \eqref{npmetric}, with the same function $R$, and Lemmas~\ref{lem:endpointmap}--\ref{lem:conformal} hold with the same proofs. For a lens space, $M$ is the quotient by the group $\Gamma$ of a canonical square on $S^3$ (Section~\ref{sec:topologies}). The functions $t$, $\theta$, $A$, $R$ and the Killing fields descend to $M$, so that the lemmas hold for $M$ as well, and volumes are divided by $p$. The argument below uses only these objects.

By Lemma~\ref{lem:endpointmap} all lines $c_y$ approach the same temporal end. After the time reversal $t\mapsto\pi-t$, which maps canonical squares to canonical squares, we may assume that this is the past end. By Lemma~\ref{lem:endpointmap}(b), $\Theta$ is continuous. Suppose that $\Theta$ is constant, equal to $\theta_*$, on an open subset of $D$, and let $D'$ be a closed ball of positive radius in this subset. After the reflection $\theta\mapsto\pi-\theta$, which maps canonical squares to canonical squares, we may assume that $\theta_*<\pi$. The volume density of \eqref{npmetric} is $A^2R$, and we denote by $|T^2|$ the coordinate area of the orbits. By Lemma~\ref{lem:endpointmap}, every point of $V_s(D')$ satisfies
\begin{equation}\label{eq:collarcone}
 0<t\le\epsilon(s),\qquad |\theta-\theta_*|\le t,
\end{equation}
and $\epsilon(s)\to0$ as $s\to0$.

\emph{Case 1: $0<\theta_*<\pi$.} For small $s$ the collar $V_s(D')$ lies in the cone of Lemma~\ref{lem:conformal}(a). In this cone $ct\le R\le\ell t$, and Lemma~\ref{lem:area} gives $t\le Cs^{1/2}$ on $V_s(D')$. Hence
\[
 \Vol_g(V_s(D'))\le|T^2|\int_0^{Cs^{1/2}}\!\!\int_{|\theta-\theta_*|\le t}A^2R\,d\theta\,dt\le C\int_0^{Cs^{1/2}}t^{-1/2}\cdot t\cdot2t\,dt\le Cs^{5/4}.
\]

\emph{Case 2: $\theta_*=0$.} For small $s$ the collar lies in the set $0\le\theta\le t<T$, with $T$ as in Lemma~\ref{lem:conformal}(b), and the axis $\theta=0$ has measure zero. We use $R\le\ell t\theta$ and $t\theta\le CR$.

(2a) Suppose that the limit $\gamma_\partial$ of the Gram matrix in Lemma~\ref{lem:area} does not vanish identically on $D'$. Since $\gamma_\partial$ is positive semidefinite, there are $y_0\in D'$ and a Killing field $Y$ with constant coefficients such that $\gamma_\partial(Y,Y)(y_0)>0$. By Lemma~\ref{killing} there are a closed ball $D''\subset D'$ of positive radius around $y_0$ and a constant $c_0>0$ such that $g(Y,Y)\ge c_0$ on $V_s(D'')$ for small $s$. By Lemma~\ref{lem:conformal}(b), $A^2\le Ct$ there. By Lemma~\ref{lem:area}, $t\theta\le CR\le Cs^{1/2}$, so that $\theta\le\min(t,Cs^{1/2}/t)$. Therefore
\[
 \Vol_g(V_s(D''))\le C\int_0^{\epsilon(s)}\!\!\int_0^{\min(t,Cs^{1/2}/t)}t\cdot t\theta\,d\theta\,dt\le C\int_0^{\epsilon(s)}t^2\cdot\frac s{t^2}\,dt=Cs\,\epsilon(s).
\]

(2b) Suppose that $\gamma_\partial=0$ on $D'$. By Lemma~\ref{lem:area}, $t\theta\le CR\le Cs$ on $V_s(D')$, so that $\theta\le\min(t,Cs/t)$. By Lemma~\ref{lem:conformal}(b), $A^2R\le Ct^{3/2}\theta^{1/2}$. Therefore
\begin{align*}
 \Vol_g(V_s(D'))&\le C\int_0^{\epsilon(s)}t^{3/2}\min(t,Cs/t)^{3/2}\,dt\\
 &\le C\int_0^{(Cs)^{1/2}}t^3\,dt+C\int_{(Cs)^{1/2}}^{\epsilon(s)}(Cs)^{3/2}\,dt\le C\bigl(s^2+s^{3/2}\epsilon(s)\bigr).
\end{align*}

In all cases the upper bound is $o(s)$ as $s\to0$, in contradiction to \eqref{eq:lowervol}. Hence $\Theta$ is not constant on any open subset of $D$. Since $\operatorname{int}D$ is connected, $\Theta(\operatorname{int}D)$ is an interval in $[0,\pi]$ with more than one point, and it contains an open interval of interior endpoints.
\end{proof}

\subsection{The torus}\label{sec:boundarytorus}
Let $M$ be the MGHD of a datum in $\mathcal D(T^3)$, with the coordinates $(\rho,z)$ and the metric \eqref{eq:torusmetric}. It is globally hyperbolic, $\rho$ is a time function with timelike gradient, and the slices of constant $\rho$ are compact Cauchy hypersurfaces \cite{Chrusciel90,Moncrief81}.

\begin{lemma}[The torus]\label{lem:torusboundary}
Let $(x,F,D)$ be a boundary chart of a regular extension of $M$. Then $\rho\to0$ along all lines $c_y$, the limit $\Theta(y)\in S^1$ of $z$ along $c_y$ exists, and $\Theta$ is continuous and not constant on any open subset of $D$. In particular, $\Theta(\operatorname{int}D)$ contains a nondegenerate arc.
\end{lemma}
\begin{proof}
As in the proof of Lemma~\ref{lem:endpointmap}, $\rho$ tends to $0$ along all lines $c_y$ or to $\infty$ along all of them. The Gram determinant of $\partial_{x^1}$, $\partial_{x^2}$ is $c^2\rho^2$. By Lemma~\ref{killing} it is bounded on $\mathcal R$, and it is a Lipschitz function of $x^0$ along the lines $c_y$, with a constant that does not depend on $y$. Hence $\rho$ does not tend to $\infty$, and
\begin{equation}\label{eq:rhobound}
 \rho\le Cs^{1/2}\qquad\text{on }V_s(D).
\end{equation}
By \eqref{eq:torusmetric}, $|dz|\le|d\rho|$ along causal curves. Hence $\Theta(y)$ exists, the distance in $S^1$ of $z$ from $\Theta(y)$ is at most $\rho$ along $c_y$, and by \eqref{eq:rhobound} $\Theta$ is the uniform limit of continuous functions. The constraint \eqref{eq:Btilde} gives $\widetilde B_\rho\ge-1/(4\rho)$, and therefore $e^{2\widetilde B(\rho,z)}\le e^{2\widetilde B(1,z)}\rho^{-1/2}\le C\rho^{-1/2}$ for $\rho\le1$. The volume density of \eqref{eq:torusmetric} is $c\rho\,e^{2\widetilde B}$. If $\Theta$ were constant, equal to $z_*$, on a closed ball $D'\subset D$ of positive radius, then $V_s(D')$ would be contained in the set of points with $\rho\le Cs^{1/2}$ whose distance in $S^1$ from $z_*$ is at most $\rho$, and
\[
 \Vol_g(V_s(D'))\le|T^2|\int_0^{Cs^{1/2}}2\rho\cdot C\rho^{-1/2}\cdot c\rho\,d\rho\le Cs^{5/4},
\]
in contradiction to \eqref{eq:lowervol}. As before, $\Theta(\operatorname{int}D)$ is a connected subset of $S^1$ with more than one point.
\end{proof}

\begin{remark}[Regularity of the extension]\label{rem:regularity}
The proofs in this section use the extension only through the properties of a boundary chart that are listed after \eqref{eq:mink}: the metric and its inverse are continuous up to the boundary, and the connection coefficients and the curvature of $g$ are bounded on $\mathcal R$. Boundary charts exist for $C^0$ extensions. Lemma~\ref{lem:criterion} below is stated for regular extensions, and Theorems~\ref{thm:main} and~\ref{thm:families} hold for them as well. By Lemma~\ref{lem:C11}, in particular, the developments in question have no extension of class $C^{1,1}$. Extensions of lower regularity require different methods \cite{SbierskiJDG,SbierskiLip}.
\end{remark}

\section{The asymptotic speed}\label{sec:npresidual}
\subsection{Areal coordinates and the toroidal input}\label{sec:areal}
We describe the past end; the future end is obtained by the time reversal $t\mapsto\pi-t$. In the region $t<\theta<\pi-t$ near $t=0$, the local areal coordinates are
\begin{equation}\label{npareal}
 \rho=R,\quad z=\ell\cos t\cos\theta,\quad
 -d\rho^2+dz^2=\ell^2(\sin^2\theta-\sin^2t)(-dt^2+d\theta^2).
\end{equation}
The reduced equations are precisely $D_\rho\Phi_\rho+\rho^{-1}\Phi_\rho-D_z\Phi_z=0$ on $\rho>0$, $|z|+\rho<\ell$. The constraints for the conformal factor $\widetilde B$ are
\begin{equation}\label{eq:Btilde}
 \widetilde B_\rho=-\frac1{4\rho}+\frac\rho4(|\Phi_\rho|^2+|\Phi_z|^2),\qquad
 \widetilde B_z=\frac\rho2\langle\Phi_\rho,\Phi_z\rangle.
\end{equation}
If reduced solutions agree on a connected triangle, their conformal exponents $\widetilde B$ differ by a constant; the metrics there are locally homothetic after a constant rescaling of the Killing coordinates. Curvature divergence therefore transfers. By finite propagation, periodic comparison is valid on every closed characteristic triangle with a positive margin in the areal patch. A causal curve with angular endpoint $\theta_0\in(0,\pi)$ eventually satisfies $|z-\ell\cos\theta_0|\leq\rho$; this follows from $|\theta-\theta_0|\leq t$ and $z\pm\rho=\ell\cos(t\mp\theta)$. A periodic reduced wave map without the global momentum condition can be compared on a smaller interval to an actual toroidal vacuum solution: extend its four data functions to constants near the ends of a half-period and reflect, making the momentum integrand odd. One may increase the period by simultaneous rescaling of $(\rho,z)$.

On the torus $(\rho,z)$ are the global coordinates of Section~\ref{sec:topologies}, and the reduced equations and the constraints are the same. The only condition on the reduced data on a slice of constant $\rho$ is that $\widetilde B$ is periodic, that is
\begin{equation}\label{eq:period}
 \oint\langle\Phi_\rho,\Phi_z\rangle\,dz=0 .
\end{equation}
Let $\Phi=(P,Q)$ solve the reduced equations near $\rho=0$, and put $s_0=-\log\rho$. The asymptotic speed at the endpoint $\theta_0\in(0,\pi)$, for which we put $z_0=\ell\cos\theta_0$, or at the endpoint $z_0\in S^1$ in the case of the torus, is
\begin{equation}\label{eq:speed}
 v_\infty=\lim_{s_0\to\infty}\bigl(P_{s_0}^2+e^{2P}Q_{s_0}^2\bigr)^{1/2}(s_0,z_0).
\end{equation}
A constant change of the Killing basis acts on $\Phi$ by an isometry of the hyperbolic plane and does not change $v_\infty$. The endpoint is called critical if $v_\infty=1$.

We use two results of Ringstr\"om \cite{RingVelocity,RingAnnals}: (i) local existence of the asymptotic speed $v_\infty$ \cite[Theorem~1]{RingAnnals} and curvature blow-up along every approaching causal curve if $v_\infty\ne1$ (stated in \cite[p.~983]{RingVelocity} and \cite[p.~1186]{RingAnnals}; it follows from \cite[Proposition~1.3 and Corollary~6.8]{RingVelocity} and the explicit form of the curvature); (ii) the following uniform statement \cite[Proposition~1]{RingAnnals}: as $s_0\to\infty$,
\begin{equation}\label{eq:cone}
 \sup_{|z-z_0|\le\rho}\Bigl(\bigl||P_{s_0}|-v_\infty\bigr|+e^P|Q_{s_0}|+e^{-s_0}|P_z|+e^{-s_0}e^P|Q_z|\Bigr)\longrightarrow0,
\end{equation}
where $v_\infty$ is the speed at the endpoint, and $P_{s_0}(s_0,z_0)$ converges either to $v_\infty$ or to $-v_\infty$. These results concern toroidal reduced equations, not the spherical axes.

{\subsection{A criterion for extendibility}
\begin{lemma}\label{lem:criterion}
Let $\Sigma$ be $T^3$, $S^3$, $S^2\times S^1$ or a lens space, and suppose that the MGHD of a datum in $\mathcal D_{\rm can}(\Sigma)$ has a regular extension, for instance a $C^2$ extension. Then there are a singular end and an open interval of interior endpoints of this end on which the asymptotic speed is equal to one.
\end{lemma}
\begin{proof}
If $\Sigma\ne T^3$, the canonical square is contained in the MGHD, so that a regular extension of the MGHD is also a regular extension of the canonical square. By Section~\ref{sec:charts} there is a boundary chart, and by Lemma~\ref{lem:npboundary}, or by Lemma~\ref{lem:torusboundary} if $\Sigma=T^3$, the image of its angular endpoint map contains an open interval $J$ of interior endpoints of a singular end. Every endpoint in $J$ is approached by a line $c_y$. Along $c_y$ the Kretschmann scalar is bounded, because the components of the curvature of $g$ and of $\tilde g^{-1}$ are bounded on $\mathcal R$. By fact (i) the speed is equal to one on $J$.
\end{proof}
}

\section{Canonical data and their perturbations}\label{sec:s2s1}
\subsection{Canonical data}
In this subsection $\Sigma$ is $S^3$ or $S^2\times S^1$.

{\begin{lemma}[Genericity]\label{lem:dense}
The set $\mathcal D_{\rm can}(\Sigma)$ is open and dense in $\mathcal D(\Sigma)$.
\end{lemma}
\begin{proof}
Let $q\in[0,\pi]$ be the arclength on the orbit space of $\Sigma$, normalized to total length $\pi$, and let $u=s+q$, $v=s-q$ be null coordinates on the orbit space of the development such that $\Sigma=\{s=0\}$. The metric is $e^{2B}(-ds^2+dq^2)+G_{ab}\,dx^adx^b$. On $\Sigma$ we write $\lambda=R_u$, $\mu=R_v$ and ${}'=d/dq$. The constraints in \eqref{npnull} have the same form in all null coordinates. Since $R_{uv}=0$, they become
\begin{equation}\label{eq:ode}
 R'=\lambda-\mu,\quad
 \lambda'=\Bigl(2B_u+\frac{\lambda}{2R}\Bigr)\lambda-\frac R2|\Phi_u|^2,\quad
 \mu'=-\Bigl(2B_v+\frac{\mu}{2R}\Bigr)\mu+\frac R2|\Phi_v|^2 .
\end{equation}
Conversely, functions $R,R_s,\Phi,\Phi_s,B,B_s$ on $(0,\pi)$ that satisfy \eqref{eq:ode} and define tensors $(\gamma,K)$ which are smooth also at the axes give a datum in $\mathcal D(\Sigma)$, because the components of the momentum constraint along the orbits hold trivially.

We shall use perturbations for which $R$, $R_s$ and $\Phi$ are kept, $\Phi_s$ is replaced by $\Phi_s+\psi$, and $B_u$ and $B_v$ are redefined by \eqref{eq:ode}. If $\psi$ vanishes near the axes and at the zeros of $\lambda$ and $\mu$, this is possible. Since $\Phi_u$ and $\Phi_v$ change by $\frac12\psi$, the integral of $B'=B_u-B_v$ changes by
\begin{equation}\label{eq:defect}
 \Delta(\psi)=\int\frac R4\Bigl\langle\frac{\Phi_u}\lambda-\frac{\Phi_v}\mu,\psi\Bigr\rangle\,dq+\int\frac R{16}\Bigl(\frac1\lambda-\frac1\mu\Bigr)|\psi|^2\,dq .
\end{equation}

\emph{Step 1: openness.} At the axes $R=R_s=0$, so that $\lambda=-\mu=\frac12R'$ is positive at $q=0$ and negative at $q=\pi$. By \eqref{eq:ode} the product of $\lambda$ with a suitable positive function is nonincreasing, and the product of $\mu$ with a suitable positive function is nondecreasing. Hence the zeros of $\lambda$ form a compact interval $Z_\lambda\subset(0,\pi)$, possibly a point, with $\lambda>0$ to the left and $\lambda<0$ to the right of it. The zeros of $\mu$ form a compact interval $Z_\mu\subset(0,\pi)$, with the opposite signs. Since $\lambda$ and $\mu$ depend continuously on the datum in $C^1([0,\pi])$, uniqueness and simplicity of their zeros are open conditions.

\emph{Step 2: simple zeros.} Let a datum be given, and choose $0<q_1<q_2<q_3<\pi$ with $Z_\lambda\cup Z_\mu\subset(q_1,q_2)$. Let $\chi$ be a cutoff function with support in $(q_1,q_2)$ that equals one near $Z_\lambda\cup Z_\mu$. Replace $\Phi_s$ by $\Phi_s+\chi e$, where the components of $e\in\mathbb R^2$ refer to a smooth orthonormal frame along $\Phi$ and are constant. This adds $\frac12\chi e$ to $\Phi_u$ and to $\Phi_v$. The curves $-2\Phi_u$ and $-2\Phi_v$ in $\mathbb R^2$ have measure zero. Hence there are arbitrarily small $e$ for which the new $\Phi_u$ and $\Phi_v$ have no zeros on $\{\chi=1\}$. Keep $B_u$ and $B_v$, and solve \eqref{eq:ode} on $[q_1,q_3]$ with the original values of $(R,\lambda,\mu)$ at $q_1$. As $e\to0$, the solution converges to the original functions in $C^\infty([q_1,q_3])$. For small $e$ the zeros of the new $\lambda$ and $\mu$ in this interval therefore lie in $\{\chi=1\}$. By \eqref{eq:ode}, $\lambda'<0$ at the zeros of $\lambda$ and $\mu'>0$ at those of $\mu$. Thus each of the two functions has exactly one zero in $[q_1,q_3]$, and it is simple.

\emph{Step 3: return to the original functions.} On $[q_2,q_3]$ one has $\lambda<0<\mu$. There we interpolate $R$ and $R_s$, by means of a cutoff function, between the new functions near $q_2$ and the original ones near $q_3$, and put $\lambda=\frac12(R_s+R')$ and $\mu=\frac12(R_s-R')$. For small $e$ the signs persist, and the last two equations in \eqref{eq:ode} determine $B_u$ and $B_v$ on $[q_2,q_3]$. On $[q_3,\pi)$ we keep the original functions.

\emph{Step 4: the scalar defect.} The function $B$ is now determined by $B'=B_u-B_v$ and by its original values near $q=0$. Near $q=\pi$ it differs from the original function by a constant $\delta$, which tends to zero with $e$. We remove it by a second perturbation. Let $f_0\ne0$ be a test function with support in $(0,q_1)$ or in $(q_3,\pi)$, and add $\eta f_0$ to $P_s$. By \eqref{eq:defect} this changes $\delta$ by $c_1\eta+c_2\eta^2$ with constants $c_1$ and $c_2$. Since $\lambda>0>\mu$ on $(0,q_1)$ and $\lambda<0<\mu$ on $(q_3,\pi)$, the coefficient $c_2$ is positive in the first case and negative in the second. Hence $\delta$ can be compensated by a small $\eta$. The new functions satisfy \eqref{eq:ode}, coincide with the original ones near both axes, and converge to them in $C^\infty$ as $e\to0$. They define canonical data arbitrarily close to the given datum.
\end{proof}

\begin{lemma}[Maximality]\label{lem:whole}
For every datum in $\mathcal D_{\rm can}(\Sigma)$ the canonical square is the whole MGHD.
\end{lemma}
\begin{proof}
Let $M$ be the canonical square, viewed as an open subset of the MGHD $M'$. By uniqueness of the MGHD, $T^2$ acts on $M'$ by isometries. Let $\mathcal A\subset M'$ be the closed set of points at which some nonzero Killing combination vanishes. The identity component of the isotropy group at such a point is a circle, which acts on the tangent space by rotations and fixes a timelike plane, and near the point $\mathcal A$ is the fixed point set of this circle. Therefore $\mathcal A$ is a two-dimensional submanifold, and $M'\setminus\mathcal A$ is connected.

On $M'\setminus\mathcal A$ every nonzero Killing combination is spacelike. Otherwise one of its orbits would be an inextendible causal curve contained in a compact set, namely in an orbit of $T^2$, and this is impossible in a globally hyperbolic spacetime. Hence $R>0$ on $M'\setminus\mathcal A$. Consider a sequence in $M\setminus\mathcal A$ that converges to a point of $M'\setminus\mathcal A$. Along it $R$ is bounded from below. Since $R\le\ell\sin t$ on $M$, the sequence lies in a slab $\{t_1\le t\le t_2\}$ with $0<t_1<t_2<\pi$. Such slabs are compact subsets of $M$, so that the limit belongs to $M$. Thus $M\setminus\mathcal A$ is open and closed in $M'\setminus\mathcal A$, and $M'\setminus\mathcal A\subset M$.

Suppose now that there is a point $p\in M'\setminus M$, say to the future of the initial hypersurface, with the time orientation for which $t$ increases. Then $p\in\mathcal A$. Choose $p'\in I^+(p)\setminus\mathcal A$. Since $\mathcal A$ has codimension two, timelike curves can be perturbed so as to avoid it, and along such curves $t$ is increasing. Hence on all points of $M\setminus\mathcal A$ near $p$ the function $t$ lies between its minimum on the initial hypersurface and $t(p')<\pi$. These points belong to a compact slab of $M$, and so does their limit $p$, a contradiction.
\end{proof}

\subsection{Dependence on the data}
\begin{lemma}\label{lem:dependence}
Let $\Sigma$ be $S^3$ or $S^2\times S^1$. The parameter $\ell$, the position of the initial hypersurface in the canonical square, and the metric and the regularized reduced fields on compact subsets of the canonical square depend continuously on the datum in $\mathcal D_{\rm can}(\Sigma)$, in the smooth topology. For a family in $C^\infty(\mathcal K,\mathcal D_{\rm can}(\Sigma))$ they depend smoothly on the parameters. The same is true for $\Sigma=T^3$, for the constant $c$ and the coordinates $(\rho,z)$ of Section~\ref{sec:topologies}.
\end{lemma}
}\begin{proof}
By finite-time Cauchy stability only the canonical coordinates have to be discussed. Let first $\Sigma\ne T^3$. As in \cite{Chrusciel90}, in quotient conformal coordinates $(s,q)$ on the initial curve, write $R=f(q+s)-g(q-s)$. The functions $f',g'$ are determined by $R_q$ and the normal derivative of $R$ times the quotient line-element factor. Their nondegenerate maximum and minimum determine $\ell$ and the increasing signed inverse-cosine branches of the canonical null labels. Smooth division at the simple critical points (the signed square-root factorization) gives continuous dependence in the smooth topology. On a compact regular slab the area and its harmonic conjugate, normalized on that initial curve, depend continuously by integration of the closed conjugate one-form. Inverting their local coordinate map, or the canonical null labels, gives the stated finite-time continuity. Invariant finite-time gauges can be chosen by taking an invariant reference gauge and using uniqueness. The same finite-time continuity extends to the axes: in signed radial quotient coordinates the area has a simple odd zero, the null labels extend by axis reflection, and their regular inverses give a signed canonical radial coordinate. The squared length of a collapsing generator is the radial coordinate squared times a positive even smooth factor. Dividing by the corresponding radial powers to obtain the regularized reduced variables is continuous in the smooth topology by Taylor's integral formula. All these constructions depend smoothly on parameters. If $\Sigma=T^3$, the function $R$ has no critical points, and $c$ and $z$ are obtained by integration of the closed one-form conjugate to $dR$, where we normalize $z$ by the condition that it vanishes at a fixed orbit of the initial hypersurface.\end{proof}

{\subsection{Perturbations on a slice}
Slices of constant $t$ or $\rho$ will be used to construct perturbations of data. The data have to satisfy one scalar condition. The following lemma shows that this condition can be restored smoothly in families, by changes outside a prescribed set.
\begin{lemma}\label{lem:slice}
Let $\mathcal K$ be a compact manifold, let $(d_\xi)_{\xi\in\mathcal K}$ be a family in $C^\infty(\mathcal K,\mathcal D_{\rm can}(\Sigma))$, and let $\mathcal U$ be a neighborhood of this family.
\begin{enumerate}
\item[\textup{(a)}] Let $\Sigma$ be $S^3$ or $S^2\times S^1$, let $0<t_1<\pi$ and $0<\varepsilon<\min(t_1,\pi-t_1)$. Let $\psi_{\xi,\eta}(\theta)\in\mathbb R^2$ be a smooth function of $\xi\in\mathcal K$, $\eta\in\mathbb R^m$ and $\theta\in[0,\pi]$ that has support in $\varepsilon\le\theta\le\pi-\varepsilon$ and vanishes for $\eta=0$, for $\theta=t_1$ and for $\theta=\pi-t_1$. Then there are $\eta_0>0$ and data $d_\xi^\eta\in\mathcal D_{\rm can}(\Sigma)$, smooth in $\xi\in\mathcal K$ and $|\eta|<\eta_0$, such that the families $(d^\eta_\xi)_{\xi\in\mathcal K}$ belong to $\mathcal U$ and the following holds. The canonical square of $d_\xi^\eta$ has the same parameter $\ell$ as that of $d_\xi$, and on the part $\varepsilon\le\theta\le\pi-\varepsilon$ of the slice $t=t_1$ the reduced data of $d^\eta_\xi$ are $(P,Q,(P_t,Q_t)+\psi_{\xi,\eta})$, where $(P,Q,P_t,Q_t)$ are those of $d_\xi$.
\item[\textup{(b)}] Let $\Sigma=T^3$, let $\rho_1>0$, and let $I\subset S^1$ be a nonempty open interval. The same statement holds with the slice $\rho=\rho_1$ and its part $z\in S^1\setminus I$, with $c$ in place of $\ell$, and with functions $\psi_{\xi,\eta}(z)$ that vanish on $I$ and for $\eta=0$.
\end{enumerate}
\end{lemma}
\begin{proof}
We begin with (a). \emph{Step 1: the scalar condition.} Let $(P,Q,P_t,Q_t)$ be the reduced data of $d_\xi$ on the slice $t=t_1$. We keep $R$, $R_t$, $P$ and $Q$ and replace $\Phi_t=(P_t,Q_t)$ by $\Phi_t+\psi$, where $\psi$ vanishes near the axes and at the exceptional intersections $\theta=t_1$ and $\theta=\pi-t_1$. Then the compatibility conditions are preserved, and \eqref{npnull} defines smooth functions $B_{u_0}$ and $B_{v_0}$ on the slice. Conical regularity specifies the value of $B$ at each axis. Hence the new functions define smooth vacuum data on the slice if and only if the integral of $B_\theta=B_{u_0}-B_{v_0}$ does not change, that is if $\Delta(\psi)=0$, where $\Delta$ is given by \eqref{eq:defect} with $u=u_0$, $v=v_0$ and $q=\theta$. The canonical coordinates of the solution with the new data are the same, because $R$ and $R_t$ have not changed.

\emph{Step 2: a nearby family with a nonzero linear term.} Let $\chi_1,\chi_2\ge0$ be nonzero smooth functions with support in $(0,\varepsilon)$ and in $(\pi-\varepsilon,\pi)$, respectively. For $N\in\mathbb N$ let $f_i=(\chi_i(\theta)\cos N\theta,0)$, which is a perturbation of $P_t$. One has $R_{u_0}>0>R_{v_0}$ on $(0,\varepsilon)$ and $R_{u_0}<0<R_{v_0}$ on $(\pi-\varepsilon,\pi)$. As $N\to\infty$, the quadratic term of $\Delta$ therefore converges to a positive function $c_1(\xi)$ for $\psi=f_1$, and to a negative function $-c_2(\xi)$ for $\psi=f_2$. The linear terms are $O(N^{-l})$ for every $l$, as partial integration shows. The same is true for all derivatives with respect to $\xi$. Now fix $l\in\mathbb N$ and consider $\psi=N^{-l}(f_1+\sigma f_2)$ with a function $\sigma=\sigma(\xi)$. After division by $N^{-2l}$ the equation $\Delta(\psi)=0$ reads $c_1-\sigma^2c_2+o(1)=0$. By the implicit function theorem it has, for large $N$, a smooth solution $\sigma$, which converges to $(c_1/c_2)^{1/2}$ with all derivatives. The perturbation is $O(N^{i-l})$ in $C^i$. Let $(d_\xi^0)$ be the resulting family of data, and let $\Delta^0$ be the function \eqref{eq:defect} for $d_\xi^0$. The derivative of $x\mapsto\Delta^0(xf_1)$ at $x=0$ is equal to $N^{-l}(2c_1(\xi)+o(1))$. We can thus choose $l$ and then $N$ so large that $(d_\xi^0)$ belongs to $\mathcal U$ and that this derivative is different from zero for all $\xi\in\mathcal K$.

\emph{Step 3: compensation.} We perturb the data $d_\xi^0$ by $\psi_{\xi,\eta}+xf_1$ with $x\in\mathbb R$. Since the supports are disjoint, the scalar condition is $\Delta^0(\psi_{\xi,\eta})+\Delta^0(xf_1)=0$. It is satisfied for $\eta=0$ and $x=0$, where the derivative with respect to $x$ does not vanish. By the implicit function theorem and by the compactness of $\mathcal K$ there is, for small $\eta$, a smooth solution $x=x(\xi,\eta)$ with $x(\xi,0)=0$.

\emph{Step 4: the physical data.} The solutions with these data on the slice $t=t_1$ depend smoothly on $(\xi,\eta)$ on compact subsets of the canonical square. We identify $\Sigma$ with the same hypersurface in the canonical square as for $d_\xi$, and let $d_\xi^\eta$ be the data induced on it. Then $d_\xi^\eta$ is smooth in $(\xi,\eta)$, and the family $(d_\xi^\eta)_{\xi\in\mathcal K}$ is close to $(d_\xi)_{\xi\in\mathcal K}$ in $C^\infty(\mathcal K,\mathcal D(\Sigma))$ if the perturbation on the slice is small in a suitable $C^i$ norm. This proves (a).

For (b) we argue in the same way. On the slice $\rho=\rho_1$ we keep $c$ and the constant of integration in $\widetilde B$. The only condition on the reduced data is then \eqref{eq:period}. Let $\chi\ge0$ be a nonzero smooth function with support in $I$. We first replace $P$ by $P+N^{-l}\chi\cos Nz$. By partial integration this changes the integral in \eqref{eq:period} by $O(N^{-2l})$. Let $P$ now denote the new function. If we add $x\chi\sin Nz$ to $P_\rho$, the integral changes by
\[
 x\oint\chi\sin(Nz)\,P_z\,dz=-xN^{1-l}\Bigl(\tfrac12\oint\chi^2\,dz+o(1)\Bigr).
\]
Hence \eqref{eq:period} is restored by a smooth function $x=x(\xi)=O(N^{-l-1})$, and the derivative of the integral with respect to $x$ is different from zero for all $\xi$. This defines the family $(d_\xi^0)$, and Steps~3 and~4 apply with $\chi\sin Nz$ in place of $f_1$.
\end{proof}
}

\section{The formula for the asymptotic speed}\label{sec:lax}
In this section we prove Theorem~\ref{thm:speeds}. All statements are local with respect to the orbits, so that it suffices to consider $\Sigma=S^3$ and $\Sigma=S^2\times S^1$. We fix a canonical datum and its canonical square. The speed \eqref{eq:speed} at the endpoint $\theta$ of the past end is denoted by $v_\infty^-(\theta)$, and $v_\infty^+(\theta)$ is the speed at the endpoint $\theta$ of the future end, which is defined by time reversal. The torus is treated in Section~\ref{sec:torus}.

{\subsection{The Lax connection}
Consider the matrix-valued one-forms
\begin{equation}\label{eq:pq}
 \mathbf p=\tfrac12\bigl(dP\,\sigma_3+e^PdQ\,\sigma_1\bigr),\qquad \mathbf q=\tfrac12e^PdQ\,J .
\end{equation}
If $E$ is the upper triangular matrix with diagonal entries $e^{P/2}$, $e^{-P/2}$ and off-diagonal entry $e^{P/2}Q$, then $G=R\,E^TE$ and $dE\,E^{-1}=\mathbf p+\mathbf q$. For a tangent vector $X$ one has $\mathbf p(X)^2=\frac14|\Phi_*X|^2$. For $\alpha\in(0,\pi)$ let
\begin{equation}\label{eq:rect}
 \mathcal X_\alpha=\{(t,\theta):\ |v_0|<\alpha<u_0<2\pi-\alpha\},\qquad
 w=\Bigl(\frac{\cos v_0-\cos\alpha}{\cos\alpha-\cos u_0}\Bigr)^{1/2}.
\end{equation}
The set $\mathcal X_\alpha$ is a rectangle in the null coordinates $u_0=t+\theta$, $v_0=t-\theta$. Two of its corners, $N_\alpha=(\alpha,0)$ and $S_\alpha=(\pi-\alpha,\pi)$ in the coordinates $(t,\theta)$, lie on the axes. The corner $A_\alpha=(0,\alpha)$ lies at the past end and $F_\alpha=(\pi,\pi-\alpha)$ at the future end (Figure~\ref{fig:rect}). On $\mathcal X_\alpha$ we define
\begin{equation}\label{eq:lax}
 \omega_\alpha=-\mathbf q+i\bigl(w\,\mathbf p_{u_0}\,du_0-w^{-1}\,\mathbf p_{v_0}\,dv_0\bigr).
\end{equation}

\begin{lemma}[Flatness]\label{lem:flat}
The form $\omega_\alpha$ takes values in $\mathfrak{su}(2)$, and $d\omega_\alpha+\omega_\alpha\wedge\omega_\alpha=0$ in $\mathcal X_\alpha$.
\end{lemma}
\begin{proof}
The matrix $\mathbf q$ is real and antisymmetric, and $\mathbf p$ is real, symmetric and traceless. This gives the first assertion. We write $u$, $v$ for $u_0$, $v_0$. The identity $d(dE\,E^{-1})=dE\,E^{-1}\wedge dE\,E^{-1}$ splits into $d\mathbf q=\mathbf p\wedge\mathbf p$ and $d\mathbf p=\mathbf p\wedge\mathbf q+\mathbf q\wedge\mathbf p$. With $D_i\mathbf p_j=\partial_i\mathbf p_j-[\mathbf q_i,\mathbf p_j]$ the second identity reads $D_u\mathbf p_v=D_v\mathbf p_u$, and the first equation in \eqref{npnull} becomes
\[
 2R\,D_u\mathbf p_v+R_u\,\mathbf p_v+R_v\,\mathbf p_u=0 .
\]
The real part of the $du\wedge dv$ component of $d\omega_\alpha+\omega_\alpha\wedge\omega_\alpha$ is $-[\mathbf p_u,\mathbf p_v]+[\mathbf p_u,\mathbf p_v]=0$, and its imaginary part is
\[
 -(w+w^{-1})\,D_u\mathbf p_v+w^{-2}w_u\,\mathbf p_v-w_v\,\mathbf p_u .
\]
Since $2R=\ell(\cos v-\cos u)$, the function $w$ satisfies
\begin{equation}\label{eq:w}
 2R\,w_u=-R_u(w+w^3),\qquad 2R\,w_v=R_v(w+w^{-1}) .
\end{equation}
Hence the imaginary part vanishes as well.
\end{proof}

The form \eqref{eq:lax} is the linear system of \cite{BZ78,BM87} for the value $\ell\cos\alpha$ of the spectral parameter. For $x,y\in\mathcal X_\alpha$ let $\mathsf T_\alpha(x,y)\in SU(2)$ be the value at $y$ of the solution of $d\mathsf T=\mathsf T\omega_\alpha$ along a curve in $\mathcal X_\alpha$ from $x$ to $y$ that is equal to $1$ at $x$. By Lemma~\ref{lem:flat} it does not depend on the curve, and $\mathsf T_\alpha(x,y)\mathsf T_\alpha(y,z)=\mathsf T_\alpha(x,z)$. At distance $\delta$ from a side, $w$ and $w^{-1}$ are $O(\delta^{-1/2})$. These singularities are integrable, so that $\mathsf T_\alpha(x,y)$ is also defined for points $x,y$ in the four open sides of $\mathcal X_\alpha$. On the sides $v_0=\pm\alpha$ one has $w=0$, and on the sides $u_0=\alpha$ and $u_0=2\pi-\alpha$ one has $w^{-1}=0$. Hence the restriction of $\omega_\alpha$ to each side is equal to $-\mathbf q$, and
\begin{equation}\label{eq:side}
 \mathsf T_\alpha(x,y)\in SO(2)=\{e^{sJ}:s\in\mathbb R\}\qquad\text{if $x$ and $y$ lie on the same open side.}
\end{equation}

\subsection{The corners}
\begin{lemma}[Transport around a corner]\label{lem:corner}
Let $c$ be a corner of $\mathcal X_\alpha$. For small $\delta>0$ let $x_\delta$ and $y_\delta$ be the points on the two sides that meet at $c$ for which the varying null coordinate differs by $\delta$ from its value at $c$. Then, with a sign that does not depend on $\delta$,
\[
 \mathsf T_\alpha(x_\delta,y_\delta)=\exp\bigl(\pm\tfrac12i\pi v_c\,\sigma_3\bigr)+o(1)\qquad\text{as }\delta\to0,
\]
where $v_c=1$ for $c=N_\alpha$ and $c=S_\alpha$, $v_c=v_\infty^-(\alpha)$ for $c=A_\alpha$, and $v_c=v_\infty^+(\pi-\alpha)$ for $c=F_\alpha$.
\end{lemma}
\begin{proof}
Let $\tilde u,\tilde v\ge0$ be the distances of $u_0$ and $v_0$ from their values at $c$. In $\mathcal X_\alpha$, as $\tilde u+\tilde v\to0$,
\begin{equation}\label{eq:nearcorner}
 R=\tfrac12\ell\sin\alpha\,(\tilde u+\tilde v)\bigl(1+O(\tilde u+\tilde v)\bigr),\qquad w=(\tilde v/\tilde u)^{1/2}\bigl(1+O(\tilde u+\tilde v)\bigr).
\end{equation}
We claim that, uniformly in the same limit,
\begin{equation}\label{eq:pcorner}
 \mathbf p=\pm\tfrac12v_c\,\sigma_3\,\frac{dR}R+o(1)\,\frac{|d\tilde u|+|d\tilde v|}R,\qquad
 \mathbf q=o(1)\,\frac{|d\tilde u|+|d\tilde v|}R .
\end{equation}
At $A_\alpha$ this is the statement \eqref{eq:cone}. Indeed, $z+R=\ell\cos v_0$ and $z-R=\ell\cos u_0$, so that near $A_\alpha$ the set $\mathcal X_\alpha$ is the cone $|z-\ell\cos\alpha|<R$. Moreover $dP=-P_{s_0}R^{-1}dR+P_z\,dz$, and similarly for $Q$. Finally, if $v_\infty^-(\alpha)>0$, then $P_{s_0}$ has a constant sign in this cone near its tip, by continuity. At $F_\alpha$ one reverses time. On the axes, at $N_\alpha$ and $S_\alpha$, one of the generators $\partial_{x^1},\partial_{x^2}$ vanishes. Hence, near these points, $P$ is the sum of $\pm\log\sin\theta$ and of a smooth function, and $e^PdQ$ is bounded. Since $R=\ell\sin t\sin\theta$, the relations \eqref{eq:pcorner} hold there with $v_c=1$ and with $O(R)$ in place of $o(1)$.

Consider now the path $\tilde u=\delta\cos^2\phi$, $\tilde v=\delta\sin^2\phi$, $0\le\phi\le\frac\pi2$, which connects the two sides. On this path
\[
 \frac{w\,d\tilde u-w^{-1}d\tilde v}{\tilde u+\tilde v}=-2\,d\phi+O(\delta)\,d\phi,
\]
by \eqref{eq:nearcorner}, and $(w+1)|d\tilde u|+(w^{-1}+1)|d\tilde v|\le C\delta\,d\phi$. Since $R$ increases with $\tilde u$ and with $\tilde v$, it follows from \eqref{eq:pcorner} that $\omega_\alpha$ restricts to $\mp i\,v_c\,\sigma_3\,d\phi+o(1)\,d\phi$. Integration over $0\le\phi\le\frac\pi2$ gives the assertion.
\end{proof}

\subsection{The formula}
\begin{proposition}\label{prop:trace}
Let $x$ lie on one of the two open sides of $\mathcal X_\alpha$ that meet at $N_\alpha$, and $y$ on one of the two open sides that meet at $S_\alpha$. Put $\epsilon=-1$ if these sides are opposite and $\epsilon=1$ if they are adjacent. Then, for $\mathsf C=\mathsf T_\alpha(x,y)$,
\begin{equation}\label{eq:trace}
 \cos\bigl(\pi v_\infty^-(\alpha)\bigr)=\cos\bigl(\pi v_\infty^+(\pi-\alpha)\bigr)=\tfrac12\,\epsilon\operatorname{tr}(\mathsf C\mathsf C^T).
\end{equation}
\end{proposition}
\begin{proof}
We go from $x$ to $y$ along the boundary of $\mathcal X_\alpha$, and replace the corners that we meet by the short paths of Lemma~\ref{lem:corner}. There are two ways to do this. One of them passes $A_\alpha$ and the other one $F_\alpha$. Let $c\in\{A_\alpha,F_\alpha\}$ be the temporal corner on the chosen way, and let $j$ be the number of the corners $N_\alpha,S_\alpha$ on it. Then $j=1$ if the two sides are opposite, and $j=0$ or $j=2$ if they are adjacent. By \eqref{eq:side} and Lemma~\ref{lem:corner}, $\mathsf C$ is the product of elements of $SO(2)$, of the matrix $D=\exp(\pm\frac12i\pi v_c\sigma_3)$, and of $j$ factors $\pm i\sigma_3$, up to an error that vanishes as $\delta\to0$. Since $SO(2)$ is compact, there is such a representation without error. We have $\sigma_3K=K^{-1}\sigma_3$ for $K\in SO(2)$. The factors $i\sigma_3$ can therefore be moved next to $D$, and
\[
 \mathsf C=\pm K(i\sigma_3)^jD\,K',\qquad \mathsf C\mathsf C^T=K(i\sigma_3)^{2j}D^2K^{-1},\qquad K,K'\in SO(2).
\]
Hence $\operatorname{tr}(\mathsf C\mathsf C^T)=(-1)^j\,2\cos(\pi v_c)$. The two ways around give the two speeds in \eqref{eq:trace}.
\end{proof}

\begin{proof}[Proof of Theorem~\ref{thm:speeds}\textup{(i)} and \textup{(ii)}]
Part (i) is contained in Proposition~\ref{prop:trace}. On the slice $t=\frac\pi2$ one has $\cos v_0=\sin\theta$ and $\cos u_0=-\sin\theta$. Hence the slice meets $\mathcal X_\alpha$ in the interval $\sin\theta>|\cos\alpha|$. The endpoints of this interval lie on the opposite sides $v_0=\alpha$ and $v_0=-\alpha$ if $\alpha<\frac\pi2$, and on the opposite sides $u_0=\alpha$ and $u_0=2\pi-\alpha$ if $\alpha>\frac\pi2$. Since $\mathbf p_{u_0}=\frac12(\mathbf p_t+\mathbf p_\theta)$ and $\mathbf p_{v_0}=\frac12(\mathbf p_t-\mathbf p_\theta)$, the restriction of $\omega_\alpha$ to a slice of constant $t$ is
\begin{equation}\label{eq:slice}
 \Bigl\{-\mathbf q_\theta+\tfrac12i\bigl[(w+w^{-1})\,\mathbf p_t+(w-w^{-1})\,\mathbf p_\theta\bigr]\Bigr\}\,d\theta ,
\end{equation}
and $d\mathsf T=\mathsf T\omega_\alpha$ is the equation \eqref{eq:linear}.
\end{proof}

Every $\mathsf C\in SU(2)$ can be written uniquely as $\mathsf C=c_0+c_2J+i\varsigma_{\mathsf C}$, where $c_0,c_2$ are real and $\varsigma_{\mathsf C}$ is a real symmetric traceless matrix. We write $|\varsigma_{\mathsf C}|^2=\frac12\operatorname{tr}\varsigma_{\mathsf C}^2$, so that $c_0^2+c_2^2+|\varsigma_{\mathsf C}|^2=1$ and $\operatorname{tr}(\mathsf C\mathsf C^T)=2-4|\varsigma_{\mathsf C}|^2$. Thus \eqref{eq:trace} is equivalent to
\begin{equation}\label{eq:cos}
 \cos^2\bigl(\tfrac12\pi v_\infty^-(\alpha)\bigr)=\cos^2\bigl(\tfrac12\pi v_\infty^+(\pi-\alpha)\bigr)=
 \begin{cases}|\varsigma_{\mathsf C}|^2&\text{if the sides are opposite,}\\1-|\varsigma_{\mathsf C}|^2&\text{if they are adjacent.}\end{cases}
\end{equation}

We shall also use short segments near the past end. Let $0<r<\min(\alpha,\pi-\alpha)$. The slice $t=r$ crosses $\mathcal X_\alpha$ in the segment $\alpha-r\le\theta\le\alpha+r$, whose endpoints lie on the adjacent sides $u_0=\alpha$ and $v_0=-\alpha$. Let $\mathsf B_\alpha$ be the transport of $\omega_\alpha$ along this segment. By \eqref{eq:trace},
\begin{equation}\label{eq:base}
 \cos\bigl(\pi v_\infty^-(\alpha)\bigr)=\tfrac12\operatorname{tr}(\mathsf B_\alpha\mathsf B_\alpha^T).
\end{equation}
With the substitution $\theta=\alpha-r\cos\phi$, $0\le\phi\le\pi$, one has $u_0=\alpha+2r\sin^2\frac\phi2$ and $v_0=-\alpha+2r\cos^2\frac\phi2$. Hence $w=h\cot\frac\phi2$, where $h$ is a smooth positive function of $(\alpha,\phi)$. Therefore $w^{\pm1}\sin\phi$ is smooth, and by \eqref{eq:slice} the transport equation becomes a linear equation in $\phi$ with smooth coefficients. It follows that $\mathsf B_\alpha$ is a smooth function of $\alpha$. By Lemma~\ref{lem:dependence} it depends continuously on the datum, and for a family in $C^\infty(\mathcal K,\mathcal D_{\rm can}(\Sigma))$ it is smooth in $\alpha$ and in the parameters. In particular $\cos(\pi v_\infty^-)$ is a smooth function on $(0,\pi)$.

\subsection{The torus}\label{sec:torus}
\begin{proposition}\label{prop:torus}
Consider a datum in $\mathcal D(T^3)$ and the coordinates $(\rho,z)$ of Section~\ref{sec:topologies}. Let $z_0\in S^1$, $r>0$ and $w=\bigl(\frac{r+z-z_0}{r-z+z_0}\bigr)^{1/2}$. On the interval $|z-z_0|<r$ of the slice $\rho=r$, lifted to the universal cover of the circle, let $\Psi$ be the $SU(2)$-valued solution of
\begin{equation}\label{eq:lineartorus}
 \Psi_z=\tfrac14\Psi\Bigl\{i(w-w^{-1})\bigl(P_z\sigma_3+e^PQ_z\sigma_1\bigr)-i(w+w^{-1})\bigl(P_\rho\sigma_3+e^PQ_\rho\sigma_1\bigr)-2e^PQ_zJ\Bigr\}
\end{equation}
that is equal to the identity at the left endpoint, and let $\mathsf B_{z_0}$ be its value at the right endpoint. Then
\begin{equation}\label{eq:tracetorus}
 \cos\bigl(\pi v_\infty(z_0)\bigr)=\tfrac12\operatorname{tr}(\mathsf B_{z_0}\mathsf B_{z_0}^T).
\end{equation}
The matrix $\mathsf B_{z_0}$ depends smoothly on $z_0$, and on the datum as stated after \eqref{eq:base}. In particular $\cos(\pi v_\infty)$ is a smooth function on $S^1$.
\end{proposition}
\begin{proof}
Put $u=z-\rho$ and $v=z+\rho$. On the triangle $|z-z_0|<\rho\le r$ let $w=\bigl(\frac{v-z_0}{z_0-u}\bigr)^{1/2}$. This function satisfies \eqref{eq:w} with $R=c\rho$. By the proof of Lemma~\ref{lem:flat} the form $\omega=-\mathbf q+i(w\,\mathbf p_u\,du-w^{-1}\,\mathbf p_v\,dv)$ is a flat $\mathfrak{su}(2)$ connection, and on the slice $\rho=r$ the equation $d\mathsf T=\mathsf T\omega$ is \eqref{eq:lineartorus}. On the sides $u=z_0$ and $v=z_0$ of the triangle $\omega$ restricts to $-\mathbf q$. Near the vertex $\rho=0$, $z=z_0$ the proof of Lemma~\ref{lem:corner} applies, with $\tilde u=z_0-u$ and $\tilde v=v-z_0$, and it shows that the transport around the vertex is $\exp(\pm\frac12i\pi v_\infty(z_0)\sigma_3)+o(1)$. As in the proof of Proposition~\ref{prop:trace} we obtain $\mathsf B_{z_0}=KDK'$ with $K,K'\in SO(2)$ and $D=\exp(\pm\frac12i\pi v_\infty(z_0)\sigma_3)$. This proves \eqref{eq:tracetorus}. The last assertions follow from the substitution $z=z_0-r\cos\phi$ and from Lemma~\ref{lem:dependence}.
\end{proof}

\subsection{Endpoints near the axes}\label{sec:axes}
Fix $t_1\in(0,\frac\pi2)$, and let $p_1$ be the point of the slice $t=t_1$ with $\theta=t_1$, where the slice meets the exceptional characteristic $v_0=0$. For $0<\alpha<t_1$ the slice crosses $\mathcal X_\alpha$ from the point $\theta=t_1-\alpha$ on the side $v_0=\alpha$ to the point $\theta=t_1+\alpha$ on the opposite side $v_0=-\alpha$. Let $\mathsf A_\alpha$ be the transport of $\omega_\alpha$ along this segment.

\begin{lemma}[Expansion near an axis]\label{lem:axis}
The function $\alpha\mapsto \mathsf A_\alpha$ extends smoothly to a neighborhood of $\alpha=0$, with $\mathsf A_0=-1$, and
\begin{equation}\label{eq:axisexp}
 \varsigma_{\mathsf A_\alpha}=\alpha^2\varsigma+O(\alpha^3)
\end{equation}
with a real symmetric traceless matrix $\varsigma$. The matrix $\varsigma$ and the constant in the error term depend continuously on finitely many derivatives of the reduced data near $p_1$. Put $n=2\sin t_1\,\mathbf p_{v_0}(p_1)$. If the reduced data are changed in such a way that $\mathbf p_t$ is replaced by $\mathbf p_t+\eta\,(\theta-t_1)^2\mathbf n(\theta)$ near $p_1$, where $\mathbf n$ is smooth with $\mathbf n(t_1)=n$, and $P$ and $Q$ are kept, then $\varsigma$ is replaced by $\varsigma-\frac12\pi\eta\sin t_1\,n$.
\end{lemma}
\begin{proof}
We use the parameter $\phi\in[0,\pi]$ with $\theta=t_1-\alpha\cos\phi$, so that $v_0=\alpha\cos\phi$ and $u_0=2t_1-\alpha\cos\phi$. The function $\cos(\alpha\cos\phi)-\cos\alpha$ is the product of $\frac12\alpha^2\sin^2\phi$ and of a smooth positive function of $(\alpha,\phi)$ that is equal to one at $\alpha=0$ and even in $\alpha$. Hence $w=\alpha\sin\phi\;h(\alpha,\phi)$ with $h$ smooth and positive near $\alpha=0$, and by \eqref{eq:slice} the transport equation becomes $\mathsf T_\phi=\mathsf T\mathcal A$ with
\[
 \mathcal A=-\alpha\sin\phi\,\mathbf q_\theta+\tfrac12i\bigl[(\alpha^2\sin^2\!\phi\,h+h^{-1})\,\mathbf p_t+(\alpha^2\sin^2\!\phi\,h-h^{-1})\,\mathbf p_\theta\bigr]_{\theta=t_1-\alpha\cos\phi}.
\]
This is smooth in $(\alpha,\phi)$, which proves the first assertion and the continuous dependence. At $\alpha=0$ one has $h^{-1}=(2-2\cos2t_1)^{1/2}=2\sin t_1$ and $\mathcal A=in$. The compatibility condition $2R_{v_0v_0}+R|\Phi_{v_0}|^2=0$ gives $|\Phi_{v_0}|^2=\ell/R=\sin^{-2}t_1$ at $p_1$, so that $n^2=\sin^2t_1\,|\Phi_{v_0}|^2=1$. Therefore $\mathsf A_0=e^{i\pi n}=-1$.

Next, $\partial_\alpha\mathcal A|_{\alpha=0}=\mathcal A_1(\phi)=-\sin\phi\,\mathbf q_\theta(p_1)+i\cos\phi\,b$ with a real symmetric traceless matrix $b$. Since $e^{i(\pi-\phi)n}=-e^{-i\phi n}$, the derivative of $\mathsf A_\alpha$ at $\alpha=0$ is
\[
 \mathsf A^{(1)}=-\int_0^\pi e^{i\phi n}\mathcal A_1(\phi)\,e^{-i\phi n}\,d\phi .
\]
We have $\mathcal A_1(\phi)^T=-\mathcal A_1(\pi-\phi)$. Taking the transpose and substituting $\phi\mapsto\pi-\phi$ we get $(\mathsf A^{(1)})^T=-\mathsf A^{(1)}$. Thus $\mathsf A^{(1)}$ is a multiple of $J$, and \eqref{eq:axisexp} follows. Finally, the change of $\mathbf p_t$ adds $i\eta\alpha^2\sin t_1\cos^2\!\phi\;n+O(\alpha^3)$ to $\mathcal A$. This changes the coefficient of $\alpha^2$ in $\mathsf A_\alpha$ by
\[
 -\eta\sin t_1\int_0^\pi\cos^2\!\phi\;e^{i\phi n}(in)e^{-i\phi n}\,d\phi=-\tfrac12i\pi\eta\sin t_1\,n ,
\]
as claimed.
\end{proof}

Let $\kappa_1=|\varsigma|$. By \eqref{eq:cos} and \eqref{eq:axisexp},
\begin{equation}\label{eq:kappa}
 \cos^2\bigl(\tfrac12\pi v_\infty^-(\alpha)\bigr)=\cos^2\bigl(\tfrac12\pi v_\infty^+(\pi-\alpha)\bigr)=\kappa_1^2\,\alpha^4+O(\alpha^5)\qquad\text{as }\alpha\downarrow0 .
\end{equation}
In particular $\kappa_1$ does not depend on $t_1$. The reflection $\theta\mapsto\pi-\theta$ maps canonical squares to canonical squares and exchanges the two exceptional characteristics. Let $\kappa_2$ be the number $\kappa_1$ of the reflected solution. Then the same relation holds, with $\kappa_2$, for the endpoints $\pi-\alpha$ of the past end and $\alpha$ of the future end. 

\begin{proof}[Proof of Theorem~\ref{thm:speeds}\textup{(iii)}]
We have seen after \eqref{eq:base} that $\cos(\pi v_\infty^-)$ is smooth on $(0,\pi)$. For small $\alpha>0$ it is equal to $-1+2|\varsigma_{\mathsf A_\alpha}|^2$, which by Lemma~\ref{lem:axis} is smooth up to $\alpha=0$ and equal to $-1+2\kappa_1^2\alpha^4+O(\alpha^5)$. The reflection gives the corresponding statement at $\alpha=\pi$, and part (i) the one for $v_\infty^+$.
\end{proof}

\begin{proposition}\label{prop:axes}
The functions $\kappa_1,\kappa_2:\mathcal D_{\rm can}(\Sigma)\to[0,\infty)$ are continuous. If $\kappa_1(d)\ne0$ and $\kappa_2(d)\ne0$, then there are $\theta_1\in(0,\frac\pi2)$ and a neighborhood $\mathcal N$ of $d$ such that, for all data in $\mathcal N$ and at both temporal ends, the speed at $\theta$ is not an odd integer if $0<\theta\le\theta_1$ or $\pi-\theta_1\le\theta<\pi$.
\end{proposition}
\begin{proof}
By Lemmas~\ref{lem:axis} and~\ref{lem:dependence} the matrix $\varsigma$ and the constants in the error terms of \eqref{eq:axisexp} and \eqref{eq:kappa} depend continuously on the datum. The same is true for the reflected solution. Hence $\kappa_1$ and $\kappa_2$ are continuous. If they are different from zero for $d$, then the left side of \eqref{eq:kappa} and its counterpart for the reflected solution are positive for all sufficiently small $\alpha$ and for all data near $d$.
\end{proof}
}

\section{Generic families of data}\label{sec:families}
In this section we prove Theorem~\ref{thm:families}. The set $C^\infty(\mathcal K,\mathcal D_{\rm can}(\Sigma))$ is an open subset of a closed subset of the Fr\'echet space of smooth families of $T^2$-invariant pairs of symmetric tensors, and hence a Baire space. If $\Sigma=T^3$, we write $v_\infty^-$ for the speed $v_\infty$.

{\begin{proposition}\label{prop:families}
Let $\Sigma$, $\mathcal K$ and $k$ be as in Theorem~\ref{thm:families}. For a residual set of families $(d_\xi)$ in $C^\infty(\mathcal K,\mathcal D_{\rm can}(\Sigma))$ and for all $\xi\in\mathcal K$, the speed $v_\infty^-$ of $d_\xi$ is an odd integer at no more than $k$ interior endpoints.
\end{proposition}

\begin{proof}[Proof of Theorem~\ref{thm:families}]
Let $d_\xi$ be a member of a family as in Proposition~\ref{prop:families}. If $\Sigma\ne T^3$, then by Theorem~\ref{thm:speeds}(i) the speed $v_\infty^+$ is an odd integer at no more than $k$ interior endpoints as well. By fact (i) of Section~\ref{sec:areal} the curvature is unbounded at all other interior endpoints. In particular there is no open interval of endpoints with speed one, and by Lemma~\ref{lem:criterion} the datum is $C^2$-inextendible.
\end{proof}

The rest of the section contains the proof of Proposition~\ref{prop:families}. The homeomorphism between $\mathcal D_{\rm can}(L(p,q))$ and $\mathcal D_{\rm can}(S^3)$ in Section~\ref{sec:topologies} extends to families and preserves the speeds. We may therefore assume that $\Sigma$ is $T^3$, $S^3$ or $S^2\times S^1$. Let $\mathcal E$ be the set of interior endpoints, that is $\mathcal E=S^1$ if $\Sigma=T^3$ and $\mathcal E=(0,\pi)$ otherwise.

\subsection{The conditions at one endpoint}
For $\alpha\in\mathcal E$ let $\mathsf B_\alpha$ be the matrix in \eqref{eq:base} or \eqref{eq:tracetorus}. It is the transport along the segment with center $\alpha$ and half-length $r$ on the slice $t=r$ or $\rho=r$, where $r$ is small. By \eqref{eq:base} and \eqref{eq:tracetorus}, $v_\infty^-(\alpha)$ is an odd integer if and only if $\operatorname{tr}(\mathsf B_\alpha\mathsf B_\alpha^T)=-2$, that is, if and only if
\begin{equation}\label{eq:curve}
 \mathsf B_\alpha\in\mathfrak B=\{i\varsigma:\varsigma\text{ real, symmetric, traceless, }\varsigma^2=1\}.
\end{equation}
The set $\mathfrak B$ is a closed curve in $SU(2)$. Since $e^{sJ}\mathsf B\in\mathfrak B$ for $\mathsf B\in\mathfrak B$ and $s\in\mathbb R$, its tangent line at $\mathsf B$ is spanned by $J\mathsf B$.

Consider a function $\chi$ of $\theta$ with support in the interior of the segment, and replace the data $(P_t,Q_t)$ on the slice by $(P_t+\eta'\chi,Q_t+\eta''e^{-P}\chi)$ with $\eta=(\eta',\eta'')\in\mathbb R^2$. We denote the transport for the new data by $\mathsf B_\alpha(\eta)$. By \eqref{eq:slice},
\begin{equation}\label{eq:variation}
 \frac{d}{ds}\mathsf B_\alpha(s\eta)\Big|_{s=0}\mathsf B_\alpha(0)^{-1}=\tfrac14i\int\chi\,(w+w^{-1})\;\mathsf T(\theta)\,(\eta'\sigma_3+\eta''\sigma_1)\,\mathsf T(\theta)^{-1}\,d\theta ,
\end{equation}
where $\mathsf T(\theta)$ is the transport from the left endpoint of the segment to $\theta$. If $\Sigma=T^3$, the same holds with $z$ and $(P_\rho,Q_\rho)$ in place of $\theta$ and $(P_t,Q_t)$, and with the opposite sign on the right side. If $\chi$ has support near the left endpoint, then $\mathsf T$ is close to $1$ there, and the right side of \eqref{eq:variation} is close to a nonzero multiple of $i(\eta'\sigma_3+\eta''\sigma_1)$. By a suitable choice of $\eta$ one can therefore move $\mathsf B_\alpha$ in both directions that are transverse to $\mathfrak B$.

\subsection{Proof of Proposition~\ref{prop:families}}
Let $\mathcal T\subset\mathcal E^{k+1}$ be the set of all $\alpha=(\alpha_0,\dots,\alpha_k)$ with pairwise distinct components. For a compact set $\mathcal A\subset\mathcal T$ let $\mathcal G_{\mathcal A}$ be the set of families $(d_\xi)$ such that, for all $\xi\in\mathcal K$ and all $\alpha\in\mathcal A$, at least one of the speeds $v_\infty^-(\alpha_j)$ of $d_\xi$, $0\le j\le k$, is not an odd integer. We show that $\mathcal G_{\mathcal A}$ is open and dense. Since $\mathcal T$ is a countable union of compact sets, the families that belong to all the sets $\mathcal G_{\mathcal A}$ then form a residual set, and such a family has the property stated in the proposition.

\emph{Openness.} We choose $r$ so small that it can be used in \eqref{eq:base} for all components of all $\alpha\in\mathcal A$. The matrices $\mathsf B_{\alpha_j}$ of $d_\xi$ depend continuously on $\xi$, $\alpha$ and the family. Since $\mathcal K\times\mathcal A$ is compact and $\mathfrak B$ is closed, $\mathcal G_{\mathcal A}$ is open.

\emph{Density, Step 1: reduction.} It is sufficient to show the following. For every family $(d_\xi)$ and every $\alpha^0\in\mathcal T$ there are a compact neighborhood $\mathcal A^0$ of $\alpha^0$ in $\mathcal T$ and a neighborhood $\mathcal U^0$ of $(d_\xi)$ such that $\mathcal G_{\mathcal A^0}$ is dense in $\mathcal U^0$. Indeed, a compact set $\mathcal A$ is covered by finitely many sets $\mathcal A^0$. The corresponding sets $\mathcal G_{\mathcal A^0}$ are open, so that their intersection is dense in the intersection of the neighborhoods $\mathcal U^0$, and it is contained in $\mathcal G_{\mathcal A}$.

\emph{Step 2: the perturbations.} Let $(d_\xi)$ and $\alpha^0$ be given. We choose $r>0$ so small that the intervals $[\alpha^0_j-2r,\alpha_j^0+2r]$ are pairwise disjoint and that they are contained in $(r,\pi-r)$ if $\Sigma\ne T^3$, while their union is different from $S^1$ if $\Sigma=T^3$. For $0<\varepsilon<r/5$ let $\mathcal A^0$ be the set of all $\alpha$ with $|\alpha_j-\alpha_j^0|\le\varepsilon$ for all $j$, and let $\chi_j\ge0$ be a nonzero smooth function with support in $(\alpha_j^0-r+2\varepsilon,\alpha_j^0-r+4\varepsilon)$. If $\alpha\in\mathcal A^0$, this support lies in the segment with center $\alpha_j$ and half-length $r$, at a distance between $\varepsilon$ and $5\varepsilon$ from its left endpoint, and it does not meet the segments with center $\alpha_i$ for $i\ne j$. For $\eta=(\eta_0,\dots,\eta_k)$ with $\eta_j=(\eta_j',\eta_j'')\in\mathbb R^2$ we use the perturbations
\[
 \psi_{\xi,\eta}=\sum_{j=0}^k\chi_j\,\bigl(\eta_j',\eta_j''e^{-P}\bigr)
\]
in Lemma~\ref{lem:slice}, where $P$ belongs to the unperturbed datum. The corrections in this lemma are supported outside all the segments under consideration, if we take $r/2$ for the number $\varepsilon$ in part (a), and in part (b) an interval $I$ that does not meet the intervals $[\alpha_j^0-2r,\alpha_j^0+2r]$. Let $\mathsf B_j(\xi,\alpha,\eta)$ be the matrix $\mathsf B_{\alpha_j}$ for the perturbed datum. It depends only on the data on the segment with center $\alpha_j$. Hence it does not depend on $\eta_i$ for $i\ne j$.

On the support of $\chi_j$ one has $\mathsf T=1+O(\varepsilon^{1/2})$ in \eqref{eq:variation}, uniformly for $\xi\in\mathcal K$, for $\alpha\in\mathcal A^0$ and for all families near $(d_\xi)$. We can therefore fix $\varepsilon$ and a neighborhood $\mathcal U^0$ of $(d_\xi)$ such that, for all families in $\mathcal U^0$, all $\xi\in\mathcal K$ and all $\alpha\in\mathcal A^0$, the linear map $\eta_j\mapsto\eqref{eq:variation}$, composed with the projection $\mathfrak{su}(2)\to\mathfrak{su}(2)/\mathbb RJ$, is an isomorphism.

\emph{Step 3: the count of dimensions.} Let a family in $\mathcal U^0$ and a neighborhood $\mathcal U\subset\mathcal U^0$ of it be given. Lemma~\ref{lem:slice} provides families $(d_\xi^\eta)$ in $\mathcal U$ for $|\eta|<\eta_0$. Consider the set $\mathcal W$ of all $(\xi,\alpha,\eta)$ with $\xi\in\mathcal K$, $\alpha\in\mathcal A^0$ and $|\eta|<\eta_0$ such that $\mathsf B_j(\xi,\alpha,\eta)\in\mathfrak B$ for $j=0,\dots,k$. By Step~2 and the implicit function theorem, if $\eta_0$ is small, every point of $\mathcal W$ has a neighborhood in which $\mathcal W$ is the graph of a smooth function $\eta=\eta(\xi,\alpha)$. The pairs $(\xi,\alpha)$ form a manifold with corners of dimension $k+(k+1)=2k+1$, whereas $\eta\in\mathbb R^{2k+2}$. Hence the set of all $\eta$ that occur in $\mathcal W$ has measure zero. We can choose arbitrarily small $\eta$ outside this set. For such $\eta$ the family $(d_\xi^\eta)$ belongs to $\mathcal G_{\mathcal A^0}$. Therefore $\mathcal G_{\mathcal A^0}$ is dense in $\mathcal U^0$. \qed
}

\section{Open and dense censorship}\label{sec:generic}
In this section we prove Theorem~\ref{thm:main}. The density of the set $\mathcal S(\Sigma)$ will follow from Proposition~\ref{prop:families} with $k=0$, and its openness requires the results of Section~\ref{sec:axes}. At the end of the section we consider the torus and an explicit datum on $S^3$.

{\begin{proposition}\label{prop:kappa}
Let $\Sigma$ be $S^3$ or $S^2\times S^1$. The data with $\kappa_1\ne0$ and $\kappa_2\ne0$ form an open and dense subset of $\mathcal D_{\rm can}(\Sigma)$.
\end{proposition}
\begin{proof}
The set is open by Proposition~\ref{prop:axes}. Suppose that $\kappa_1(d)=0$. Take $t_1\in(0,\frac\pi2)$, and choose $\psi=(\psi_1,\psi_2)$ with support near $\theta=t_1$ such that $\frac12(\psi_1\sigma_3+e^P\psi_2\sigma_1)=(\theta-t_1)^2\mathbf n(\theta)$ near $t_1$, with $\mathbf n$ as in Lemma~\ref{lem:axis}. We apply Lemma~\ref{lem:slice} to the single datum $d$ and to the perturbations $\eta\psi$ with $\eta\in\mathbb R$. It provides data $d^\eta$, arbitrarily close to $d$, whose reduced data near $\theta=t_1$ are $(P,Q,(P_t,Q_t)+\eta\psi)$. For small $\alpha$ the matrix $\mathsf A_\alpha$ depends only on the reduced data near $\theta=t_1$. Hence $\kappa_1(d^\eta)=\frac12\pi|\eta|\sin t_1$ by Lemma~\ref{lem:axis}, and there are data with $\kappa_1\ne0$ arbitrarily close to $d$. The same argument applies to $\kappa_2$ after a reflection, and a condition that has been achieved is not destroyed by a small perturbation.
\end{proof}

\begin{proof}[Proof of Theorem~\ref{thm:main}]
First let $\Sigma$ be $S^3$ or $S^2\times S^1$. Let $\mathcal S(\Sigma)$ be the set of data in $\mathcal D_{\rm can}(\Sigma)$ for which $\kappa_1\ne0$, $\kappa_2\ne0$ and $v_\infty^-(\theta)$ is not an odd integer for any $\theta\in(0,\pi)$. By Proposition~\ref{prop:families} for a single point $\mathcal K$, the data that satisfy the last condition form a residual subset of $\mathcal D_{\rm can}(\Sigma)$. Together with Proposition~\ref{prop:kappa} this shows that $\mathcal S(\Sigma)$ is dense in $\mathcal D_{\rm can}(\Sigma)$. Let $d\in\mathcal S(\Sigma)$, and let $\theta_1$ and $\mathcal N$ be as in Proposition~\ref{prop:axes}. For data in $\mathcal N$ the speed can be an odd integer only in the compact interval $[\theta_1,\pi-\theta_1]$. On this interval $\cos(\pi v_\infty^-)$ is different from $-1$ for $d$, and by \eqref{eq:base} it depends continuously on the endpoint and on the datum. Hence $\mathcal S(\Sigma)$ is open. By Lemma~\ref{lem:dense} it is open and dense in $\mathcal D(\Sigma)$.

For data in $\mathcal S(\Sigma)$ the speed is not an odd integer at any interior endpoint of the past end, and by Theorem~\ref{thm:speeds}(i) the same is true at the future end. By fact (i) of Section~\ref{sec:areal} the curvature is unbounded at every interior endpoint, and by Lemma~\ref{lem:criterion} the data are $C^2$-inextendible.

For a lens space let $\mathcal S(L(p,q))$ be the preimage of $\mathcal S(S^3)$ under the homeomorphism of Section~\ref{sec:topologies}. The assertions carry over, because speed and curvature are local and Lemma~\ref{lem:criterion} includes lens spaces.
\end{proof}

\begin{proposition}[The torus]\label{prop:Storus}
Let $\mathcal S(T^3)$ be the set of data in $\mathcal D(T^3)$ for which $v_\infty$ is not an odd integer at any endpoint. This set is dense, and it is open even in the $C^1\times C^0$ topology on the reduced data on a slice of constant $\rho$. Every datum in $\mathcal S(T^3)$ is $C^2$-inextendible and has unbounded curvature at every endpoint.
\end{proposition}
\begin{proof}
The set is dense by Proposition~\ref{prop:families} for a single point $\mathcal K$. By Proposition~\ref{prop:torus} the function $\cos(\pi v_\infty)$ depends continuously on the endpoint and on the datum, and the coefficients of \eqref{eq:lineartorus} contain only first derivatives of $\Phi$. Since $S^1$ is compact, the set is open in the topology stated. By fact (i) of Section~\ref{sec:areal} the curvature is unbounded at every endpoint, and by Lemma~\ref{lem:criterion} the data are $C^2$-inextendible.
\end{proof}

Strong cosmic censorship for an open and dense subset of $\mathcal D(T^3)$ is the theorem of Ringstr\"om \cite{RingAnnals}. The proof above uses the results of \cite{RingVelocity,RingAnnals} on individual solutions that are quoted in Section~\ref{sec:areal}, but not the theorems on open and dense sets in \cite{RingAnnals}.

\begin{example}[An explicit datum]\label{ex:explicit}
On $S^3$ consider the metric
\[
 \gamma_*=\tfrac12e^{-1-\frac14\sin^2\theta}\,d\theta^2+(1+\cos\theta)\,e^{\cos\theta}(dx^1)^2+(1-\cos\theta)\,e^{-\cos\theta}(dx^2)^2 .
\]
It is smooth and scalar flat, so that $(\gamma_*,0)\in\mathcal D$. The development of this datum is explicit. Put $\tau=-\log\tan\frac t2$ and $\beta=1-\tau\cos t$, and let
\[
\begin{split}
 g_*&=e^{2B}(-dt^2+d\theta^2)+\sin t\,\bigl\{(1+\cos\theta)\,e^{\beta\cos\theta}(dx^1)^2+(1-\cos\theta)\,e^{-\beta\cos\theta}(dx^2)^2\bigr\},\\
 2B&=\log\bigl(\tfrac12\sin t\bigr)-\beta+\tfrac14\sin^2\theta\,\bigl(\tau^2\sin^2t+1-2\beta\bigr).
\end{split}
\]
This metric has the form \eqref{npmetric} with $\ell=1$, $Q=0$ and $P=\log\cot\frac\theta2+\beta\cos\theta$. Since $(\sin t\,\beta_t)_t+2\beta\sin t=0$, the function $P$ solves the reduced equation, and $B$ is obtained by integration of the constraints in \eqref{npnull}. Thus $g_*$ is a vacuum metric. It is regular at both axes, it is invariant under $t\mapsto\pi-t$, and it induces $\gamma_*$ on the slice $t=\frac\pi2$. Hence $(\gamma_*,0)$ is a canonical datum, and by Lemma~\ref{lem:whole} the canonical square with the metric $g_*$ is its MGHD.

As $t\downarrow0$ along a line of constant $z=\cos t\cos\theta$, one has $\tau=s_0+O(1)$ and $P=-zs_0+O(1)$. Together with the symmetry this shows that $v_\infty^-(\theta)=v_\infty^+(\theta)=|\cos\theta|$. We compare this with Theorem~\ref{thm:speeds}. On the slice $t=\frac\pi2$ one has $P_t=0$ and $P_\theta=-\sin\theta-(\sin\theta)^{-1}$. The solution of \eqref{eq:linear} is therefore $\Psi=e^{i\phi\sigma_3}$, where
\[
 \phi_\theta=\tfrac14(w-w^{-1})P_\theta=\frac{\cos\alpha}{2\sqrt{\sin^2\theta-\cos^2\alpha}}\Bigl(\sin\theta+\frac1{\sin\theta}\Bigr).
\]
Integration over the interval $\sin\theta>|\cos\alpha|$ gives $\frac12\pi\cos\alpha$ for the first summand and $\pm\frac12\pi$ for the second one, where $\pm$ is the sign of $\cos\alpha$. Hence $-\frac12\operatorname{tr}(\mathsf C_\alpha\mathsf C_\alpha^T)=-\cos(\pi\cos\alpha\pm\pi)=\cos(\pi\cos\alpha)$, as it should be.

Since $\cos(\frac12\pi\cos\alpha)=\frac14\pi\alpha^2+O(\alpha^4)$, we have $\kappa_1=\kappa_2=\frac\pi4$, and $|\cos\theta|<1$ for $0<\theta<\pi$. Therefore $(\gamma_*,0)$ belongs to the set $\mathcal S(S^3)$. All data in a neighborhood of $(\gamma_*,0)$ in $\mathcal D$, polarized or not, are $C^2$-inextendible and have unbounded curvature at every interior endpoint of both temporal ends. The speed tends to the critical value one at the axes, and this is visible in the curvature. A direct computation shows that, as $t\downarrow0$, the Kretschmann scalar of $g_*$ grows like $t^{-3-\cos^2\theta}$ along the lines of constant $\theta\in(0,\pi)$, whereas it is $48e^2(\log t)^2(1+o(1))$ on the axis $\theta=0$.
\end{example}
}

\section{Kerr and Taub}\label{sec:kerr}
In this section we prove Corollary~\ref{cor:kerr}.

{Between the horizons the Kerr metric is the sum of $A^2(\Delta^{-1}dr^2+d\theta^2)$, where $A^2=r^2+a^2\cos^2\theta$ and $\Delta=r^2-2mr+a^2<0$, and of a quadratic form in $d\hat t$ and $d\varphi$ with determinant $-\Delta\sin^2\theta$. Put
\[
 r=m-\sqrt{m^2-a^2}\,\cos t,\qquad x^1=\varphi-\nu\hat t/b,\qquad x^2=\hat t/b .
\]
Then $\Delta=-(m^2-a^2)\sin^2t$ and $\Delta^{-1}dr^2=-dt^2$, the variable $t$ increases from $0$ at $r_-$ to $\pi$ at $r_+$, and $x^1$, $x^2$ have period $2\pi$ on $\cM_{b,\nu}$. The metric takes the form \eqref{npmetric} with $R=b\sqrt{-\Delta}\,\sin\theta=\ell\sin t\sin\theta$ and $\ell=b\sqrt{m^2-a^2}$, and it is regular at both axes, where $\partial_{x^1}=\partial_\varphi$ vanishes. Thus $\cM_{b,\nu}$ is the canonical square of the datum $d_{b,\nu}\in\mathcal D_{\rm can}(S^2\times S^1)$ induced on a slice of constant $t$, and by Lemma~\ref{lem:whole} it is the MGHD of this datum. In the ingoing coordinates
\[
 \hat v=\hat t+\int\frac{r^2+a^2}{\Delta}\,dr,\qquad \hat\varphi=\varphi+\int\frac a\Delta\,dr
\]
the Kerr metric is smooth and nondegenerate for all $r>0$, and the identification is $(\hat v,\hat\varphi)\mapsto(\hat v+2\pi b,\hat\varphi+2\pi\nu)$. The quotient of the region $r>0$ is a smooth Lorentzian manifold that contains $\cM_{b,\nu}$ as the open subset $r_-<r<r_+$.

The Taub metric with parameters $m\in\mathbb R$ and $l>0$ is, in the Euler angles of $S^3$,
\[
 \frac{A^2}{\Delta}\,d\hat t^2-\frac{4l^2\Delta}{A^2}\,(d\psi+\cos\theta\,d\varphi)^2+A^2(d\theta^2+\sin^2\theta\,d\varphi^2),
\]
where now $A^2=\hat t^2+l^2$ and $\Delta=(\hat t-m)^2-m^2-l^2<0$. With $\hat t=m-\sqrt{m^2+l^2}\,\cos t$, $x^1=\frac12(\psi+\varphi)$ and $x^2=\frac12(\psi-\varphi)$ it takes the form \eqref{npmetric} with $\ell=4l\sqrt{m^2+l^2}$. Its data are therefore canonical, and by Lemma~\ref{lem:whole} it is their MGHD. It extends smoothly across both ends \cite{MT69}. The remaining assertions follow from Theorem~\ref{thm:main}.\qed
}

{\section{Counting spikes}\label{sec:spikes}
In this section we prove Theorem~\ref{thm:spikes}. Beyond the results of the preceding sections, the proofs use only \eqref{eq:cone}, that is \cite[Proposition~1]{RingAnnals}, and no asymptotic expansions. For Theorem~\ref{thm:spikes}(iii) we need in addition the definitions in \cite{RingAnnals}.

In the decomposition $\sC=c_0+c_2J+i\varsigma_{\sC}$ of $\sC\in SU(2)$, which was introduced before \eqref{eq:cos}, we write $\varsigma_{\sC}=\varsigma_1\sigma_3+\varsigma_2\sigma_1$ and put
\begin{equation}\label{sp:fg}
 f(\sC)=c_0+ic_2,\qquad g(\sC)=\varsigma_1+i\varsigma_2 .
\end{equation}
Then $|f(\sC)|^2+|g(\sC)|^2=1$ and $f(\sC)=\frac12\operatorname{tr}\sC-\frac i2\operatorname{tr}(J\sC)$. For data in $\mathcal D(T^3)$ let $\sB_{z_0}(r)$ be the matrix $\sB_{z_0}$ of Proposition~\ref{prop:torus} for the slice $\rho=r$. By \eqref{eq:tracetorus},
\begin{equation}\label{sp:abs}
 |f(\sB_{z_0}(r))|=\bigl|\cos\bigl(\tfrac12\pi v_\infty(z_0)\bigr)\bigr| .
\end{equation}
For $v\ge0$ that is not an odd integer let $m(v)$ be the integer part of $\frac12(v+1)$, that is, the number of positive odd integers smaller than $v$.

\subsection{Transport along short segments}\label{sp:sec:segments}
Sections~\ref{sp:sec:segments}--\ref{sp:sec:index} are local. Let $I$ be an open interval and $\Phi=(P,Q)$ a solution of the reduced equations $D_\rho\Phi_\rho+\rho^{-1}\Phi_\rho-D_z\Phi_z=0$ on $(0,r_0]\times I$. By finite propagation, the asymptotic speed $v_\infty(z_0)$ is defined for $z_0\in I$, and \eqref{eq:cone} and Proposition~\ref{prop:torus} hold for the segments $|z-z_0|\le r$ if $r$ is small (Section~\ref{sec:areal}). It is understood in the following that $r$ is so small that these segments are contained in $I$.

We identify tangent vectors of the hyperbolic plane at $(P,Q)$ with elements of $\mathbb R^2$ by means of the orthonormal frame $\partial_P$, $e^{-P}\partial_Q$. Thus $\Phi_\rho=(P_\rho,e^PQ_\rho)$ and $\Phi_z=(P_z,e^PQ_z)$. For $X\in\mathbb R^2$ let $S(X)=X_1\sigma_3+X_2\sigma_1$. Since $S(X)$ anticommutes with $J$, one has, for $\sC\in SU(2)$ and $a,b\in\mathbb R$,
\begin{align}
 f(e^{aJ}\sC e^{bJ})&=e^{i(a+b)}f(\sC),& g(e^{aJ}\sC e^{bJ})&=e^{i(b-a)}g(\sC),\label{sp:rot}\\
 f(J^{-1}\sC J\,i\sigma_3)&=\ov{g(\sC)},& g(J^{-1}\sC J\,i\sigma_3)&=\ov{f(\sC)}.\label{sp:swap}
\end{align}
We put $Z=\rho\Phi_\rho$ and $Y=\rho\Phi_z$. With $z=z_0-r\cos\phi$, $0\le\phi\le\pi$, the function $w$ in Proposition~\ref{prop:torus} is $\tan\frac\phi2$. Hence $(w+w^{-1})\sin\phi=2$ and $(w-w^{-1})\sin\phi=-2\cos\phi$, and \eqref{eq:lineartorus} becomes
\begin{equation}\label{sp:phi}
 \Psi_\phi=-\tfrac12\Psi\bigl\{iS(Z+\cos\phi\,Y)+\sin\phi\,Y_2J\bigr\},\qquad \Psi|_{\phi=0}=1,\qquad \sB_{z_0}(r)=\Psi|_{\phi=\pi}.
\end{equation}
We define
\begin{equation}\label{sp:N}
\begin{gathered}
 N(r,z_0)=\max_{|z-z_0|\le r}\max\bigl\{|Z+Y|,|Z-Y|\bigr\}(r,z),\qquad
 \psi(r,z_0)=\tfrac12\int_{z_0-r}^{z_0+r}e^PQ_z(r,z)\,dz,\\
 F(r,z_0)=e^{i\psi(r,z_0)}f(\sB_{z_0}(r)).
\end{gathered}
\end{equation}

\begin{lemma}\label{sp:lem:N}
The functions \eqref{sp:N} have the following properties.
\begin{enumerate}
\item[\textup{(a)}] If $N(r,z_0)\le2$, then $\Re F(r,z_0)\ge\cos\bigl(\frac12\pi N(r,z_0)\bigr)$. In particular $\Re F(r,z_0)>0$ if $N(r,z_0)<1$.
\item[\textup{(b)}] The function $N$ is continuous and nondecreasing in $r$, and $N(r,z_0)\to v_\infty(z_0)$ as $r\to0$.
\item[\textup{(c)}] For fixed $z_0$ one has $\psi(r,z_0)\to0$ and $F(r,z_0)\to\cos(\frac12\pi v_\infty(z_0))$ as $r\to0$.
\item[\textup{(d)}] $N$ and $F$ do not change if $\Phi$ is composed with an orientation preserving isometry of the hyperbolic plane.
\end{enumerate}
\end{lemma}
\begin{proof}
(a) Let $s(\phi)=\frac12\int_0^\phi\sin\phi'\,Y_2\,d\phi'$, so that $s(\pi)=\psi(r,z_0)$. The curve $\widetilde\Psi=\Psi e^{sJ}$ in $SU(2)$ satisfies $\widetilde\Psi_\phi=-\frac12i\,\widetilde\Psi\,e^{-sJ}S(Z+\cos\phi\,Y)e^{sJ}$. We regard $SU(2)$ as the unit sphere in $\mathbb R^4$ with the coordinates in \eqref{sp:fg}, on which translations act by isometries. Since $e^{-sJ}S(X)e^{sJ}=S(X')$ with $|X'|=|X|$, the curve has the speed $\frac12|Z+\cos\phi\,Y|$. Now
\[
 Z+\cos\phi\,Y=\tfrac12(1+\cos\phi)(Z+Y)+\tfrac12(1-\cos\phi)(Z-Y)
\]
is a convex combination of $Z+Y$ and $Z-Y$. Hence the length of the curve is at most $\frac12\pi N(r,z_0)\le\pi$, and so is the angle between its endpoints $1$ and $\widetilde\Psi|_{\phi=\pi}=\sB_{z_0}(r)e^{\psi(r,z_0)J}$. The cosine of this angle is the component $c_0$ of the second endpoint, and by \eqref{sp:rot} this is $\Re F(r,z_0)$.

(b) Let $\xi=Z+Y$ and $\eta=Z-Y$. The reduced equations and $D_\rho\Phi_z=D_z\Phi_\rho$ give
\[
 (D_\rho-D_z)\xi=\frac{\xi-\eta}{2\rho},\qquad (D_\rho+D_z)\eta=\frac{\eta-\xi}{2\rho}.
\]
Hence $(\partial_\rho-\partial_z)|\xi|\ge(|\xi|-|\eta|)/(2\rho)$ where $\xi\ne0$. Let $0<r'<r$ and $|z'-z_0|\le r'$. The line $z=z'-(\rho-r')$, $r'\le\rho\le r$, lies in the cone $|z-z_0|\le\rho$. Integrating $\rho^{-1/2}|\xi|$ along it, we obtain
\begin{equation}\label{sp:average}
 |\xi|(r',z')\le\Bigl(\frac{r'}r\Bigr)^{1/2}N(r,z_0)+\frac12\int_{r'}^r\Bigl(\frac{r'}\rho\Bigr)^{1/2}N(\rho,z_0)\,\frac{d\rho}\rho .
\end{equation}
The same estimate holds for $\eta$, and therefore for $N(r',z_0)$ in place of $|\xi|(r',z')$. The weights on the right side add up to one. If $N(r',z_0)>N(r,z_0)$ for some $r'<r$, let $\rho_*$ be the largest point of $[r',r]$ at which $N(\cdot,z_0)$ attains its maximum on this interval. Then $\rho_*<r$, and \eqref{sp:average} with $\rho_*$ in place of $r'$ yields $N(\rho_*,z_0)<N(\rho_*,z_0)$, a contradiction. The limit follows from \eqref{eq:cone}, because $Z=-\Phi_{s_0}$.

(c) If $v_\infty(z_0)>0$, then by \eqref{eq:cone} the function $P_{s_0}$ has a constant sign in the cone $|z-z_0|\le\rho$ near its vertex. Hence, with a suitable sign, $Z\to(\pm v_\infty(z_0),0)$ and $Y\to0$ uniformly on $|z-z_0|\le r$ as $r\to0$. By \eqref{sp:phi} the matrix $\sB_{z_0}(r)$ converges to $\exp(\mp\frac12i\pi v_\infty(z_0)\sigma_3)$, and $\psi(r,z_0)=\frac12\int_0^\pi\sin\phi\,Y_2\,d\phi$ converges to zero.

(d) For $N$ this is clear. The isometry maps the frame at $\Phi$ to a frame that differs from the one at the image point by a rotation. Hence there is a function $\kappa$ such that, with $k=e^{\kappa J}$, the connection $\omega$ in the proof of Proposition~\ref{prop:torus} is replaced by $k^{-1}\omega k+k^{-1}dk$. Let $\kappa_\pm=\kappa(r,z_0\pm r)$. Then $\sB_{z_0}(r)$ is replaced by $e^{-\kappa_-J}\sB_{z_0}(r)e^{\kappa_+J}$. The form $\frac12e^PdQ$ is replaced by $\frac12e^PdQ-d\kappa$, and $\psi(r,z_0)$ by $\psi(r,z_0)-\kappa_++\kappa_-$. The assertion follows from \eqref{sp:rot}.
\end{proof}

\subsection{Two transformations}\label{sp:sec:two}
\begin{lemma}[Gowdy-to-Ernst transformation]\label{sp:lem:GE}
There is a function $\hat Q$ on $(0,r_0]\times I$, unique up to an additive constant, such that
\begin{equation}\label{sp:GE}
 d\hat Q=-\rho\,e^{2P}\bigl(Q_z\,d\rho+Q_\rho\,dz\bigr),
\end{equation}
and $\hat\Phi=(\hat P,\hat Q)$ with $\hat P=-P-\log\rho$ is again a solution of the reduced equations. The corresponding matrices satisfy
\begin{equation}\label{sp:Bhat}
 \hat\sB_{z_0}(r)=J^{-1}\sB_{z_0}(r)J\,i\sigma_3,\qquad f(\hat\sB_{z_0}(r))=\ov{g(\sB_{z_0}(r))},\qquad g(\hat\sB_{z_0}(r))=\ov{f(\sB_{z_0}(r))}.
\end{equation}
\end{lemma}
\begin{proof}
The first assertion is well known \cite[p.~1187]{RingAnnals}; it follows from the reduced equations in the form $\partial_\rho(\rho e^{2P}Q_\rho)=\partial_z(\rho e^{2P}Q_z)$ and $P_{\rho\rho}+\rho^{-1}P_\rho-P_{zz}=e^{2P}(Q_\rho^2-Q_z^2)$. By \eqref{sp:GE},
\begin{equation}\label{sp:hats}
 \hat Z=(-1-Z_1,-Y_2),\qquad \hat Y=(-Y_1,-Z_2).
\end{equation}
Let $E=\exp(\frac12i\phi\sigma_3)$, and let $\Psi$ be the solution of \eqref{sp:phi}. We claim that $\hat\Psi=J^{-1}\Psi JE$ is the solution of \eqref{sp:phi} for $\hat\Phi$. Conjugation with $J$ changes the sign of $S(X)$ and leaves $J$ unchanged. Moreover $E$ commutes with $\sigma_3$, and
\begin{equation}\label{sp:E}
 E^{-1}i\sigma_1E=\cos\phi\,i\sigma_1+\sin\phi\,J,\qquad E^{-1}JE=\cos\phi\,J-\sin\phi\,i\sigma_1 .
\end{equation}
Hence, by \eqref{sp:phi},
\begin{align*}
 \hat\Psi^{-1}\hat\Psi_\phi&=\tfrac12E^{-1}\bigl\{iS(Z+\cos\phi\,Y)-\sin\phi\,Y_2J\bigr\}E+\tfrac12i\sigma_3\\
 &=\tfrac12\bigl\{iS(1+Z_1+\cos\phi\,Y_1,\,Y_2+\cos\phi\,Z_2)+\sin\phi\,Z_2J\bigr\}\\
 &=-\tfrac12\bigl\{iS(\hat Z+\cos\phi\,\hat Y)+\sin\phi\,\hat Y_2J\bigr\}.
\end{align*}
Since $\hat\Psi=1$ at $\phi=0$, this proves the claim. The value at $\phi=\pi$ is $J^{-1}\sB_{z_0}(r)J\,i\sigma_3$, and the other relations are \eqref{sp:swap}.
\end{proof}

Let $\hat w=\hat Q+ie^{-\hat P}$ and $\vartheta=\arg\hat w\in(0,\pi)$. Let $\Phi_2$ be the composition of $\hat\Phi$ with the isometry $\hat w\mapsto-1/\hat w$ of the upper half-plane, and let $\Phi^\circ=(P^\circ,Q^\circ)$ be obtained from $\Phi_2$ by the transformation of Lemma~\ref{sp:lem:GE}. The matrices of $\Phi^\circ$ are denoted by $\sB^\circ_{z_0}(r)$.

\begin{lemma}[Double transformation]\label{sp:lem:double}
One has
\begin{equation}\label{sp:double}
 f(\sB_{z_0}(r))=e^{-i[\vartheta(r,z_0-r)+\vartheta(r,z_0+r)]}\,f(\sB^\circ_{z_0}(r)).
\end{equation}
Let $\lambda=\lim_{s_0\to\infty}P_{s_0}(s_0,z_0)$, so that $|\lambda|=v_\infty(z_0)$.
\begin{enumerate}
\item[\textup{(a)}] If $\lambda<1$, then $\hat Q(\cdot,z_0)$ has a finite limit $\hat q(z_0)$ at $\rho=0$. If $\hat q(z_0)>0$, then $\vartheta(r,z_0\pm r)\to0$ as $r\to0$, and if $\hat q(z_0)<0$, then $\vartheta(r,z_0\pm r)\to\pi$. In both cases $P^\circ_{s_0}(s_0,z_0)\to\lambda$. If $\hat q(z_0)=0$, then $P^\circ_{s_0}(s_0,z_0)\to2-\lambda$.
\item[\textup{(b)}] If $\lambda>1$, then $P^\circ_{s_0}(s_0,z_0)\to2-\lambda$.
\end{enumerate}
\end{lemma}
\begin{proof}
At a point $w$ of the upper half-plane with $y=\Im w=e^{-P}$ the frame $\partial_P$, $e^{-P}\partial_Q$ consists of the complex numbers $-iy$ and $y$. The derivative of $w\mapsto-1/w$ is $w^{-2}$, and $\Im(-1/w)=y|w|^{-2}$. Hence the isometry acts on the components of tangent vectors by $X_1+iX_2\mapsto e^{-2i\arg w}(X_1+iX_2)$. By \eqref{sp:rot} this is the action of $k=e^{\kappa J}$ with $\kappa=-\arg w$ in the proof of Lemma~\ref{sp:lem:N}(d). The matrices of $\Phi_2$ are therefore $e^{\vartheta_-J}\hat\sB_{z_0}(r)e^{-\vartheta_+J}$, where $\vartheta_\pm=\vartheta(r,z_0\pm r)$, and the function $g$ is multiplied by $e^{-i(\vartheta_-+\vartheta_+)}$. Now \eqref{sp:double} follows if we apply \eqref{sp:Bhat} to $\Phi$ and to $\Phi_2$.

We say that a function converges in the cone at $z_0$ if it converges uniformly on $|z-z_0|\le\rho$ as $\rho\to0$. By \eqref{eq:cone}, $P_{s_0}\to\lambda$ in the cone, and $e^PQ_{s_0}$, $\rho P_z$ and $\rho e^PQ_z$ converge to zero. Since $\hat\Phi_{s_0}=-\hat Z$, it follows from \eqref{sp:hats} that
\begin{equation}\label{sp:hatlimits}
 \hat P_{s_0}\to1-\lambda,\qquad e^{\hat P}\hat Q_{s_0}\to0,\qquad \rho\hat P_z\to0,\qquad \rho e^{\hat P}\hat Q_z\to0\qquad\text{in the cone at }z_0.
\end{equation}

Let $\lambda<1$. Then $\hat P(s_0,z_0)$ grows linearly, $\hat Q_{s_0}(s_0,z_0)=o(e^{-\hat P})$ is integrable, and \eqref{sp:hatlimits} implies that $e^{\hat P}(\hat Q-\hat q(z_0))\to0$ in the cone. If $\hat q(z_0)\ne0$, then $\hat w\to\hat q(z_0)$ in the cone. Hence $\vartheta$ converges to $0$ or $\pi$, and $e^{-2i\vartheta}\to1$. Thus \eqref{sp:hatlimits} holds for $\Phi_2$ in place of $\hat\Phi$ as well, and $P^\circ_{s_0}=1-P_{2,s_0}\to\lambda$. If $\hat q(z_0)=0$, then $\hat we^{\hat P}\to i$ and $e^{-2i\vartheta}\to-1$ in the cone, so that $P_{2,s_0}\to\lambda-1$ and $P^\circ_{s_0}\to2-\lambda$.

Let $\lambda>1$. Then $-\hat P(s_0,z_0)$ grows linearly, and \eqref{sp:hatlimits} implies $e^{\hat P}\hat Q\to0$ in the cone. Hence again $\hat we^{\hat P}\to i$, and the conclusion is the same.
\end{proof}

\subsection{The index of an interval}\label{sp:sec:index}
We call an interval $[a,b]\subset I$ admissible for $\Phi$ if $v_\infty(a)<1$, $v_\infty(b)<1$, and $v_\infty$ is not an odd integer at any point of $[a,b]$. Then $F(r,\cdot)$ has no zeros on $[a,b]$ by \eqref{sp:abs}. By Lemma~\ref{sp:lem:N}(b), $N(r,a)<1$ and $N(r,b)<1$ for all sufficiently small $r$. For such $r$ the numbers $F(r,a)$ and $F(r,b)$ have positive real parts, and we denote the principal values of their arguments by $\Arg$. Let
\begin{equation}\label{sp:index}
 i(a,b)=i_\Phi(a,b)=\frac1{2\pi}\Bigl\{\operatorname*{\Delta}_{[a,b]}\arg F(r,\cdot)-\Arg F(r,b)+\Arg F(r,a)\Bigr\}\in\mathbb Z ,
\end{equation}
where $\Delta_{[a,b]}$ is the change of a continuous argument from $a$ to $b$. The right side depends continuously on $r$, and by Lemma~\ref{sp:lem:N}(b) the numbers $r$ with $N(r,a)<1$ and $N(r,b)<1$ form an interval. Hence $i(a,b)$ does not depend on $r$. By Lemma~\ref{sp:lem:N}(c) the principal values and $\psi(r,a)$, $\psi(r,b)$ converge to zero as $r\to0$. Therefore
\begin{equation}\label{sp:indexlim}
 2\pi\,i(a,b)=\lim_{r\to0}\operatorname*{\Delta}_{z_0\in[a,b]}\arg f(\sB_{z_0}(r)).
\end{equation}
By Lemma~\ref{sp:lem:N}(d) the integer $i(a,b)$ does not change if $\Phi$ is composed with an orientation preserving isometry.

\begin{lemma}\label{sp:lem:index}
The integers \eqref{sp:index} have the following properties.
\begin{enumerate}
\item[\textup{(a)}] If $[a,b]$ and $[b,c]$ are admissible, then $i(a,c)=i(a,b)+i(b,c)$.
\item[\textup{(b)}] If $v_\infty<1$ on $[a,b]$, then $i(a,b)=0$.
\item[\textup{(c)}] Let $z_*\in I$, and suppose that $v_\infty(z_*)$ is not an odd integer. Then $z_*$ has a neighborhood $U\subset I$ such that $|i(a,b)|\le m(v_\infty(z_*))$ for all admissible intervals $[a,b]\subset U$.
\item[\textup{(d)}] If $1<v_\infty(z_*)<3$ and $P_{s_0}(s_0,z_*)\to v_\infty(z_*)$, then $U$ can be chosen such that $\hat q(z)\ne0$ for all $z\in U$ with $v_\infty(z)<1$, and
\begin{equation}\label{sp:jump}
 i(a,b)=\tfrac12\bigl(\sgn\hat q(b)-\sgn\hat q(a)\bigr)
\end{equation}
for all admissible intervals $[a,b]\subset U$.
\item[\textup{(e)}] For every admissible interval, $|i(a,b)|\le\sum_{a<z<b}m(v_\infty(z))$.
\end{enumerate}
\end{lemma}
\begin{proof}
Part (a) is clear.

(b) Let $z_0\in[a,b]$. By Lemma~\ref{sp:lem:N}(b) there is an $r_1$ with $N(r_1,z_0)<1$. By continuity the same is true in a neighborhood of $z_0$, and by monotonicity it is true there for all $r\le r_1$. Since $[a,b]$ is compact, $N(r,\cdot)<1$ on $[a,b]$ if $r$ is small. By Lemma~\ref{sp:lem:N}(a), $\Re F(r,\cdot)>0$ on $[a,b]$, and hence $i(a,b)=0$.

(c) We prove this for all solutions simultaneously, by induction on $m(v_\infty(z_*))$. If this number is zero, then $v_\infty(z_*)<1$, and as in the proof of (b) there are $r_1>0$ and a neighborhood $U$ of $z_*$ with $N(r_1,\cdot)<1$ on $U$. By Lemma~\ref{sp:lem:N}(b), $v_\infty\le N(r_1,\cdot)<1$ on $U$, and the assertion follows from (b).

Let $v_\infty(z_*)>1$. By \eqref{eq:cone}, $P_{s_0}(s_0,z_*)$ converges to $v_\infty(z_*)$ or to $-v_\infty(z_*)$. In the second case we compose $\Phi$ with the isometry $w\mapsto-1/w$, where $w=Q+ie^{-P}$. As in the proof of Lemma~\ref{sp:lem:double}(b), this multiplies the components of the derivatives by $-1+o(1)$ in the cone at $z_*$. We may therefore assume that $P_{s_0}(s_0,z_*)\to v_\infty(z_*)$. Fix a function $\hat Q$ as in Lemma~\ref{sp:lem:GE}, and for $c\in\{0,1,2\}$ let $\Phi^\circ_c$ be the solution $\Phi^\circ$ that is obtained from $\hat Q+c$. By Lemma~\ref{sp:lem:double}(b) its speed at $z_*$ is $|2-v_\infty(z_*)|$. This is not an odd integer, and $m(|2-v_\infty(z_*)|)=m(v_\infty(z_*))-1$. By induction there is a neighborhood $U_c$ of $z_*$ as in (c) for the solution $\Phi^\circ_c$. Let $U=U_0\cap U_1\cap U_2$, and let $[a,b]\subset U$ be admissible for $\Phi$. By Lemma~\ref{sp:lem:double}(a) the limits $\hat q(a)$ and $\hat q(b)$ exist, and we can choose $c$ such that $\hat q(a)+c\ne0$ and $\hat q(b)+c\ne0$. Then the speeds of $\Phi_c^\circ$ at $a$ and at $b$ are equal to those of $\Phi$. By \eqref{sp:double} and \eqref{sp:abs} the speed of $\Phi_c^\circ$ is not an odd integer at any point of $[a,b]$. Hence $[a,b]$ is admissible for $\Phi_c^\circ$. We let $r\to0$ in \eqref{sp:double}. By \eqref{sp:indexlim} and by Lemma~\ref{sp:lem:double}(a), in which $\vartheta\to\frac12\pi(1-\sgn(\hat q+c))$, we obtain
\begin{equation}\label{sp:step}
 i_\Phi(a,b)=i_{\Phi^\circ_c}(a,b)+\tfrac12\bigl\{\sgn(\hat q(b)+c)-\sgn(\hat q(a)+c)\bigr\}.
\end{equation}
The first term on the right side is bounded by $m(v_\infty(z_*))-1$ and the second one by $1$.

(d) In this case the speed of $\Phi^\circ_0$ at $z_*$ is smaller than one, and by the first part of the proof of (c) we can choose $U_0$ such that it is smaller than one on $U_0$. If $z\in U_0$, $v_\infty(z)<1$ and $\hat q(z)=0$, then by Lemma~\ref{sp:lem:double}(a) the speed of $\Phi_0^\circ$ at $z$ would be greater than one. Hence $\hat q(z)\ne0$ at such points. We can use \eqref{sp:step} with $c=0$, and the first term on the right side vanishes by (b).

(e) We may assume that $v_\infty>1$ only at finitely many points of $(a,b)$, since otherwise the sum is infinite. We divide $[a,b]$ by finitely many points with $v_\infty<1$ in such a way that every subinterval that contains a point with $v_\infty>1$ contains exactly one such point and is contained in its neighborhood $U$ from (c). The assertion follows from (a), (b) and (c).
\end{proof}

\begin{figure}[t]
\centering
\begin{tikzpicture}[x=26mm,y=26mm,font=\small,line join=round]
 \draw[black!45] (-1.12,0) -- (1.15,0); \draw[black!45] (0,-1.05) -- (0,1.05);
 \draw[densely dotted,thick] plot coordinates {\figcurveA};
 \draw[dashed,thick] plot coordinates {\figcurveB};
 \draw[very thick] plot coordinates {\figcurveC};
 \fill (0,0) circle (1.3pt);
 \node[anchor=south west,inner sep=2pt] at (0.02,0.01) {$0$};
 \node[anchor=north,inner sep=3pt] at (1.02,-0.02) {$\Re F$};
 \node[anchor=west,inner sep=3pt] at (0,0.98) {$\Im F$};
 \node at (0,-1.24) {(a)};
\end{tikzpicture}\hfill
\begin{tikzpicture}[x=10.2mm,y=26mm,font=\small,line join=round]
 \draw[black!45] (-3.3,0) -- (3.35,0); \draw[black!45] (-3.3,0) -- (-3.3,1.62);
 \foreach \y/\t in {0/0,0.5/\frac12,1/1,1.5/\frac32} {\draw[black!45] (-3.38,\y) -- (-3.3,\y); \node[anchor=east,inner sep=3pt] at (-3.38,\y) {$\t$};}
 \foreach \x/\t in {-3.1416/-\pi,0/0,3.1416/\pi} {\draw[black!45] (\x,0) -- (\x,-0.03); \node[anchor=north,inner sep=3pt] at (\x,-0.03) {$\t$};}
 \draw[black!45,dashed] (-3.3,1) -- (3.3,1);
 \draw[densely dotted,thick] plot coordinates {\figspeedA};
 \draw[dashed,thick] plot coordinates {\figspeedB};
 \draw[very thick] plot coordinates {\figspeedL};
 \fill[white] (0,\figvlim) circle (1.6pt); \draw (0,\figvlim) circle (1.6pt);
 \fill (0,\figvzero) circle (1.8pt);
 \node[anchor=south,inner sep=5pt] at (0,\figvzero) {$v_\infty(0)$};
 \node[anchor=west,inner sep=3pt] at (3.35,0) {$z$};
 \node at (0,-0.36) {(b)};
\end{tikzpicture}
\caption{The solution with the data \eqref{sp:example} for $n=1$ on the slice $\rho=\frac15$. (a) The closed curves $z_0\mapsto F(r,z_0)$, see \eqref{sp:N}, for $r=\frac15$ (dotted), $r=\frac1{20}$ (dashed) and $r=\frac1{200}$ (solid). They all have the winding number $W=1$. As $r\to0$, the curve approaches a segment of the positive real axis and a loop around the origin. The loop is due to the endpoints near the spike $z=0$. (b) The speed $\rho|\Phi_\rho|$ on the slices $\rho=\frac15$ (dotted) and $\rho=\frac1{20}$ (dashed), and the asymptotic speed $v_\infty$ (solid), which tends to $0.505$ at the spike, whereas $v_\infty(0)=1.495$.}
\label{sp:fig:loop}
\end{figure}
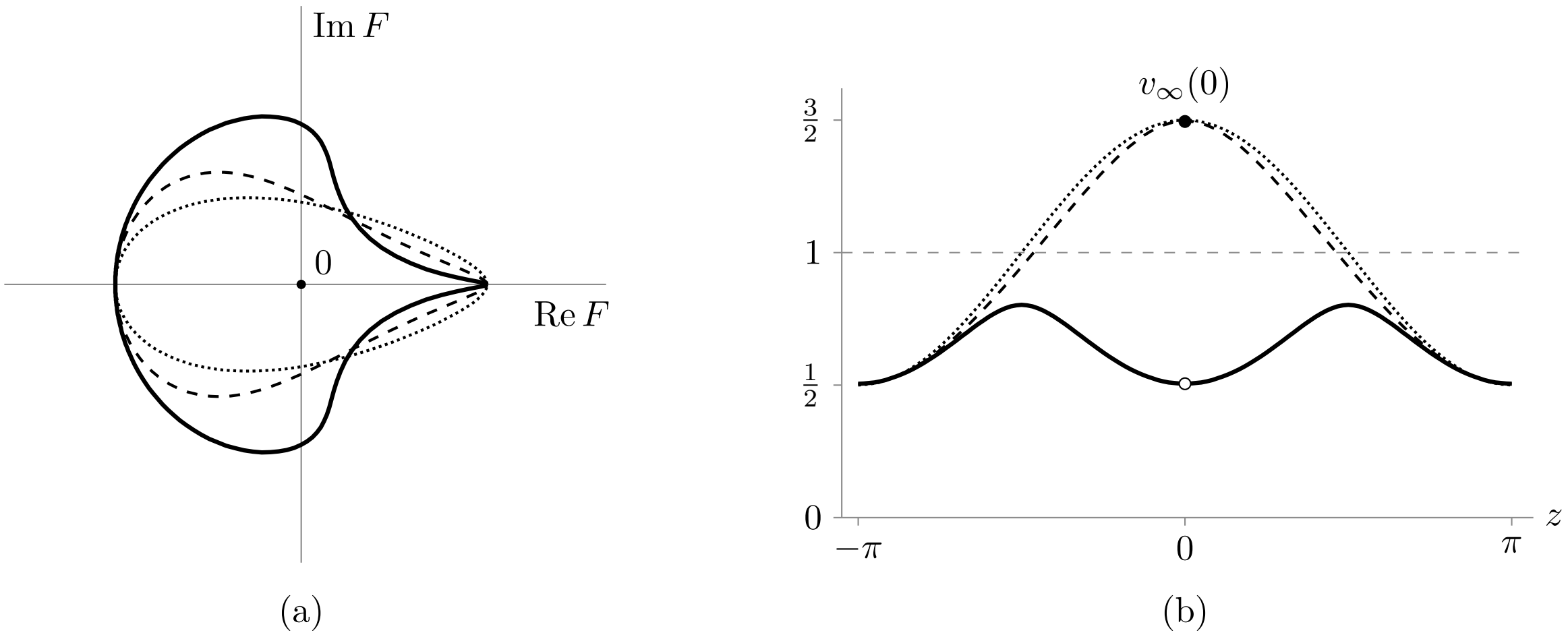

\subsection{Proofs of the theorems}
\begin{proof}[Proof of Theorem~\ref{thm:spikes}]
(i) Let $0<r'<r$. The connection $\omega$ in the proof of Proposition~\ref{prop:torus} is flat on the triangle $|z-z_0|\le\rho\le r$, and on the two sides with vertex $(0,z_0)$ it restricts to $-\frac12e^PdQ\,J$. Hence $\sB_{z_0}(r)=e^{\kappa J}\sB_{z_0}(r')e^{\kappa'J}$, where $\kappa$ and $\kappa'$ are integrals of $\pm\frac12e^PdQ$ along the parts of the sides between the two slices. These are continuous real functions of $z_0\in S^1$. By \eqref{sp:rot}, $f(\sB_{z_0}(r))=e^{i(\kappa+\kappa')}f(\sB_{z_0}(r'))$, so that the winding numbers for $r$ and $r'$ agree. The coefficients of \eqref{eq:lineartorus} contain only first derivatives of $\Phi$. Therefore $f(\sB_{z_0}(r))$ depends continuously on the reduced data on the slice in the $C^1\times C^0$ topology, uniformly in $z_0$, and $W$ is locally constant.

(ii) We show that
\begin{equation}\label{sp:bound}
 |W|\le\sum_{z\in S^1}m\bigl(v_\infty(z)\bigr) ,
\end{equation}
which implies the assertions. If $v_\infty>1$ at all endpoints, the right side is infinite. Otherwise let $v_\infty(a)<1$. We lift $\Phi$ to the universal cover of the circle. The interval $[a,a+2\pi]$ is admissible, and since $F(r,\cdot)$ is periodic, the principal values in \eqref{sp:index} cancel. Thus $i(a,a+2\pi)$ is the winding number of $F(r,\cdot)$ on the circle. It is equal to $W$, because $\psi(r,\cdot)$ is a continuous real function on the circle. Now \eqref{sp:bound} is Lemma~\ref{sp:lem:index}(e).

(iii) Consider data in the generic set. By \cite[Definitions~3 and~4]{RingAnnals} one has $0<v_\infty<1$ except at finitely many endpoints $z_1,\dots,z_l$, the nondegenerate true spikes. There $1<v_\infty(z_j)<2$ and $P_{s_0}(s_0,z_j)\to v_\infty(z_j)$, and in a neighborhood of $z_j$ the function $\hat Q/(\hat Q^2+e^{-2\hat P})$ converges, as $\rho\to0$, to a smooth function $q_j$ with
\[
 q_j(z_j)=0,\qquad q_j'(z_j)\ne0 .
\]
These properties do not depend on the additive constant in $\hat Q$. At the points $z\ne z_j$ near $z_j$ we have $q_j=1/\hat q$ by Lemmas~\ref{sp:lem:double}(a) and~\ref{sp:lem:index}(d). Hence \eqref{sp:jump} gives $i(z_j-\varepsilon,z_j+\varepsilon)=\sgn q_j'(z_j)$ for small $\varepsilon>0$. By the proof of (ii) and by Lemma~\ref{sp:lem:index}(a) and (b),
\begin{equation}\label{sp:sum}
 W=\sum_{j=1}^l\varepsilon_j,\qquad \varepsilon_j=\sgn q_j'(z_j)\in\{1,-1\}.
\end{equation}
The signs refer to the normalization \eqref{sp:GE} of $\hat Q$.

(iv) If $N(r,\cdot)<1$ on some slice, for instance for constant $P$, $Q$, then $W=0$ by Lemma~\ref{sp:lem:N}(a). Let $n\ne0$, and consider the reduced data
\begin{equation}\label{sp:example}
 P=0,\qquad Q=-\tfrac n{|n|}\cos(nz),\qquad P_\rho=-\tfrac1r\bigl(1+\tfrac12\cos(nz)\bigr),\qquad Q_\rho=0
\end{equation}
on the slice $\rho=r$. They satisfy \eqref{eq:period} and therefore belong to a datum in $\mathcal D(T^3)$. In \eqref{sp:phi} one has $Z=(\zeta,0)$ with $\zeta=-1-\frac12\cos(nz)$ and $Y=(0,r|n|\sin(nz))$, evaluated at $z=z_0-r\cos\phi$. Hence $f(\sB_{z_0}(r))$ extends to a smooth function of $(r,z_0)$ up to $r=0$, with
\[
 f(\sB_{z_0}(0))=\cos\bigl(\tfrac12\pi\zeta(z_0)\bigr)=-\sin\bigl(\tfrac14\pi\cos(nz_0)\bigr).
\]
This function is real and vanishes only at the $2|n|$ zeros $z_1$ of $\cos(nz_0)$. There $\zeta=-1$ and $\Psi|_{r=0}=E$, with $E$ as in \eqref{sp:E}. The derivative of the term with $\zeta$ in \eqref{sp:phi} is proportional to $\cos\phi\,\sigma_3$ and does not contribute, since $\int_0^\pi\cos\phi\,d\phi=0$. By \eqref{sp:E},
\[
 \partial_r\sB_{z_1}(0)=-\tfrac12|n|\sin(nz_1)\int_0^\pi E(\cos\phi\,i\sigma_1+\sin\phi\,J)E^{-1}\,d\phi\;i\sigma_3
 =-\tfrac12\pi|n|\sin(nz_1)\,i\sigma_1\,i\sigma_3,
\]
and $i\sigma_1\,i\sigma_3=J$. Thus $\partial_rf(\sB_{z_1}(0))=-\frac12\pi i|n|\sin(nz_1)$, where $\sin(nz_1)=\pm1$. If $r$ is small, then $\Im f\ne0$ near the points $z_1$ and $\Re f\ne0$ elsewhere, so that the datum lies in $\mathcal S(T^3)$. When $z_0$ increases through a point $z_1$, the real part of $f$ has the sign of $-\cos(nz_0)$, and near $z_1$ the imaginary part has the sign of $-\sin(nz_1)$. Therefore $f$ passes from one side of the imaginary axis to the other by half a turn, which is counterclockwise if $n>0$ and clockwise if $n<0$. These $2|n|$ half turns add up to $W=n$. Since $W$ is locally constant and takes infinitely many values, $\mathcal S(T^3)$ has infinitely many connected components.
\end{proof}

\subsection{Remarks}
\begin{remark}[Optimality]\label{rem:optimal}
Let $n\ne0$, and replace $P_\rho$ by $\mu P_\rho$ in \eqref{sp:example}, $0\le\mu\le1$. These data satisfy \eqref{eq:period}. If $r$ is small, then $W=n$ for $\mu=1$, and $W=0$ for $\mu=0$, since then $N(r,\cdot)\le r|n|<1$. By Theorem~\ref{thm:spikes}(i) this path, and every path that is sufficiently close to it, contains a datum for which the speed is an odd integer at some endpoint. Hence the number $k$ in Proposition~\ref{prop:families} cannot be lowered if $k=1$ and $\Sigma=T^3$.
\end{remark}
\begin{remark}[Reading the spikes on one slice]
Formula \eqref{sp:index} can be evaluated on every slice $\rho=r$ with $N(r,a)<1$ and $N(r,b)<1$, and it involves only the data on the segment $[a-r,b+r]$. The spikes can thus be located from data at a finite distance from the singularity, with a precision given by $r$ and up to pairs of opposite sign. This holds for all topologies; for the case with axes see \cite{CUends}.
\end{remark}
\begin{remark}[The sign]
The sign of a nondegenerate true spike $z_j$ is visible in the solution. By \eqref{sp:GE} and by the expansions \cite[Proposition~2]{RingAnnals} of the solution that is obtained from $\hat\Phi$ by an inversion, $Q_z(\rho,z_j\pm\varepsilon)$ has the sign $\pm\varepsilon_j$ if $\varepsilon$ is small and $\rho$ is sufficiently small, depending on $\varepsilon$. Hence near $z_j$ the function $Q(\rho,\cdot)$ has a local minimum if $\varepsilon_j=1$ and a local maximum if $\varepsilon_j=-1$. In the data \eqref{sp:example} the spikes develop at the minima of $Q$ if $n>0$ and at its maxima if $n<0$.
\end{remark}
}

\section*{Acknowledgments}

P.~Ursino acknowledges the financial support from Universit\`a degli Studi di Catania, PIAno di inCEntivi per la RIcerca di Ateneo 2024/2026 - Linea di intervento 1. We used ChatGPT (OpenAI) and Claude (Anthropic) as AI-assisted tools in preparing this manuscript; the arguments of Sections~\ref{sec:s2s1}--\ref{sec:spikes} were developed with Claude.  The authors are responsible for the mathematical content of the manuscript.

\end{document}